\pdfoutput=1
\documentclass[11pt,twoside]{article}
\usepackage[T1]{fontenc}
\usepackage{lmodern}
\usepackage[a4paper,left=2cm,right=2cm,top=2cm,bottom=2cm,headsep=0.7cm]{geometry}
\usepackage{graphicx}
\usepackage{amsmath,amssymb,amsfonts}
\usepackage{amsthm}
\usepackage{booktabs}
\usepackage{array}
\usepackage{xcolor}
\usepackage[font=small,labelfont=sc,labelsep=period,justification=justified,singlelinecheck=true]{caption}
\usepackage{microtype}
\usepackage{titlesec}
\usepackage{lettrine}
\usepackage{fancyhdr}
\usepackage{bm,placeins,multirow}
\usepackage[numbers,sort&compress]{natbib}
\IfFileExists{stmaryrd.sty}{\usepackage{stmaryrd}}{%
  \newcommand{\llbracket}{\mathopen{[\mkern-3mu[}}%
  \newcommand{\rrbracket}{\mathclose{]\mkern-3mu]}}}
\usepackage[hidelinks]{hyperref}
\hypersetup{pdftitle={Gauge-invariant hydrodynamic theory of premixed flames beyond the Markstein approximation},pdfauthor={Prabakaran Rajamanickam}}
\renewcommand{\S}{\ensuremath{\mathsection}}  

\renewcommand{\thesection}{\arabic{section}}
\renewcommand{\thesubsection}{\thesection.\arabic{subsection}}
\numberwithin{equation}{section}
\titleformat{\section}{\centering\normalsize\bfseries}{\S\,\thesection.}{0.5em}{\MakeUppercase}
\titleformat{\subsection}{\centering\normalsize\bfseries}{\thesubsection.}{0.5em}{}
\titleformat{\subsubsection}[runin]{\normalsize\itshape}{\thesubsubsection.}{0.5em}{}[.]
\titleformat{\paragraph}[runin]{\normalsize\itshape}{}{0pt}{}
\titlespacing*{\section}{0pt}{16pt plus 3pt minus 2pt}{8pt plus 2pt}
\titlespacing*{\subsection}{0pt}{12pt plus 2pt minus 2pt}{6pt plus 1pt}
\titlespacing*{\paragraph}{\parindent}{4pt plus 1pt}{0.5em}

\fancypagestyle{plain}{\fancyhf{}\fancyfoot[C]{\footnotesize\thepage}}

\newtheoremstyle{classic}{6pt}{6pt}{\normalfont}{\parindent}{\scshape}{.}{0.5em}{\thmname{#1}\thmnumber{ #2}\thmnote{ (#3)}}

\theoremstyle{classic}
\newtheorem{prop}{Proposition}

\newcommand{\n}{\bm{n}}\newcommand{\V}{\bm{V}}\newcommand{\vv}{\bm{v}}\newcommand{\W}{\bm{W}}
\newcommand{\g}{\bm{g}}\newcommand{\gam}{\bm{\gamma}}\newcommand{\acc}{\bm{\alpha}}
\newcommand{\K}{\mathbb{K}}\newcommand{\dn}{\nabla\!\cdot\!\n}\newcommand{\gt}{\nabla_{\!t}}
\newcommand{\Dt}{\mathcal{D}_t}\newcommand{\jmp}[1]{\llbracket #1\rrbracket}\newcommand{\ex}[1]{\langle #1\rangle}
\newcommand{\md}{\dot m}\newcommand{\Md}{\dot M}\newcommand{\Pran}{\mathrm{Pr}}\newcommand{\Le}{\mathrm{Le}}
\newcommand{\HH}{\mathcal{H}}\newcommand{\NN}{\mathcal{J}_2}\newcommand{\I}{\mathcal{I}}
\newcommand{\sg}{\varsigma}\newcommand{\Kc}{\mathbb{K}_c}\newcommand{\Kt}{\mathbb{K}_t}\newcommand{\Mc}{\mathcal{M}_c}\newcommand{\Mt}{\mathcal{M}_t}\newcommand{\Jm}{\mathcal{I}_m}\newcommand{\Jn}{\mathcal{I}_n}\newcommand{\Jt}{\mathcal{I}_t}
\begin{document}

\thispagestyle{plain}
\begin{center}
  {\Large\bfseries Gauge-invariant hydrodynamic theory of premixed flames\\[3pt] beyond the Markstein approximation\par}
  \vspace{14pt}
  {\normalsize\textsc{Prabakaran Rajamanickam}\par}
  \vspace{6pt}
  {\footnotesize\itshape Department of Mathematics \& Statistics, University of Strathclyde, Glasgow G1 1XQ, United Kingdom\par}
  \vspace{3pt}
  {\small prabakaran.rajamanickam@strath.ac.uk\par}
  \vspace{6pt}
  {\small December 22, 2026\par}
  \vspace{14pt}
  \begin{minipage}{0.86\textwidth}\small\noindent\hspace{1.5em}Hydrodynamic theories of premixed flames replace the flame by a moving surface. Where this surface is placed within the flame is arbitrary, and the Markstein number depends on the choice, but the surrounding flow must not. We take this requirement, \emph{gauge invariance}, as the basis for extending the theory beyond the Markstein approximation. A hierarchy of balances for the moments of the excess mass, momentum and energy associated with the surface is derived from conservation and geometry, independently of the chemistry. It determines how the burning law and the jump conditions change together when the surface is displaced. At first order the surrounding flow can reveal only three combinations of their four coefficients. For near-equidiffusional flames with one-step chemistry, variable properties and gravity, the nonlinear burning law and the mass and momentum jumps are obtained to second order in the flame thickness. At this order the flame responds differently to the stretch due to its own propagation and to that due to the strain of the gas. The new terms describe how the flame stores heat and momentum and transports them along its surface, and how it generates vorticity. A separate recursion gives the long-wave dispersion relation to any order. Its convergence at low Lewis numbers is limited by the relaxation of the enthalpy stored in the flame. When this store is large, the leading terms of all orders sum to the nonstationary burning law of Sivashinsky, in which the flame remembers its past stretch. This memory does not provide a short-wave cut-off. A curved flame may burn at a uniform rate and yet have a deformed preheat zone, and it is the diffusion along the front caused by this deformation that stabilises short waves.\par
  \vspace{6pt}
  \end{minipage}\par
  \vspace{12pt}
  \rule{0.2\textwidth}{0.4pt}\par
\end{center}
\vspace{6pt}

\section{Introduction}
\lettrine[lines=2,lhang=0.05,nindent=0.1em]{A}{~premixed flame} changes both the temperature and the density of a moving mixture over a narrow but finite region. If that region is thin compared with the scales of the surrounding flow, it is natural to replace it by a surface separating unburnt from burnt gas. Such a description needs two ingredients: a \emph{burning law} specifying the propagation of the surface relative to the gas, and \emph{jump conditions} specifying the relation between the flow on either side. Darrieus~\cite{darrieus1938} and Landau~\cite{landau1944} gave the surface a constant burning speed.

There is a difficulty hidden in this replacement. In a resolved flame one may follow a temperature isosurface, the position of peak reaction, or another marker. At leading order these surfaces coincide on the hydrodynamic scale; at the next order they do not. A measured displacement speed on an isotherm and the burning rate inferred by extrapolating the unburnt flow to a mathematical surface need not be the same. Neither a change of marker nor a change of extrapolation should change the surrounding physical flow. This is especially important when the corrections due to stretch and strain are comparable to the small displacement of the chosen surface.

Following Darrieus and Landau, the influence of the internal structure of the flame on its burning speed and on the jump conditions was derived by asymptotic methods. Sivashinsky~\cite{sivashinsky1976} obtained the burning speed of a flame of finite distortion in terms of the flow and the shape of the front, for large activation energy and Lewis numbers different from unity, and then an evolution equation for weak thermal expansion~\cite{sivashinsky1977a}. For near-equidiffusional flames the burning law was derived in the linear approximation by Pelce and Clavin~\cite{pelceclavin1982} and for finite-amplitude wrinkling by Matalon and Matkowsky~\cite{matalonmatkowsky1982} and Clavin and Joulin~\cite{clavinjoulin1983}; see also~\cite{clavinwilliams1982}. Clavin and Garcia~\cite{clavingarcia1983} took the temperature dependence of the diffusivities into account and Clavin and Nicoli~\cite{clavinnicoli1985} heat loss. Keller and Peters~\cite{kellerpeters1994} included both, and transient pressure, in an evolution equation for fronts of arbitrary shape. Effects of stoichiometry were considered in~\cite{matalon2003}. All these studies assume one-step chemistry. Clavin and Gra\~na-Otero~\cite{clavingrana2011} extended the theory to two-step Zeldovich--Li\~n\'an--Dold chain-branching kinetics, and the corresponding theory for flames governed by Darcy's law was developed in~\cite{rajamanickam2024,rajamanickam2026proci,rajamanickam2026darcy}.

The theories for near-equidiffusional flames, in which the Lewis number $\Le$ differs from unity by an amount of order $\beta^{-1}$, $\beta$ being the Zeldovich number, are first order in $\varepsilon$, the ratio of flame thickness to hydrodynamic length. Their burning law is linear in the flame stretch, with the \emph{Markstein number} as coefficient. In Sivashinsky's case~\cite{sivashinsky1976} $\Le-1$ is of order unity. The burning rate then varies by a relative amount of order one and obeys an evolution equation. Class et al.~\cite{class2003} united the two cases, $\Le-1=O(\beta^{-1})$ and $\Le-1=O(1)$, in a single model and, in an intermediate limit, found terms in the rate of change, the square and the surface Laplacian of stretch. Since the unified model retains together terms that belong to different limits, it is a composite of the two theories rather than a consistent asymptotic expansion in one of them. For near-equidiffusional flames the second-order law has not, to our knowledge, been given.

Two closely related questions motivate this study. The first concerns the next order: can the nonlinear Markstein law and the jump conditions be extended together, and what new physics appears? At first order the growth rate of a planar flame is $\sigma=\sigma_1k+\sigma_2k^2$. The first term is that of Darrieus and Landau. The second term was obtained for constant properties in~\cite{pelceclavin1982,matalonmatkowsky1982,frankelsivashinsky1982} and for temperature-dependent transport by Clavin and Garcia~\cite{clavingarcia1983}. This two-term expansion provides no short-wave cut-off when the Lewis number is sufficiently small. Bechtold and Matalon recently obtained the $k^3$ term by a linear analysis, either for a conductivity proportional to temperature or for zero Prandtl number~\cite{bechtoldmatalon2026}, and approximated the $k^4$ term from the marginal-stability curve~\cite{bechtoldmatalon2027}. A cubic term was introduced independently and at the same time, on phenomenological grounds, in~\cite{rajamanickam2026cubic}. Neither approach supplies a burning law. As Bechtold and Matalon remark, an expression for the flame speed at higher order is the more general route, and it is taken here. For disturbances of any wavelength the linear problem has no such explicit solution; for the reaction-sheet model with finite heat release it was solved numerically by Jackson and Kapila~\cite{jacksonkapila1984}. The numerical solution of the same problem serves here as the reference for the asymptotic results.

The second question concerns consistency of the representation itself, and thus the definition of the Markstein number. Its value depends on which surface inside the flame is called the front. Bechtold and Matalon~\cite{bechtoldmatalon2001} found that the mass flux inside the flame involves separate Markstein lengths for strain and curvature, which vary with location and coincide at the reaction sheet; see also~\cite{giannakopoulos2015,giannakopoulos2019}. Clavin and Gra\~na-Otero~\cite{clavingrana2011} showed that, when the flow is extrapolated to the front, the strain coefficient depends on that choice whereas the curvature coefficient does not, and stated that the final dynamics is unaffected. Class et al.~\cite{class2003} used a Gibbs construction, placing the surface where the excess mass vanishes. An expansion to second order requires settling the matter, because a displacement of the front by one flame thickness mixes contributions from successive orders.

Both questions are answered by the same device, an \emph{excess balance} of the Gibbs type that is not expanded until needed. The requirement that the theory be independent of where in the flame the front is placed then determines how the burning law and the jump conditions must be related. We call this requirement \emph{gauge invariance}, a term already used for displacements of the dividing surface in the thermodynamics of fluid interfaces~\cite{ottinger2009,savin2012}.

The distinction between what follows from conservation and what depends on chemistry is central. We first construct the interfacial description without specifying the kinetics. The conserved quantities stored and transported within the finite flame appear as surface excesses, rather than being discarded. These quantities and the jump conditions transform together under a change of surface. Only then do we compute the coefficients for a particular flame.

The paper proceeds from the general to the particular. The balance, its gauge invariance and the hierarchy of its moments are established in \S\ref{sec:excess} for any conserved quantity and without reference to the kinetics. They are consequences of conservation and geometry alone. In \S\ref{sec:first} the first-order theory is derived. Its form is shown to hold for general kinetics under stated conditions, while its coefficients are calculated for one-step chemistry of large activation energy. The remaining sections concern that model. Section~\ref{sec:second} gives the nonlinear theory to second order, \S\ref{sec:lin} the linear theory to arbitrary order and \S\ref{sec:ver} the verification. Section~\ref{sec:weak} treats small heat release, where an evolution equation is derived, and large departures from equidiffusion, where the burning rate acquires a memory. It also compares the theory with the unified model of Class et al.~\cite{class2003} and examines the linear stability of that model.

\section{Formulation}\label{sec:form}
The notation follows the corresponding theory under Darcy's law~\cite{rajamanickam2024}, which is here replaced by the Navier--Stokes equations. Lengths are scaled with the hydrodynamic length $L$, velocities with the planar burning speed $S_L$, time with $L/S_L$, and pressure with $\rho_uS_L^2$. Density, viscosity $\mu$ and conductivity $\lambda$ are scaled with their unburnt values, and $\theta=(T-T_u)/(T_b-T_u)$. With $\delta_L=D_u/S_L$,
\begin{equation}
\varepsilon=\delta_L/L\ll1 .
\end{equation}
Away from the reaction sheet the low-Mach-number equations are
\begin{align}
&\partial_t\rho+\nabla\cdot(\rho\vv)=0,\label{mass}\\
&\partial_t(\rho\vv)+\nabla\cdot(\rho\vv\otimes\vv+p\bm I-\varepsilon\Pran\,\bm\tau)=\rho\g,\label{mom}\\
&\partial_t(\rho\theta)+\nabla\cdot(\rho\vv\theta-\varepsilon\lambda\nabla\theta)=0,\label{en}\\
&\partial_t(\rho h)+\nabla\cdot\left[\rho\vv h-\varepsilon\lambda\nabla(h+l\theta)\right]=0,\label{enth}
\end{align}
with $\bm\tau=\mu(\nabla\vv+\nabla\vv^T-\tfrac23\nabla\cdot\vv\,\bm I)$, $\Pran=\mu_u/(\rho_uD_u)$ and $|\g|=gL/S_L^2$. Here $h$ is the scaled excess enthalpy representing a physical enthalpy departure of order $\beta^{-1}$ in the near-equidiffusional formulation, $l=\beta(\Le-1)$, and $\rho,\mu,\lambda$ are functions of $\theta$. For an ideal gas $\rho=1/(1+q\theta)$. The burnt density is $\rho_f$ and $r=1/\rho_f=1+q$. All computations in this paper use $\lambda=\mu=(1+q\theta)^{0.7}$ and $\Pran=0.7$, and $q=5$ unless $q$ is varied; only in comparisons with published results are the parameters those of the authors. At the reaction sheet $\theta$, $h$, $\vv$ and the stress are continuous, $\theta=1$ there and in the burnt gas, and
\begin{equation}
\varepsilon\lambda\,\n\cdot\nabla\theta|_{-}=e^{h_f/2},\quad
\jmp{\lambda\,\n\cdot\nabla(h+l\theta)}_{\rm sheet}=0 ,\label{sheet}
\end{equation}
where $h_f$ is the value of $h$ at the sheet, $\n$ is the unit normal pointing to the burnt gas, and $\jmp{\cdot}$ denotes the jump across a surface, the value on the burnt side minus that on the unburnt side. The limit $\beta\to\infty$ is thus taken first, at fixed $l$, and the expansion in $\varepsilon$ second. Terms of order $\varepsilon/\beta$ are not retained. They exceed the $O(\varepsilon^2)$ terms unless $\varepsilon\beta\gg1$, so for moderate $\beta$ the results are those of the near-equidiffusional model rather than of finite-rate chemistry.

\subsection{The front \texorpdfstring{$\Gamma$}{Gamma} and the reaction sheet}\label{sec:front}
Before deriving any interfacial equation it is necessary to distinguish the location of heat release from the surface used by the outer-flow model (Figure~\ref{figex}). For one-step chemistry of large activation energy the heat is released on a surface, the \emph{reaction sheet}, whose position is determined by the physics. For other kinetics the heat is released over a region of finite thickness, and no such surface is uniquely defined. Its place is then taken by a marker that follows the reactions, such as the surface of maximum heat release, of maximum production or consumption of an intermediate species, or of a crossover temperature. These markers lie within a flame thickness of one another, and by \S\ref{sec:excess} it does not matter for the predictions which of them is adopted. We speak of the reaction sheet in either case. The \emph{front} $\Gamma$ is the surface that represents the whole flame in the hydrodynamic theory; its position within the flame is ours to choose. We describe it by
\begin{equation}
\Gamma:\ G(\bm x,t)=0,\qquad \text{reaction sheet:}\ G=\varepsilon a,
\end{equation}
with $G<0$ in the unburnt and $G>0$ in the burnt gas. There are two distinct choices, which should not be confused.

(i) $G$ is the signed distance from $\Gamma$, so that $|\nabla G|=1$. We are free to choose this because only the level $G=0$ has a physical meaning. Replacing $G$ by $\Phi(G)$, with $\Phi(0)=0$ and $\Phi'>0$, relabels the other levels but leaves $\Gamma$, its normal $\nabla G/|\nabla G|$ and its normal velocity $-\partial_tG/|\nabla G|$ unchanged, and hence the physics; more generally, so does any $G$ with the same zero level and the same sign on each side. The signed distance is the most convenient member of this family.

(ii) The front lies within the flame, $a=O(1)$. This is a choice of a different kind: changing $a$ does not relabel the levels but moves $\Gamma$ itself, while the reaction sheet stays in place. Its consequences are the subject of \S\ref{sec:excess}. By (i) it is then at a distance $\varepsilon a$ ahead of the reaction sheet, or a distance $a$ in units of $\delta_L$; for $a=0$ the two coincide.

The general balance of \S\ref{sec:excess} allows $a$ to vary along the front and in time. The first-order theory of \S\ref{sec:first} is given for constant $a$, in order to show how the results depend on the choice. From \S\ref{sec:second} on we take $a=0$, which we call the \emph{reaction-sheet gauge}, unless stated otherwise.

A constant $a$ places the front, to leading order, on the isotherm $\theta=\theta_*$ for which
\begin{equation}
a=\int_{\theta_*}^1\frac{\lambda}{\theta}\,d\theta .\label{adef}
\end{equation}
Beyond leading order it does not, but only because of choice (i). With $G$ the distance, a constant $a$ means a constant distance from the reaction sheet, and since stretch thickens or thins the flame, the isotherms are not parallel surfaces. The two freedoms can be used differently. If the levels of $G$ within the preheat zone are chosen to be the isotherms,
\begin{equation}
G=\varepsilon\left[a-A(\theta)\right],\qquad A(\theta)=\int_\theta^1\frac{\lambda}{\vartheta}\,d\vartheta ,
\end{equation}
continued in any smooth way into the burnt gas, then $G=\varepsilon a$ is still the reaction sheet, $\theta=1$, and the front $G=0$ is the isotherm $\theta_*$ at every order. Since the planar flame has $A(\theta_0)=-\zeta$, this $G$ agrees with the distance at leading order, but $|\nabla G|\ne1$ beyond it, and the geometry of \S\ref{sec:excess} would contain $|\nabla G|$. Equivalently, $G$ may be kept as the distance and $a$ allowed to vary, $a=a_0+\varepsilon a_1(\bm x,t)+\dots$. By Proposition~2 these descriptions lead to the same physics. We keep the distance, for which the geometry is simplest, and a constant $a$.

Since $|\nabla G|=1$, the front has unit normal $\n=\nabla G$ and normal velocity $U=-\partial_tG$. The mass flux through it is $\md=\rho(\vv\cdot\n-U)$.

\subsection{Why the front is left unexpanded}\label{sec:unexpanded} In the theories of Matalon and Matkowsky~\cite{matalonmatkowsky1982} and of Keller and Peters~\cite{kellerpeters1994} the front is expanded as well, $G=G_0+\varepsilon G_1+\dots$, and the results of the first two orders are combined at the end. With an error $O(\varepsilon^2)$ the sum is an equation for $G_0+\varepsilon G_1$ as a whole, so that $G_1$ no longer appears separately. The burning law is then a relation for the actual front, as here, and nothing is lost. The recombination is essential. If the orders were solved one after the other, with the conditions imposed on $G_0=0$, a wrinkle growing as $\exp[(\sigma_1k+\varepsilon\sigma_2k^2)t]$ would be represented by $e^{\sigma_1kt}(1+\varepsilon\sigma_2k^2t)$, which fails when $\varepsilon k^2t=O(1)$. We therefore leave $G$ unexpanded from the outset. At first order the two routes are equivalent; at higher orders ours is shorter, since the flame structure is expanded and the geometry is not.

\section{Excess balance and its gauge invariance}\label{sec:excess}
\begin{figure}[!tb]
\centering\includegraphics[width=0.80\linewidth]{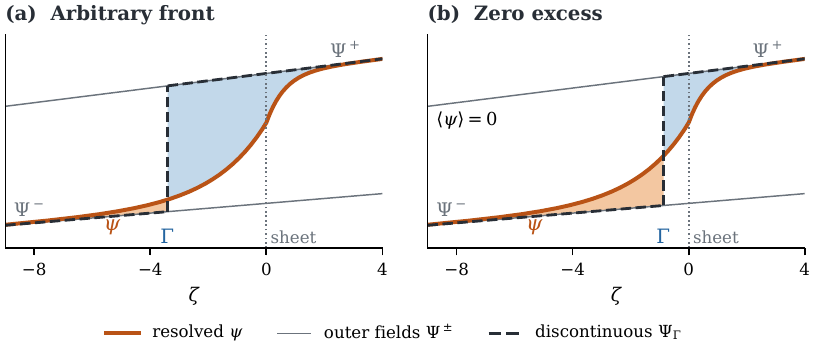}
\caption{Two descriptions of one resolved planar flame, for a conserved density $\psi$. Thin lines: the outer fields $\Psi^-$ and $\Psi^+$ of the hydrodynamic theory, continued into the flame. Dashed: the discontinuous description $\Psi_\Gamma$, which changes from one to the other at the front $\Gamma$. The signed areas between $\psi$ and $\Psi_\Gamma$ are the excess $\ex\psi$. (a) An arbitrary position of $\Gamma$. (b) The surface on which the excess vanishes (the Gibbs surface for $\psi$). The coordinate $\zeta$ is measured from the reaction sheet in units of $\delta_L$.}\label{figex}
\end{figure}
The interfacial balance is most easily understood as a difference between two descriptions of the same control volume: the resolved flame and the discontinuous outer model. It does not introduce a new conservation principle, but retains information about the mass, momentum, heat or species that is lost in replacing the first description by the second. The results of this section are not restricted to the model of \S\ref{sec:form}. They hold for any conserved quantity and any kinetics, provided that the flame is thin, and that its fields approach the outer fields exponentially on both sides. Sources may act in the outer flow. Gravity is one, and slow reactions in the burnt gas may be another, provided that they are included in the outer equations; reactions not so included must be completed within a distance of the order of the flame thickness. One-step kinetics is used from \S\ref{sec:first} on, where the coefficients are calculated.

\subsection{The balance}
\subsubsection{Resolved and extrapolated fields}
Let $\psi$ be the density of a conserved quantity, $\bm f$ its flux and $\omega$ its source, so that $\partial_t\psi+\nabla\cdot\bm f=\omega$ in the weak sense. Outside the flame $\psi$ and $\bm f$ reduce to the fields of the hydrodynamic theory, $(\Psi^-,\bm F^-)$ in the unburnt and $(\Psi^+,\bm F^+)$ in the burnt gas, which satisfy the same equation with sources $\Omega^\pm$. For mass, for example, $\psi=\rho$ and $\bm f=\rho\vv$, while $\Psi^-=1$, $\Psi^+=\rho_f$, $\bm F^\pm=\Psi^\pm\V^\pm$ and there is no source. For momentum the source is the weight, $\omega=\rho\g$ and $\Omega^\pm=\rho^\pm\g$. The outer fields are continued smoothly into the flame. For the front $\Gamma$ of \S\ref{sec:front}, placed anywhere within the flame, let $(\Psi_\Gamma,\bm F_\Gamma,\Omega_\Gamma)$ be the discontinuous fields equal to $(\Psi^-,\bm F^-,\Omega^-)$ on the unburnt side of $\Gamma$ and to $(\Psi^+,\bm F^+,\Omega^+)$ on the burnt side. Their jump across $\Gamma$ is $\jmp \Psi=\Psi^+-\Psi^-$, and likewise for $\bm F$. This is the flame as the hydrodynamic theory sees it (Fig.~\ref{figex}); $\psi-\Psi_\Gamma$, $\bm f-\bm F_\Gamma$ and $\omega-\Omega_\Gamma$ differ from zero only within the flame. 

\subsubsection{Geometry of the layer}
\begin{figure}[!tb]
\centering\includegraphics[width=0.80\linewidth]{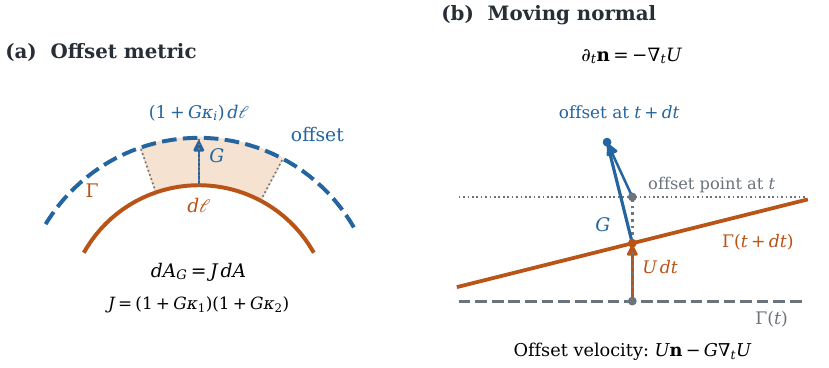}
\caption{Geometry used in the interfacial balance. (a) Normal offsets of a curved front. A tangential length along a principal direction is multiplied by $1+G\kappa_i$ on the offset surface; the corresponding area factor is $J$. (b) For non-uniform $U$, a normal turns as the front moves. A coordinate point at fixed $G$ consequently has the additional tangential velocity $-G\gt U$. The figure is a normal cross-section, not a streamline diagram.}\label{figgeom}
\end{figure}

A point near $\Gamma$ is written as $\bm x=\bm x_\Gamma+G\n$, where $\bm x_\Gamma$ is the nearest point of $\Gamma$ and $G=G(\bm x,t)$ the distance from it along the normal, positive towards the burnt gas. This is unambiguous as long as $|G|$ is smaller than the radii of curvature of $\Gamma$, beyond which neighbouring normals cross; the flame is thin enough for this to hold. Let $\gt$ be the gradient along $\Gamma$ and $\bm B=\nabla\n$ the curvature tensor, whose eigenvalues in the tangent plane are the principal curvatures $\kappa_1$ and $\kappa_2$. A patch of area $dA$ on $\Gamma$ corresponds to a patch of area $J\,dA$ at distance $G$, with
\begin{equation}
J=(1+G\kappa_1)(1+G\kappa_2)=1+G\,\dn+G^2K_G ,
\end{equation}
where $\dn=\kappa_1+\kappa_2$ and $K_G=\kappa_1\kappa_2$ is the Gaussian curvature. The volume element is $dV=J\,dG\,dA$. The factor $J$ is exact in the tubular neighbourhood of the front: moving along a principal direction on an offset surface changes lengths by $1+G\kappa_i$. The area is the product of the two length factors (Figure~\ref{figgeom}a).

\subsubsection{Three excesses and their conservation balance}
Define the excesses
\begin{align}
\ex{\psi}&=\int J(\psi-\Psi_\Gamma)dG,\quad \ex{\omega}=\int J(\omega-\Omega_\Gamma)dG,\label{exq}\\
\ex{\bm f_\parallel}&=\int J(\bm I+G\bm B)^{-1}\!\cdot\big[\bm f_t-\bm F_{\Gamma t}+G(\psi-\Psi_\Gamma)\gt U\big]dG.\nonumber
\end{align}
where the subscript $t$ on a vector, on $\nabla$ or on a coefficient denotes the part tangent to $\Gamma$; the derivative with respect to time is written $\partial_t$. The first, $\ex{\psi}$, is the amount of $\psi$ that the flame contains, per unit area of $\Gamma$, in excess of the discontinuous description, and $\ex{\omega}$ is the excess production. The third, $\ex{\bm f_\parallel}$, is the excess flux along the front. It contains the excess tangential flux itself, $\bm f_t-\bm F_{\Gamma t}$, and two effects of geometry. The factor $(\bm I+G\bm B)^{-1}$ accounts for the different distances along parallel surfaces. The term in $\gt U$, which is easily overlooked, accounts for the rotation of the normal. When the front moves with velocity $U\n$ its normal turns at the rate $-\gt U$ (Fig.~\ref{figgeom}b), so that a point at fixed distance $G$ moves with velocity
\begin{equation}
\frac{\partial}{\partial t}(\bm x_\Gamma+G\n)=U\n-G\gt U .\label{slide}
\end{equation}
Thus, even though the front itself moves purely along its normal, a point of fixed offset coordinate $G\ne0$ possesses the tangential velocity $-G\gt U$. The surfaces parallel to the front slide sideways, and the flux must be measured relative to them. Let $\partial_t^{\n}$ be the time derivative following the normal motion of $\Gamma$.
\begin{prop}
To all algebraic orders in $\varepsilon$, with the jumps evaluated on $\Gamma$,
\begin{equation}
\boxed{\underbrace{\jmp{\bm F\cdot\n-U\Psi}}_{\text{net outward flux}}
=\underbrace{\ex{\omega}}_{\text{production}}
-\underbrace{\partial_t^{\n}\ex{\psi}}_{\text{storage}} -\underbrace{U\dn\,\ex{\psi}}_{\text{area change}}
-\underbrace{\gt\cdot\ex{\bm f_\parallel}}_{\text{tangential transport}} .}\label{excess}
\end{equation}
\end{prop}
This has the same interpretation as a control-volume balance for a moving patch of the front. Since the area of a patch changes according to $\partial_t^{\n}dA=U\dn\,dA$,
\begin{equation}
\frac{1}{dA}\,\partial_t^{\n}\big(\ex\psi\,dA\big)=\partial_t^{\n}\ex\psi+U\dn\,\ex\psi ,\label{patch}
\end{equation}
so that the storage and area terms together are the rate of change of the excess contained in the patch. The net outward flux equals the excess produced inside the flame, less the rate of increase of the stored excess, less the contribution due to changing surface area, and less the excess transported out along the surface. For mass the source vanishes, but the other three terms do not generally vanish. For momentum a bulk gravitational force contributes the excess weight $\ex\rho\g$. In the limit of a discontinuity with no stored or transported excess, only the jump and a possible concentrated source remain.

\textit{Illustration: the mass flux.} For mass $\psi=\rho$, $\bm f=\rho\vv$ and $\omega=0$, and $\bm F\cdot\n-U\Psi$ is the mass flux $\Md=\rho(\V\cdot\n-U)$ of the outer flow through the front. To leading order the excess mass is carried along the front with the tangential velocity of the gas, $\ex{\bm f_\parallel}=\V_t\ex\rho$, and (\ref{excess}) becomes
\begin{equation}
\jmp{\Md}=-\partial_t^{\n}\ex\rho-U\dn\,\ex\rho-\gt\cdot(\V_t\ex\rho)=-(\Dt+\K)\ex\rho ,\label{massill}
\end{equation}
where $\Dt=\partial_t^{\n}+\V_t\cdot\gt$ and $\K=U\dn+\gt\cdot\V_t$ is the stretch. With $\Gamma$ on the reaction sheet the flame contains less mass than the discontinuous description, because the preheat zone is lighter than the unburnt gas, and $\ex\rho<0$. If the front is stretched, the deficit grows with the area, and more mass leaves the flame than enters it, $\Md^+>\Md^-$.

\subsubsection{Derivation from the local balance}

\textit{Proof.} With the Heaviside step function $H$, the outer description is $\Psi_\Gamma=\Psi^-+H(G)(\Psi^+-\Psi^-)$, and likewise for $\bm F_\Gamma$ and $\Omega_\Gamma$. Since $\partial_tG=-U$ and $\nabla G=\n$, the step satisfies $\partial_tH=-U\delta(G)$ and $\nabla H=\n\,\delta(G)$, and therefore
\begin{equation}
\partial_t\Psi_\Gamma+\nabla\cdot\bm F_\Gamma=\Omega_\Gamma+\jmp{\bm F\cdot\n-U\Psi}\,\delta(G).\label{dist}
\end{equation}
The discontinuous fields obey the conservation law with an additional source on $\Gamma$ equal to the jump. Subtraction of (\ref{dist}) from the law for the actual fields, multiplication by a smooth test function $\varphi$ of compact support and integration give
\begin{align}
\iint&\left[(\psi-\Psi_\Gamma)\partial_t\varphi+(\bm f-\bm F_\Gamma)\cdot\nabla\varphi+(\omega-\Omega_\Gamma)\varphi\right]dV\,dt\nonumber\\
&=\iint_\Gamma\jmp{\bm F\cdot\n-U\Psi}\,\varphi\,dA\,dt .\label{weak}
\end{align}
Near the flame choose $\varphi$ constant along normals, $\varphi=\varphi(\bm x_\Gamma,t)$, so that it collects the whole thickness of the flame at each point of the front. By (\ref{slide}) $\nabla\varphi=(\bm I+G\bm B)^{-1}\gt\varphi$ and $\partial_t\varphi|_{\bm x}=\partial_t^{\n}\varphi+G\gt U\cdot(\bm I+G\bm B)^{-1}\gt\varphi$. With $dV=J\,dG\,dA$ the left side becomes a surface integral of $\ex \psi\partial_t^{\n}\varphi+\ex{\bm f_\parallel}\cdot\gt\varphi+\ex\omega\varphi$. Integration by parts on the moving surface, with the change of area taken into account by (\ref{patch}), gives (\ref{excess}), since $\varphi$ is arbitrary. The integrals converge because $\psi-\Psi_\Gamma$ decays exponentially on both sides; for the model of \S\ref{sec:form} it vanishes altogether beyond the reaction sheet. The fields themselves need not be uniform there. On the scale of the flame the enthalpy $h$ in the burnt gas, for example, may grow as a polynomial in $G/\varepsilon$, since this is merely the Taylor expansion of its outer field, and it is removed by the subtraction of $\Psi_\Gamma$; only exponential growth, which no outer field can match, is excluded. Truncating the integrals at $|\zeta|=O(\ln\varepsilon^{-1})$, well inside the radius of curvature, causes errors smaller than any chosen power of $\varepsilon$. For momentum the statement applies to each Cartesian component, with the flux direction as the contracted index. $\square$

\subsection{Gauge invariance}
\begin{prop}
Let $\Gamma'$ be any other smooth surface within the flame, at a distance $O(\varepsilon)$ that may vary in space and time. Then (\ref{excess}) holds on $\Gamma'$, with the normal, velocity, curvature, jumps and excesses of $\Gamma'$, if and only if it holds on $\Gamma$.
\end{prop}
\textit{Proof.} Write (\ref{dist}) for each surface and subtract:
\begin{align}
&\partial_t(\Psi_{\Gamma'}-\Psi_\Gamma)+\nabla\cdot(\bm F_{\Gamma'}-\bm F_\Gamma)-(\Omega_{\Gamma'}-\Omega_\Gamma)\nonumber\\
&=\jmp{\bm F\cdot\n-U\Psi}_{\Gamma'}\delta_{\Gamma'}-\jmp{\bm F\cdot\n-U\Psi}_{\Gamma}\,\delta_\Gamma .\label{diff}
\end{align}
The two descriptions differ only in the region between $\Gamma$ and $\Gamma'$, which one assigns to the burnt gas and the other to the unburnt. By (\ref{diff}) the change in the contents, transport and production of this region is compensated exactly by the change in the jumps. Multiplied by $\varphi$ and integrated, (\ref{diff}) is the difference between (\ref{weak}) on $\Gamma'$ and on $\Gamma$, so that one holds if and only if the other does. $\square$

\textit{Meaning.} A finite-thickness flame may have identifiable physical markers (for example, a reaction sheet), but no particular marker is compulsory in the hydrodynamic description. Proposition 2 states that the same balance applies to every admissible choice. The front location is a \emph{gauge}: a choice made in the description, not a property of the flame. Three statements must be kept apart. The form of (\ref{excess}) is the same on every surface. The quantities in it, namely the jumps, the excesses and with them the Markstein numbers, differ from surface to surface. The flow outside the flame and the motion of the flame do not, because the changes of the jumps and of the excesses compensate. This is the sense in which the theory is gauge invariant.  In general, a Markstein coefficient must be quoted together with the dividing surface to which it refers (some particular combinations will prove invariant). A burning law cannot be used independently of the jump conditions for the same surface. The choice is free within the flame thickness, and only there; a displacement comparable with $L$ would invalidate the expansion.

\textit{Displacement of a planar front.} The simplest case shows how the compensation works. Let the outer states be uniform and move the front by a distance $d$ towards the unburnt gas. The layer between the old and the new position was counted as unburnt and is now counted as burnt, so that
\begin{equation}
\ex{\psi}_{\Gamma'}=\ex{\psi}_\Gamma+\int_{-d}^{0}(\Psi^--\Psi^+)\,dG=\ex{\psi}_\Gamma-d\,\jmp\Psi .\label{shift}
\end{equation}
This is the \emph{gauge transformation law} of the excess. For a curved flame it holds to leading order with $d=\varepsilon a$. For mass $\jmp\rho=\rho_f-1<0$, and the excess, which is negative at the reaction sheet, increases as the front is moved towards the unburnt gas. It vanishes on one surface, the \emph{Gibbs dividing surface}, whose choice amounts to fixing the gauge; we call it the \emph{Gibbs gauge}.

\textit{Why the classical conditions are insufficient.} Let the distance $d(t)$ now vary in time. The new front has velocity $U-\dot d$, so that the jump $\jmp{\bm F\cdot\n-U\Psi}$ increases by $\dot d\,\jmp\Psi$. If it vanished on the first front, it does not vanish on the second: the classical conditions $\jmp{\bm F\cdot\n-U\Psi}=0$ for mass and momentum cannot hold on both. But by (\ref{shift}) the term $-\partial_t\ex\psi$ also increases by $\dot d\,\jmp\Psi$, and (\ref{excess}) remains satisfied. The freedom to place the front thus requires the excesses, and restricts the form that the conditions at the front can take.

The local balance and its distributional representation are independent of the dividing surface. A consistent truncation through order $N$ therefore preserves this equivalence up to the omitted terms of order $\varepsilon^{N+1}$, provided the surface displacement and its derivatives respect the assumed hydrodynamic scales.

\subsection{Moments}
\textit{Origin of the successive orders.} With $G=\varepsilon\zeta$ and $\Delta\psi=\psi-\Psi_\Gamma$, (\ref{exq}) becomes
\begin{equation}
\ex{\psi}=\varepsilon\!\int\!\Delta\psi\,d\zeta+\varepsilon^2\dn\!\int\!\zeta\Delta\psi\,d\zeta+\varepsilon^3K_G\!\int\!\zeta^2\Delta\psi\,d\zeta .\label{moments}
\end{equation}
The zeroth moment, which gives the leading excess, says how much is stored in the flame. The first says how the excess is distributed on either side of the front, and enters with the sum of the curvatures. The second says how far it is spread from the front, and enters with the Gaussian curvature. There are no further terms, because a surface has only two principal curvatures. The flame structure is itself expanded, $\Delta\psi=\Delta\psi_0+\varepsilon\Delta\psi_1+\dots$, so that to second order
\begin{equation}
\ex\psi=\varepsilon\!\int\!\Delta\psi_0\,d\zeta+\varepsilon^2\!\int\!\left(\Delta\psi_1+\dn\,\zeta\Delta\psi_0\right)d\zeta .
\end{equation}
Since $\ex \psi$ and $\ex{\bm f_\parallel}$ are $O(\varepsilon)$ and the terms containing them in (\ref{excess}) are derivatives on the hydrodynamic scale, a theory of order $N$ requires moments up to the $(N-1)$th and the flame structure to order $N-1$. The second-order theory thus requires the flame structure only to first order.

\begin{figure}[!tb]
\centering\includegraphics[width=0.80\linewidth]{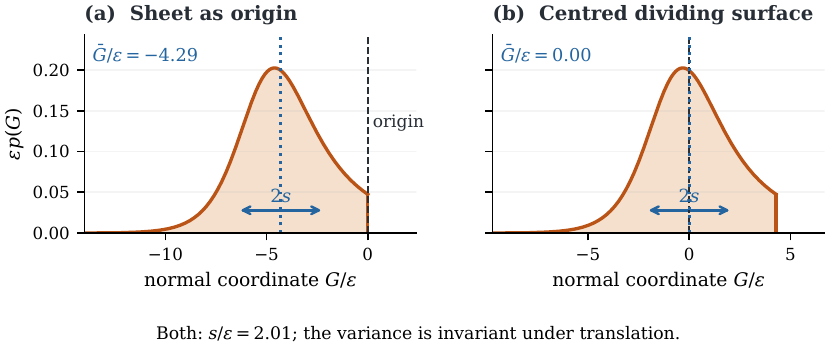}
\caption{The normalised derivative $p=\psi'/\jmp\Psi$ describes the distribution of a monotonic transition in the normal direction. Moving the reference surface changes its mean coordinate, not its width. The centred choice sets $E_0$ to zero; the variance is identical in both descriptions and determines the remaining $E_1$ through (\ref{var}). Illustration for the planar density profile.}\label{figmoment}
\end{figure}

\textit{What a displacement cannot remove.} A change of front can alter its apparent position but cannot remove its physical thickness. Figure~\ref{figmoment} illustrates this distinction. For a planar profile (constant $\n$) with constant outer states and nonzero jump, let
\begin{equation}
E_j=\int G^j\Delta\psi\,dG .
\end{equation}
These are moments in the unstretched coordinate $G=\varepsilon\zeta$, so that $E_j=O(\varepsilon^{j+1})$. A displacement of the front by a distance $d$ towards the unburnt gas gives
\begin{equation}
E_0\to E_0-d\,\jmp\Psi,\quad E_1\to E_1+d\,E_0-\tfrac12d^2\jmp\Psi ,\label{Eshift}
\end{equation}
so that each moment depends on the gauge. The combination $E_1+E_0^2/2\jmp\Psi$ does not, as can be checked by inserting (\ref{Eshift}): all terms in $d$ cancel. To see its meaning, regard $p(G)=\psi'/\jmp\Psi$, whose integral is unity, as a distribution of the transition over $G$, with
\begin{equation}
\bar G=\int G\,p\,dG,\qquad \mathrm{Var}(G)=\int(G-\bar G)^2p\,dG .\label{meanvar}
\end{equation}
A caution is needed here. Only if $\psi$ varies monotonically is $p$ positive, and only then are $\bar G$ and $\mathrm{Var}(G)$ a mean position and a variance in the usual sense. For a nonmonotonic profile (\ref{meanvar}) are merely definitions; the results below still hold, but $\mathrm{Var}(G)$ need not be positive. Integration by parts gives $E_0=-\jmp\Psi\,\bar G$ and $E_1=-\tfrac12\jmp\Psi\int G^2p\,dG$. Hence
\begin{equation}
E_1+\frac{E_0^2}{2\jmp\Psi}=-\tfrac12\jmp\Psi\,\mathrm{Var}(G) .\label{var}
\end{equation}
The square root of the variance is a measure of the thickness associated with the profile of $\psi$ (not necessarily the conventional thermal flame thickness). The zeroth moment locates the transition relative to the front; it can be set to zero by choosing the surface at $\bar G$, which is the Gibbs gauge for $\psi$. At that surface $E_1$ remains nonzero for a monotonic transition, because it is proportional to the variance. Thus no choice of dividing surface can make such a flame equivalent to an infinitely thin discontinuity at every order.

\subsubsection{A source concentrated at the reaction sheet}
The reaction source is counted differently. It is $O(\varepsilon^{-1})$ within the reaction layer, so that $\ex\omega=O(1)$. For one-step kinetics, with $\omega=\Omega_s\,\delta(G-\varepsilon a)$ for a constant $a$ on a sheet of strength $\Omega_s$ per unit of its own area,
\begin{equation}
\ex{\omega}=\Omega_s\,J(\varepsilon a)=\Omega_s\,(1+\varepsilon a\,\dn+\varepsilon^2a^2K_G),
\end{equation}
for constant $a$. The factor is the ratio of the area of the sheet to that of the front. A variable $a$ inclines the sheet to the front and adds $\tfrac12\varepsilon^2|\gt a|^2$ in the bracket. When the front is placed on the sheet, $\ex\omega=\Omega_s$ and all higher moments of the source vanish; those of density, momentum and enthalpy do not.

\subsection{Hierarchy of moments}
The balance (\ref{excess}) governs the zeroth moment of the excess. It is the first member of a hierarchy in which the higher moments appear. Besides the excess density, source and tangential flux we need the excess normal flux,
\begin{equation}
f_\perp=(\bm f-\bm F_\Gamma)\cdot\n-U(\psi-\Psi_\Gamma),\label{Fperp}
\end{equation}
which is measured relative to the moving front, not to an observer at rest. For mass it is $f_\perp=\md-\Md$, the actual mass flux at a point within the flame minus the mass flux extrapolated from the outer flow. The moments $\ex{G^j\psi}$, $\ex{G^j\omega}$ and $\ex{G^j\bm f_\parallel}$ are defined by a factor $G^j$ in the integrands of (\ref{exq}), and $\ex{G^jf_\perp}=\int J\,G^jf_\perp\,dG$.

\subsubsection{Planar front}
The origin of the hierarchy is seen most simply for a planar, tangentially uniform front moving with velocity $U(t)$. In the coordinate $G$ attached to it, the law for the excess fields is
\begin{equation}
\partial_t\Delta\psi+\partial_Gf_\perp=\Delta\omega-\jmp{\bm F\cdot\n-U\Psi}\,\delta(G),
\end{equation}
with $\Delta\omega=\omega-\Omega_\Gamma$. Integration over $G$ gives the planar form of (\ref{excess}). Multiply instead by $G^j$ with $j\ge1$ and integrate. The jump disappears, because $G^j\delta(G)=0$. The excess flux vanishes exponentially as $G\to\pm\infty$ on the scale of the flame, so that integration by parts leaves no boundary terms,
\begin{equation}
\int G^j\,\partial_Gf_\perp\,dG=-j\int G^{j-1}f_\perp\,dG ,
\end{equation}
and lowers the power of $G$ by one:
\begin{equation}
\frac{d}{dt}\ex{G^j\psi}=j\,\ex{G^{j-1}f_\perp}+\ex{G^j\omega}.
\end{equation}
The rate of change of each moment of the density is thus determined by the source and by the flux moment one order lower. The interfacial jump enters only the zeroth moment. All higher moments describe the redistribution of $\psi$ within the finite thickness of the flame.

\subsubsection{Curved front}
The change of area and the transport along the front enter exactly as in (\ref{excess}).
\begin{prop}
To all algebraic orders in $\varepsilon$, for $j\ge1$,
\begin{equation}
\boxed{(\partial_t^{\n}+U\dn)\ex{G^j\psi}+\gt\cdot\ex{G^j\bm f_\parallel} =j\,\ex{G^{j-1}f_\perp}+\ex{G^j\omega}.}\label{hier}
\end{equation}
\end{prop}
\textit{Proof.} The proof of Proposition 1 is repeated with the test function $G^j\varphi(\bm x_\Gamma,t)$. Here the choice of $G$ as the signed distance is especially convenient, since $\nabla G=\n$ and $\partial_tG=-U$ hold exactly and not only on $\Gamma$. The derivatives of the test function have two parts,
\begin{equation}
\begin{aligned}\nabla(G^j\varphi)&=j\,G^{j-1}\varphi\,\n+G^j\nabla\varphi,\\ \partial_t(G^j\varphi)&=-j\,G^{j-1}\varphi\,U+G^j\partial_t\varphi .\end{aligned}
\end{equation}
The second parts repeat the proof of Proposition 1 with the weight $G^j$. The first parts add to the integrand of (\ref{weak}) the term $j\,G^{j-1}\varphi\,[(\bm f-\bm F_\Gamma)\cdot\n-U(\psi-\Psi_\Gamma)]=j\,G^{j-1}\varphi\,f_\perp$, by the definition (\ref{Fperp}). The jump does not contribute, because the test function vanishes on $\Gamma$. $\square$

\subsubsection{Application to mass and closure}
The first member of (\ref{hier}) already supplies a part of the second-order theory. For mass there is no source, and to leading order the first moment is carried along the front with the tangential velocity $\V_t$ of the gas, $\ex{G\bm f_\parallel}=\V_t\ex{G\rho}$. Hence
\begin{equation}
\ex{f_\perp}=\left(\partial_t^{\n}+U\dn\right)\ex{G\rho}+\gt\cdot\left(\V_t\ex{G\rho}\right).
\end{equation}
This holds for any gauge. For a uniform mixture and a front at constant distance $\varepsilon a$ from the reaction sheet, $\ex{G\rho}$ is to leading order a constant of the planar flame, and
\begin{equation}
\ex{G\rho}=\text{const.}\quad\Rightarrow\quad\ex{f_\perp}=\left(U\dn+\gt\cdot\V_t\right)\ex{G\rho}=\K\,\ex{G\rho} .
\end{equation}
The excess normal mass flux is then the first moment of the density multiplied by the stretch of the front. This term appears in the momentum balance of \S\ref{sec:mom}, and is found here without knowledge of how the flame structure is perturbed.

\textit{Closure.} The hierarchy determines relations between density, flux and source moments but is not closed: higher equations require additional constitutive information about tangential transport, density and source profiles. In this it resembles the moment equations of kinetic theory. Closure requires the flame structure, that is, the kinetics, the transport properties and the momentum balance within the flame. It is there that the particular flame enters, and to this we now turn.

\section{First-order theory}\label{sec:first}
The conservation balance is now specialised to the near-equidiffusional model. This section recovers the classical first-order correction and explains how it must be used together with the jump conditions. It also identifies a convenient division of stretch that is meaningful independently of the observer. The front is placed at a \emph{constant} distance $\varepsilon a$ ahead of the reaction sheet throughout this section, except in \S\ref{sec:vara}, where $a$ may vary along the front and in time.

\subsection{Leading-order flame and the two contributions to stretch}
\begin{figure}[!tb]
\centering\includegraphics[width=0.81\linewidth]{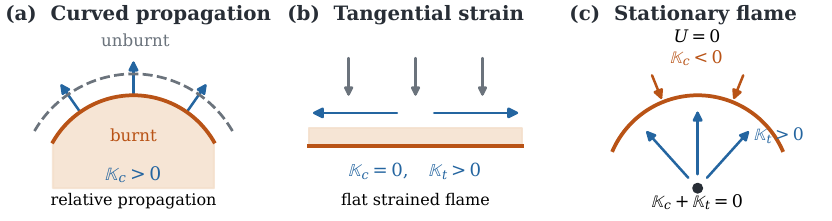}
\caption{Two Galilean-invariant contributions to stretch. (a) Propagation of a curved front relative to the gas, $\Kc=(U-V_n^-)\dn$. (b) Tangential straining of gas adjacent to a flat flame, $\Kt=(\bm I-\n\otimes\n):\nabla\V^-$. (c) A stationary spherical flame supplied by a point source: the gas expands radially between neighbouring streamlines as it approaches the front ($\Kt>0$), while the front propagates inwards relative to the gas ($\Kc<0$). At leading order the two are $\pm 2/\mathcal R$, with zero total stretch. Schematic signs correspond to the normal pointing towards the burnt gas.}\label{figstretch}
\end{figure}

At leading order $\Md=1$, $\jmp{\V\cdot\n}=-\jmp{P}=r-1$, the tangential velocity $\V_t$ is continuous, and in $\zeta<0$ (with $\zeta$ measured from the sheet) $\lambda_0\theta_0'=\theta_0$, $h_0=-l\theta_0\ln\theta_0$. The front carries the stretch
\begin{equation}
\K=U\,\dn+\gt\cdot\V_t=-\frac{\dn}{\rho}-\n\otimes\n:\nabla\V+O(\varepsilon),\label{stretch}
\end{equation}
which is the same on both sides at leading order. This is the \emph{material rate of change of a patch of flame area}, when that patch is transported tangentially with the gas. It is helpful to distinguish the relative propagation of a curved front from the deformation of the gas tangent to it. Figure~\ref{figstretch} illustrates these contributions, including a case in which they cancel. The derivative $\Dt=\partial_t^{\n}+\V_t\cdot\gt$ follows a point that moves with the front in the normal direction and with the gas in the tangential direction. The velocity of this point is $\W=\V_t+U\n$.

\subsection{First-order burning rate and jump coefficients}
The constants needed for the first-order model are
\begin{align}
&\mathcal{J}_1=\int_0^1\frac\lambda\theta\left[1-\rho(1-\theta)\right]d\theta,\qquad \NN=-\!\int_0^1\!\rho\lambda\ln\theta\,d\theta,\label{Hdef}\\
&\I(a)=\underbrace{\int_0^1\frac{\lambda(1-\rho)}{\theta}d\theta}_{\text{mass deficit of the preheat zone}}-\underbrace{(1-\rho_f)a}_{\text{displacement of the front}},\label{Idef}\\
&\Pi(a)=-\!\underbrace{\int_0^1\!\frac{\lambda}{\theta}\Big(\frac1\rho-1\Big)d\theta}_{\text{pressure drop by expansion}}+\underbrace{(r-1)a}_{\text{displacement}}+\underbrace{2\Pran\!\int_1^{r}\!\mu\,d(1/\rho)}_{\text{viscous stress}}.\label{Pidef}
\end{align}
The leading mass excess per unit area is $-\varepsilon\I$, while $\varepsilon\Pi$ is the isotropic excess tangential stress. Both may be evaluated from planar profiles; the latter is an effective surface stress arising from pressure and viscosity, not an imposed surface tension. The notation is that of~\cite{rajamanickam2026proci,rajamanickam2026darcy}: $\mathcal{M}$ denotes the coefficients of the burning law, $\mathcal{J}_i$ the integrals from which they are formed, which do not depend on $l$, and $\I$ the coefficients due to the excess mass. The origin of the burning coefficient is particularly transparent with the front on the reaction sheet ($a=0$). The thermal balance in the preheat zone gives
\begin{equation}\label{firstheat}
\Md^+=e^{h_f/2}-\varepsilon\K\int_{-\infty}^0\rho_0\theta_0\,d\zeta+O(\varepsilon^2).
\end{equation}
The first term is the rate of heat release at the sheet; the second is the heat needed to fill the preheat zone as its area changes. The enthalpy balance gives $h_f=-\varepsilon l\NN\K+O(\varepsilon^2)$; the integral in (\ref{firstheat}) is $\int_0^1\rho\lambda\,d\theta$ since $\lambda_0\theta_0'=\theta_0$. Hence $\Md^+=1-\varepsilon\HH\K$, with $\HH=\int_0^1\rho\lambda\,d\theta+\tfrac12l\NN$.

The extrapolated mass fluxes are related by mass conservation, not by equality: the leading stored mass is $-\varepsilon\I(0)$ and its tangential transport is $-\varepsilon\I(0)\V_t$. Their contribution in (\ref{excess}) gives $\Md^+-\Md^-=\varepsilon\I(0)\K$. Substitution yields $\Mc=\HH+\I(0)$, whose thermal and expansion terms combine into $\mathcal J_1$. Shifting the dividing surface by $\varepsilon a$ evaluates the upstream velocity at the new position, changing the strain coefficient but not the curvature coefficient. The two Markstein numbers for the displaced front are therefore
\begin{equation}
\Mc=\mathcal{J}_1+\tfrac12l\mathcal{J}_2,\qquad \Mt=\Mc-a.\label{Mdef}
\end{equation}
Thus $\Mc$ is gauge invariant and $\Mt$ is not.
\subsection{Interfacial equations}
The same construction applied to momentum yields the jump conditions. The leading momentum excess is $-\varepsilon\I\W$, convected tangentially at $\V_t$, and the stress excess is $\varepsilon\Pi(\bm I-\n\otimes\n)$. Inserting these into (\ref{excess}) and using the mass jump leaves an excess inertia proportional to acceleration relative to gravity, and a normal force from the surface divergence of the isotropic stress. For constant $a$ the conditions are
\begin{align}
&\boxed{\jmp{\Md}=\varepsilon\I\,\K,}\label{J1}\\
&\boxed{\jmp{\Md^2/\rho+P}-\varepsilon\Pran\,\n\cdot\jmp{\bm\tau}\cdot\n=\varepsilon\I\,\n\cdot(\Dt\W-\g)+\varepsilon\Pi\,\dn,}\label{J2}\\
&\boxed{\jmp{\V_t}-\varepsilon\Pran\,\jmp{\bm\tau\cdot\n}_t=\varepsilon\I\,(\Dt\W-\g)_t,}\label{J3}
\end{align}
in which $\Md=\rho(\V\cdot\n-U)$ and $\bm\tau$ are those of the outer flow. The burning law is
\begin{align}
&\boxed{\Md^-=1-\varepsilon\left(\Mc\,\Kc+\Mt\,\Kt\right),}\label{law1}\\
&\boxed{\Md^+=1-\varepsilon\left[\HH\,\Kc^++(\HH-\rho_fa)\,\Kt^+\right],}\nonumber
\end{align}
relative to the unburnt and the burnt gas, with $\HH=\Mc-\I(0)$. Here the stretch has been separated into two parts, $\K=\Kc+\Kt$, with
\begin{equation}
\Kc=(U-\V^-\!\cdot\n)\,\dn,\qquad \Kt=(\bm I-\n\otimes\n):\nabla\V^- ,\label{split}
\end{equation}
and $\Kc^+$, $\Kt^+$ the same quantities formed with $\V^+$. The first is the stretch due to propagation of the curved front relative to the gas ahead of it, and equals $-\Md^-\dn$; the second is the stretch due to strain of that gas in the tangent plane, and equals $-\n\otimes\n:\nabla\V^-$. The total is the same on either side of the flame to leading order, but its parts are not. In the reaction-sheet gauge, $a=0$, the two Markstein numbers (\ref{Mdef}) are equal, and their common value is the Clavin--Williams formula~\cite{clavinwilliams1982}, in the form given for temperature-dependent transport by Clavin and Garcia~\cite{clavingarcia1983}; see also~\cite{matalonmatkowsky1982,kellerpeters1994}. The curvature coefficient is independent of $a$ and the strain coefficient shifts by $-a$, in agreement with~\cite{clavinsearby2016,clavingrana2011}. The jump conditions shift with them.

\subsection{Gauge transformations and invariant combinations}
For a displacement of the front upstream by $\varepsilon a$ from the sheet, the four coefficients transform as $\Mc\to\Mc$, $\Mt\to\Mc-a$, $\I\to\I(0)-(1-\rho_f)a$, and $\Pi\to\Pi(0)+(r-1)a$. The curvature coefficient is independent of this choice, but a change in the strain coefficient must be accompanied by the changes in mass and stress excess. Three independent combinations of this four-coefficient model are invariant, namely
\begin{equation}
\boxed{\Mc,\qquad \Mt-\frac{\I}{1-\rho_f},\qquad \Pi+r\,\I} ,\label{inv}
\end{equation}
and for an ideal gas the second equals $\tfrac12l\NN$. The theory thus has four coefficients at first order, $\Mc$, $\Mt$, $\I$ and $\Pi$, but owing to the freedom of $a$ only these three combinations can be observed in the outer flow.

\begin{table}[!tb]
\centering
\caption{Two useful gauges. The numerical values are for $q=5$ and $l=0$.}\label{tab:two}
\renewcommand{\arraystretch}{1.2}\small
\begin{tabular}{lll}
\toprule
&Reaction-sheet gauge&Gibbs gauge\\\midrule
Position of the front&$a=0$&$a=a_g=\I(0)/(1-\rho_f)$\\
Burning law, $(1-\Md^-)/\varepsilon$&$\Mc\K$&$\Mc\Kc+\tfrac12l\NN\Kt$\\
\quad at $\Le=1$ depends on&total stretch $\K$&curved propagation $\Kc$ only\\
Mass-flux jump $\jmp{\Md}$&$\varepsilon\I(0)\K$&0\\
Excess inertia and weight&present&absent\\
Position $a$&0&4.29\\
$\Mc$, $\Mt$&4.29, 4.29&4.29, 0\\
$\I$, $\Pi$&3.58, 4.71&0, 26.19\\
Outer flow&\multicolumn{2}{c}{the same, to the order retained}\\\bottomrule
\end{tabular}
\end{table}

\textit{Two useful gauges.} Two choices are of particular interest and are compared in Table~\ref{tab:two}. In the \emph{reaction-sheet gauge}, $a=0$, the one-step flame has $\Mt=\Mc$ and the burning law involves the total stretch alone, $\Md^-=1-\varepsilon\Mc\K$, but the mass flux jumps. In the \emph{Gibbs gauge}, $a=a_g$ with
\begin{equation}
\I(a_g)=0,\qquad a_g=\frac{\I(0)}{1-\rho_f},
\end{equation}
the excess mass vanishes~\cite{class2003} and $\jmp{\Md}=0$; inertia and gravity disappear from (\ref{J2})--(\ref{J3}), and only the curvature term $\Pi$ survives. For an ideal gas $\I(0)=(1-\rho_f)\mathcal{J}_1$, so that $a_g=\mathcal{J}_1$, $\Mt(a_g)=\tfrac12l\NN$ and
\begin{equation}
\Md^-=1-\varepsilon\left(\Mc\,\Kc+\tfrac12l\NN\,\Kt\right).
\end{equation}
Strain then enters only through differential diffusion and, for $l=0$, the burning rate responds to curved propagation alone. Since $1-\rho=q\rho\theta$, the surface is also that of zero excess of $\rho\theta$, and it remains well defined as $q\to0$. The two descriptions look quite different, yet they describe the same flame, and neither is more correct than the other. No gauge removes all excesses: $\Pi$ remains at first order, and at second order the first moment of the density defect does not vanish with the zeroth, by (\ref{var}).

\textit{An example.} Consider a stationary flame around a point source, with the reaction sheet at radius $R$. There $\Kc=-\Kt=-2/R$, the stretch vanishes, and by (\ref{law1}) $\Md^-=1$. An observer who places the front at $R-\varepsilon a$ finds $\Md^-=1+2\varepsilon a/R$ from the same law. The two disagree about the burning rate but describe one flame: the mass flow $4\pi r^2\Md^-$ is the same.

\subsubsection{A locally varying dividing surface}\label{sec:vara}
When $a$ varies along the front and in time, the displacement also changes $\n$ by $\varepsilon\gt a$ and $U$ by $-\varepsilon\partial_t^{\n}a$. The upstream velocity is sampled at $\bm x_\Gamma-\varepsilon a\n$, so its normal component changes by $-\varepsilon a\partial_n V_n^-+\varepsilon\V_t\cdot\gt a$. In incompressible upstream flow $-\partial_n V_n^-=\Kt$. After subtracting the change of $U$, the mass flux changes by $\varepsilon(a\Kt+\Dt a)$. Similarly, differentiating the excess mass now differentiates $\I(a)$ as well. The complete set of first-order conditions, for a front whose distance $\varepsilon a(\bm x_\Gamma,t)$ from the reaction sheet varies along it and in time, is
\begin{align}
&\boxed{\jmp{\Md}=\varepsilon(\Dt+\K)\,\I,}\label{V1}\\
&\boxed{\jmp{\Md^2/\rho+P}-\varepsilon\Pran\,\n\cdot\jmp{\bm\tau}\cdot\n=\varepsilon\I\,\n\cdot(\Dt\W-\g)+\varepsilon\Pi\,\dn,}\label{V2}\\
&\boxed{\jmp{\V_t}-\varepsilon\Pran\,\jmp{\bm\tau\cdot\n}_t=\varepsilon\I\,(\Dt\W-\g)_t-\varepsilon\gt\Pi,}\label{V3}\\
&\boxed{\Md^-=1-\varepsilon\left(\Mc\,\Kc+\Mt\,\Kt\right)+\varepsilon\Dt a,}\label{vara}
\end{align}
with $\I$, $\Pi$ and $\Mt$ evaluated at the local $a$. Compared with (\ref{J1})--(\ref{law1}) there are three new terms. The excess mass varies along the front, which adds $\varepsilon\Dt\I$ to the mass jump. The surface divergence of $\Pi(\bm I-\n\otimes\n)$ includes its gradient, which adds $-\varepsilon\gt\Pi$ to the tangential momentum jump. The front moves relative to the reaction sheet, which adds $\varepsilon\Dt a$ to the burning rate. The normal momentum jump retains its form when the mass jump is eliminated. These terms follow from geometry and conservation alone; the flame structure supplies only the coefficients. All higher-order coefficient calculations below use the reaction-sheet gauge.

\textit{Flame markers in experiments and simulations.} This freedom is of practical importance. In experiments and direct numerical simulations the front is identified by an isotherm, by an isosurface of a species or of a progress variable, or by the edge of the OH layer, and each marker is a gauge. That the choice matters is well documented. In simulations of hydrogen--air flames the Markstein length was found to depend on the definition of the progress variable and on the value chosen~\cite{chakraborty2022}, and in simultaneous measurements of OH and temperature the two fields were spatially misaligned~\cite{bae2025}.

The present theory gives the size of the effect. For $q=5$, $l=0$ and unburnt gas at 300~K, the isotherms of 1500, 900, 600 and 400~K lie at $a=0.73$, 2.52, 3.82 and 5.34 flame thicknesses $\delta_L$ ahead of the reaction sheet. For all of them $\Mc=4.29$, but $\Mt=3.56$, 1.77, 0.48 and $-1.05$, respectively. The Gibbs gauge corresponds to 520~K. The strain Markstein number of one and the same flame may thus be reported as large, small or negative, depending on the isotherm. None of these values is wrong, provided that it is used with the jump conditions for the same surface; it is wrong to compare values that belong to different markers without converting them to one gauge, or to combine any of them, except that of the Gibbs gauge, with $\jmp{\Md}=0$. A comparison between markers should be based on the invariants (\ref{inv}).

An isotherm may be treated as a front of constant $a$ at this order. Stretch and curvature change its distance from the reaction sheet only by a relative amount $O(\varepsilon)$, so that $\varepsilon\Dt a=O(\varepsilon^2)$. The additional terms in (\ref{V1})--(\ref{vara}) are needed when the marker moves through the flame by a distance of order $\delta_L$, as may happen for an isosurface of an intermediate species where the composition or the intensity of burning varies along the front. These statements concern the burning rate extrapolated from the unburnt gas. A speed measured locally on the isotherm has different coefficients, given in~(\ref{iso}).

\subsection{What depends on the chemical mechanism?}
The form of (\ref{law1}) is not peculiar to one-step kinetics. If $\mathcal{F}_Y=\md Y-\lambda_YY'$ is the flux through the flame of a species or of heat, the quasi-planar structure satisfies, with $\zeta=G/\varepsilon$,
\begin{equation}
\begin{aligned}\mathcal{F}_Y'+\varepsilon\left(\K\rho Y+\dn\,\mathcal{F}_Y\right)&=\varepsilon\omega_Y,\\\md'+\varepsilon\left(\K\rho+\dn\,\md\right)&=0 .\end{aligned}\label{genk}
\end{equation}
For a nondegenerate planar travelling flame with no other imposed leading-order gradients or slow variables, the flow outside the flame enters these first-order equations only through $\K$ and $\dn$, and linearly. The upstream mass flux $\Md^-=1+\varepsilon\Md_1^-$ is therefore a linear combination of the two, which we write as
\begin{equation}
\Md_1^-=-\Mt\,\K+(\Mc-\Mt)\,\dn=-\Mc\Kc-\Mt\Kt ,
\end{equation}
since $\K=\Kc+\Kt$ and $\dn=-\Kc$ at leading order. Chemistry determines the two coefficients $\Mc$ and $\Mt$, not the two geometric scalars. This holds for flow at low Mach number with isotropic transport under the following conditions: the unburnt mixture is uniform and steady; a planar flame exists that is stable to disturbances of its internal structure (hydrodynamic instability is not excluded); its structure, including all slow chemical modes, adjusts on the transit time; and the burnt gas reaches equilibrium. The kinetics is otherwise arbitrary. If, for example, the composition of the mixture varies slowly, its rate of change contributes an additional term of order $\varepsilon$, and for $|l|\gg1$ the stored enthalpy is itself a slow mode (\S\ref{sec:svf}). Under these conditions any kinetics leads to a first-order law with two numbers $\Mc$ and $\Mt$, which transform as
\begin{equation}
\Mc(a)=\Mc(0),\qquad \Mt(a)=\Mt(0)-a ,
\end{equation}
where $a$ is measured from whichever marker takes the place of the reaction sheet. The choice
\begin{equation}
a_{\rm eq}=\Mt(0)-\Mc(0)
\end{equation}
makes $\Mt(a_{\rm eq})=\Mc(a_{\rm eq})$. There is consequently one surface on which the two numbers coincide, provided that the displacement required is of the order of the flame thickness. For adiabatic one-step kinetics $\Mc(0)=\Mt(0)$, so that $a_{\rm eq}=0$ and this surface is the reaction sheet itself. In general it has no such meaning: in the gauge attached to the reactions $\Mc\ne\Mt$, and both numbers are needed. The jump conditions (\ref{J1})--(\ref{J3}) also keep their form, with $\I$ and $\Pi$ obtained from the planar profiles. One addition is necessary. When the Lewis numbers differ from unity by $O(1)$, the burnt temperature and density respond to stretch at order $\varepsilon$, which introduces further coefficients. In the near-equidiffusional model this response is of order $\varepsilon/\beta$ and is neglected.

\textit{Origin of the coefficients.} To keep track of the origin of each effect the coefficients of the burning law ($\Mc$ and $\Mt$) and those of the jump conditions are given different symbols. In (\ref{J1})--(\ref{J3}) write $\Jm$, $\Jn$ and $\Jt$ for the factor $\I$ in the mass, normal-momentum and tangential-momentum jumps. They are equal in value, $\Jm=\Jn=\Jt=\I$, but act separately.

\subsection{Physical interpretation and choice of flame marker}
In the reaction-sheet gauge, $a=0$, the numbers coincide, $\Mc=\Mt$, and the burning law involves stretch alone. This is a property of adiabatic flames with one-step chemistry, all the heat being released at one sheet and the front placed there. It is not generic. Keller and Peters found different numbers in the presence of heat loss~\cite{kellerpeters1994}, and Clavin and Gra\~na-Otero for chain-branching kinetics~\cite{clavingrana2011,clavinsearby2016}. The two parts are therefore kept apart in what follows, and $\K$ is used as an abbreviation for their sum.

\textit{Galilean invariance of the decomposition.} The stretch is usually written as $\K=U\dn+\gt\cdot\V_t$, the first term being attributed to the motion of the front and the second to the tangential flow. This division depends on the observer. Let the same flame be viewed from a frame in which all velocities are increased by a constant $\bm c$. Then $U\to U+\bm c\cdot\n$ and, since $\gt\cdot\bm c_t=-(\bm c\cdot\n)\dn$,
\begin{equation}
\begin{aligned}
U\dn&\to U\dn+(\bm c\cdot\n)\dn,\\
\gt\cdot\V_t&\to\gt\cdot\V_t-(\bm c\cdot\n)\dn .
\end{aligned}\label{gal}
\end{equation}
Only the sum is invariant. The parts in (\ref{split}), in contrast, are separately invariant,
\begin{equation}
\Kc\to\Kc,\qquad\Kt\to\Kt,
\end{equation}
because $\Kc$ contains only the velocity of the front relative to the gas and $\Kt$ only the velocity gradient. The stationary flame around a point source, of radius $R$, is an example. To an observer at rest $U\dn$ and $\gt\cdot\V_t$ both vanish; to a moving observer they are equal and opposite, $\pm2(\bm c\cdot\n)/R$, and vary around the flame. To both, $\Kc=-2/R$ and $\Kt=2/R$. A burning law with different coefficients for the two parts must therefore be written in terms of $\Kc$ and $\Kt$. Written in terms of $U\dn$ and $\gt\cdot\V_t$ it would predict a burning rate that depends on the observer, and at second order, where the two parts act differently even for one-step chemistry, this cannot be avoided by the equality of $\Mc$ and $\Mt$.

Equation (\ref{split}) gives what $U\dn$ and $\gt\cdot\V_t$ become for an observer moving with the normal velocity of the gas just ahead of the flame. To leading order $\Kc=-\dn$ and $\Kt=-\n\otimes\n:\nabla\V^-$, the familiar contributions of curvature and strain~\cite{bechtoldmatalon2001,giannakopoulos2015}, which are also invariant; (\ref{split}) retains the property and the identity $\K=\Kc+\Kt$ exactly. Under Darcy's law the numbers differ even for one-step chemistry, and the correction was written as $-\Mc U\dn-\Mt\gt\cdot\V_t$ in~\cite{rajamanickam2026proci}. This is legitimate there, because the walls supply a preferred frame of reference.

\subsubsection{Local displacement speed and extrapolated burning rate} 
\begin{figure}[!tb]
\centering\includegraphics[width=0.78\linewidth]{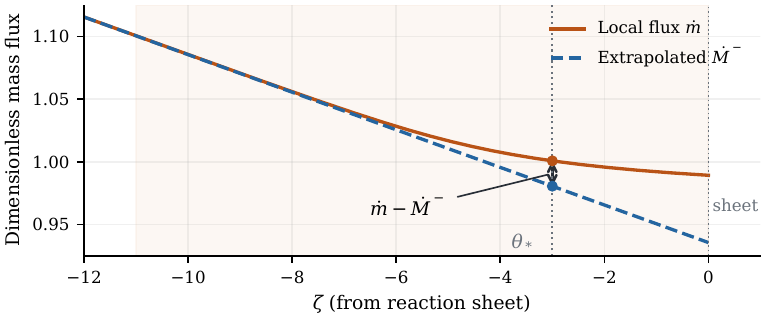}
\caption{Resolved displacement mass flux $\md$ versus the extrapolated unburnt flux $\Md^-$ for a stretched flame. The plotted curves are for $l=0$, an illustrative positive stretch $\varepsilon\K=0.015$ and zero mean curvature. At a chosen isotherm the difference is the cumulative mass deficit ahead of the marker multiplied by stretch; it is not a change in the physical flame.}\label{figdisplacement}
\end{figure}

Bechtold and Matalon~\cite{bechtoldmatalon2001} derived the density-weighted displacement speed at any location within the flame, and Giannakopoulos et al.~\cite{giannakopoulos2015,giannakopoulos2019} tested it by simulation for a range of isotherms $\theta_*$. It is a local mass flux $\md$, whereas $\Md^-$ is extrapolated from the unburnt gas, and the two differ by the mass deficit accumulated ahead of the isotherm. Indeed, subtracting outer from inner continuity at first order yields $\partial_\zeta(\md-\Md^-)=\varepsilon\K(1-\rho_0)$, so that their difference at a given isotherm is $\varepsilon\K\int_0^{\theta_*}\lambda(1-\rho)\,d\theta/\theta$. This is a difference between a resolved local quantity and an extrapolated hydrodynamic one, as illustrated in Figure~\ref{figdisplacement}. With the front on the isotherm, $\md=1-\varepsilon(\mathcal{L}_c\Kc+\mathcal{L}_t\Kt)$, where
\begin{equation}
\mathcal{L}_{c,t}=\mathcal{M}_{c,t}-\!\int_0^{\theta_*}\!\frac{\lambda(1-\rho)}{\theta}d\theta,\quad a=\!\int_{\theta_*}^1\!\frac{\lambda}{\theta}d\theta .\label{iso}
\end{equation}
This is their result. Both coefficients tend to $\HH$ as $\theta_*\to1$, whereas $\mathcal{L}_t\to-\infty$ as $\theta_*\to0$, from which Giannakopoulos et al.\ concluded that the displacement speed should be evaluated near the burnt side. That is sound advice for reading a single speed from resolved data, where the value must be insensitive to the isotherm. In the hydrodynamic theory no surface is preferred in this sense: the term $-a$ in $\Mt$ is compensated by those in (\ref{J1})--(\ref{J3}), and a front ahead of the sheet gives the same predictions provided that $\varepsilon a\ll1$.

\textit{Remark.} In the earlier theory for Darcy's law~\cite{rajamanickam2024} the mass flux was taken to be continuous, $\jmp{\Md}=0$, for arbitrary $a$. The jump should not have been ignored: by (\ref{J1}) the condition holds only in the Gibbs gauge. This has been remedied in~\cite{rajamanickam2026darcy}, where the corrected interfacial conditions are derived in the reaction-sheet gauge.

\section{Second-order theory}\label{sec:second}
We now retain terms through $O(\varepsilon^2)$ in the nonlinear burning law and jump conditions. Section~\ref{sec:excess} shows why only the first correction to the planar inner profiles is required: a first-order profile perturbation contributes at second order after integration across a layer of thickness $O(\varepsilon)$. The curvature of the integration measure gives a correction at that same order. By gauge invariance it suffices to use the reaction-sheet gauge, $a=0$; $\zeta$ and $G$ are measured from it. All inner integrals then extend over $\zeta<0$ only, since for $\zeta>0$ the inner and outer fields coincide.

\subsection{Flame structure to first order}
\subsubsection{Thermal deformation of the planar profile}
\begin{figure}[!tb]
\centering\includegraphics[width=0.80\linewidth]{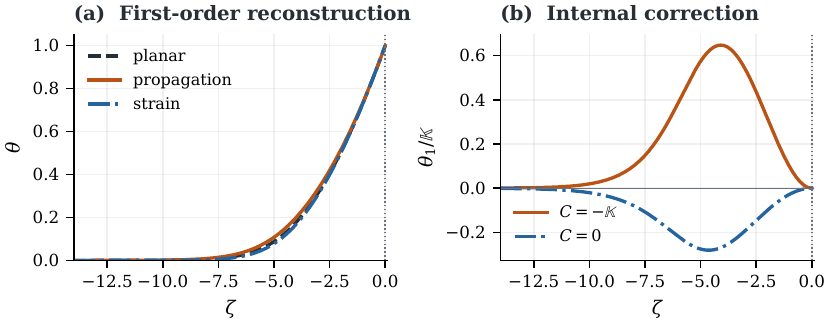}
\caption{Thermal profile deformation at first order. (a) The planar temperature rise (black) and the first-order profiles from (\ref{inner1}) for a purely curved propagation or purely tangential straining of equal positive stretch ($l=0$, $\varepsilon\K=0.035$). The sheet is fixed at $\zeta=0$ and all profiles have $\theta=1$ there. (b) The signed corrections $\theta_1/\K$ show directly the different effects on the preheat zone when $\dn=-\K$ (propagation) or $\dn=0$ (strain). These curves are first-order reconstructions, not new resolved-flame simulations.}\label{figthermal}
\end{figure}

Write $\md=1+\varepsilon\md_1+\cdots$, $\theta=\theta_0+\varepsilon\theta_1+\cdots$, $h=h_0+\varepsilon h_1+\cdots$. Let $R(\zeta)=\int_0^\zeta\rho_0\,d\zeta$, $S(\zeta)=\int_{-\infty}^\zeta\rho_0\theta_0\,d\zeta$, $\hat h=-\theta_0\ln\theta_0$ and $\hat S=\int_{-\infty}^\zeta\rho_0\hat h\,d\zeta$. These are cumulative integrals of the leading planar structure. Integrating continuity, $\md_1'=-\rho_0\K-\dn$, with $\md_1(0)=-\HH\K$ fixes the mass flux. Write $\theta_1=\theta_0'\xi$, so that $\theta_0+\varepsilon\theta_1=\theta_0(\zeta+\varepsilon\xi)+O(\varepsilon^2)$. The function $\xi$ describes a non-uniform displacement of temperature levels inside the flame, not a translation of the reaction sheet. The first correction to the thermal flux $\md\theta-\lambda\theta'$ is $\theta_0(\md_1-\xi')$. Integration of its balance gives $-\K S$ and hence $\xi'=\md_1+\K S/\theta_0$. Similarly, writing $h_1=h_0'\xi+l\K\eta$ separates the displacement of the enthalpy profile from its additional response to differential diffusion. Its first-order flux is $h_0(\md_1-\xi')+l\K(\eta-\lambda_0\eta')=-l\K\hat S$. Altogether,
\begin{align}
&\md_1=-\K(\HH+R)-\zeta\,\dn,\nonumber\\&\theta_1=\theta_0'\xi,\quad h_1=h_0'\xi+l\K\eta,\nonumber\\
&\xi=-\tfrac12\zeta^2\dn+\K\chi,\quad\chi(0)=0,\nonumber\\&\chi'=-\HH-R+S/\theta_0,\label{inner1}\\
&\lambda_0\eta'-\eta=\hat S-\hat hS/\theta_0,\quad \eta(0)=-\NN.\nonumber
\end{align}
Any property that is a function of $\theta$ alone is displaced by $\xi$: $\rho_1=\rho_0'\xi$, $\mu_1=\mu_0'\xi$ and $\lambda_1=\lambda_0'\xi$. This is the benefit of the displacement variable: one scalar correction controls all three profiles. The condition $\xi(0)=0$ keeps the temperature fixed on the reaction sheet; $\eta(0)=-\NN$ comes from the first-order enthalpy balance. The two terms in $\xi$ have distinct origins, curvature of the normal stream tube and total stretch, as illustrated in Figure~\ref{figthermal}.

\subsubsection{Tangential flow through the flame}
The tangential velocity relative to the moving coordinates is $\V_t+\varepsilon\bm w_1$, where $\V_t$ is the unburnt outer value at the front. Tangential momentum gives
\begin{equation}
\bm w_1'-\Pran(\mu_0\bm w_1')'=\gam+(1-\rho_0)\,\acc ,\label{w1}
\end{equation}
with two vectors tangent to the front,
\begin{equation}
\gam=\partial_n\V_t^-+\gt U-\bm B\cdot\V_t,\qquad \acc=(\Dt\W-\g)_t ,\label{gamb}
\end{equation}
respectively the shear of the unburnt gas relative to the front and the tangential acceleration of the front relative to gravity. The first contains the normal derivative of the upstream tangential velocity and the geometry of its moving normal coordinates. The second is the same acceleration for the whole unperturbed flame at this order; the term $(1-\rho_0)\acc$ arises because cold dense gas and hot light gas respond differently to the force maintaining that acceleration. These two sources of slip therefore act through different parts of the preheat zone. The solution is $\bm w_1=\omega_\gamma(\zeta)\gam+\omega_\alpha(\zeta)\acc$ with $\omega_\gamma\sim\zeta$, $\omega_\alpha\to0$ as $\zeta\to-\infty$. Matching of the shear to the burnt outer flow requires $\omega_\gamma'(0)=1$ and $\omega_\alpha'(0)=1-\rho_f$, which excludes the solution growing as $e^{\zeta/(\Pran\mu_f)}$ for $\zeta>0$. When $\mu$ is constant $\omega_\gamma=\zeta$. Both vectors are Galilean invariant: a constant velocity added to the front and the gas changes neither $\gam$ nor $\acc$, although $\V_t$ and $U$ change.

\textit{Four response functions.} Although the theory is nonlinear and three-dimensional, the response of the interior of the flame is described by only four scalar functions of the normal coordinate: $\chi(\zeta)$, the thermal deformation due to stretch; $\eta(\zeta)$, the additional response of the enthalpy due to differential diffusion; $\omega_\gamma(\zeta)$, the tangential motion induced by shear; and $\omega_\alpha(\zeta)$, that induced by acceleration. All four follow from one-dimensional calculations made once for a given mixture. The local curvature, stretch, shear and acceleration, $\dn$, $\K$, $\gam$ and $\acc$, enter only as the factors that multiply them in the actual three-dimensional flame.

\subsection{Burning law and mass jump}
\subsubsection{From inner profiles to interfacial balances}
At this order the temperature and enthalpy excesses contain the corrections due to both the deformation of the profiles and the curvature of the integration measure. Their surface fluxes contain the newly calculated relative tangential velocity. Integrating (\ref{en}) and (\ref{enth}) over the preheat zone with (\ref{sheet}) gives the burnt-side burning law, $\Md^+=\md(0)$,
\begin{align}
\Md^+&=1-\varepsilon\HH\K-\varepsilon^2\Big\{(\Dt+\K)\left[\HH_\kappa\dn-\HH_K\K\right]\nonumber\\
&\quad+\gt\cdot(\HH_\gamma\gam+\HH_\alpha\acc)-\ell_1\Dt\K+\ell_2\K^2\Big\},\label{law2p}\\
\ell_1&=\tfrac12l\lambda_f\rho_f\NN,\qquad \ell_2=\tfrac12l\NN\left(\HH-\tfrac14l\NN\right).\nonumber
\end{align}
The term in $\ell_1$ comes from the burnt gas. When the stretch varies in time so does the flame temperature, and the gas burnt earlier retains its earlier value. To leading order the outer enthalpy $H^+$ is carried with the gas, $\partial_nH^+=-\rho_f\Dt h_f$ with $h_f=-\varepsilon l\mathcal{J}_2\K$, and the conductive flux $-\varepsilon\lambda_f\partial_nH^+$ enters the balance for $h$. The mass jump supplies the other part of the burning law. For example, using (\ref{moments}) with the displaced density, $\rho_1=\rho_0'\xi$, gives
\begin{equation}
\ex\rho=-\varepsilon\I-\varepsilon^2(\I_\kappa\dn-\I_K\K).
\label{massstore}
\end{equation}
The curvature part is the sum of the $\zeta\Delta\rho_0$ moment of the integration measure and the curvature part of $\rho_0'\xi$; integration by parts combines the two. The tangential flux is $\V_t\ex\rho-\varepsilon^2(\I_\gamma\gam+\I_\alpha\acc)$, obtained by subtracting the extrapolated tangential motion from that in the layer. Relation (\ref{excess}) then gives
\begin{equation}
\boxed{\jmp{\Md}=\varepsilon\I\K+\varepsilon^2\big\{(\Dt+\K)\left[\I_\kappa\dn-\I_K\K\right] +\gt\cdot(\I_\gamma\gam+\I_\alpha\acc)\big\}.}\label{mass2}
\end{equation}
\subsubsection{The second-order burning law}
The difference between the burnt-side burning rate and the mass jump gives $\Md^-$ in the same form as (\ref{law2p}), with $\HH$ replaced by $\Mc=\HH+\I$ and each $\HH_i$ by $\mathcal{M}_i=\HH_i+\I_i$, $i=\kappa,K,\gamma,\alpha$. With $\K=\Kc+\Kt$ and $\dn=-\Kc/\Md^-$ it becomes the burning law relative to the unburnt gas,
\begin{equation}
\boxed{\begin{aligned}
\Md^-={}&1-\varepsilon(\Mc\Kc+\Mt\Kt)+\varepsilon^2\big[\mathcal{M}'_c\Dt\Kc+\mathcal{M}'_t\Dt\Kt\\
&+\mathcal{M}_{cc}\Kc^2+\mathcal{M}_{ct}\Kc\Kt+\mathcal{M}_{tt}\Kt^2-\gt\cdot(\mathcal{M}_\gamma\gam+\mathcal{M}_\alpha\acc)\big].
\end{aligned}}\label{law2}
\end{equation}
The seven second-order terms fall into three groups: two of unsteady stretch, $\Dt\Kc$ and $\Dt\Kt$; three of nonlinear (quadratic) stretch, $\Kc^2$, $\Kc\Kt$ and $\Kt^2$; and two of tangential transport, $\gt\cdot\gam$ and $\gt\cdot\acc$. Like $\Mc$, their coefficients are polynomials in $l$,
\begin{align}
\mathcal{M}'_t&=\mathcal{J}_5+\tfrac12l\left[\mathcal{J}_6-(\mathcal{J}_1-\lambda_f\rho_f)\mathcal{J}_2\right]-\tfrac14l^2\mathcal{J}_2^2,\nonumber\\
\mathcal{M}_{tt}&=\mathcal{J}_5+\tfrac12l\left[\mathcal{J}_6-(2\mathcal{J}_1-\I)\mathcal{J}_2\right]-\tfrac38l^2\mathcal{J}_2^2,\nonumber\\
\mathcal{M}'_c&=\mathcal{M}'_t+\mathcal{M}_\kappa,\quad \mathcal{M}_{cc}=\mathcal{M}_{tt}+\mathcal{M}_\kappa,\label{coefcs}\\
\mathcal{M}_{ct}&=\mathcal{M}_{cc}+\mathcal{M}_{tt},\quad \mathcal{M}_\kappa=-(\mathcal{J}_3+\tfrac12l\mathcal{J}_4),\nonumber\\
\mathcal{M}_\gamma&=-(\mathcal{J}_7+\tfrac12l\mathcal{J}_8),\quad \mathcal{M}_\alpha=-(\mathcal{J}_9-\tfrac12l\mathcal{J}_{10}),\nonumber
\end{align}
with $\I=\I(0)$. Let $\zeta(\theta)=-\int_\theta^1(\lambda/\theta)\,d\theta$ be the position in the planar flame, and let $X=\chi'+\tfrac12l\mathcal{J}_2$, which like $\eta$ is independent of $l$. The integrals are
\begin{align}
\mathcal{J}_3&=-2\!\int_0^1\!\frac{\lambda\zeta}\theta[1-\rho(1-\theta)]d\theta,&
\mathcal{J}_4&=2\!\int_0^1\!\rho\lambda\zeta\ln\theta\,d\theta,\nonumber\\
\mathcal{J}_5&=\int_0^1\!\frac{\lambda X}\theta[1-\rho(1-\theta)]d\theta,&
\mathcal{J}_6&=-\!\int_0^1\!\rho\lambda\Big(X\ln\theta+\frac\eta\theta\Big)d\theta,\label{coef}\\
\mathcal{J}_7&=\int_0^1\!\frac\lambda\theta[\rho(1-\theta)\omega_\gamma-\zeta]d\theta,&
\mathcal{J}_8&=\int_0^1\!\rho\lambda\,\omega_\gamma\ln\theta\,d\theta,\nonumber\\
\mathcal{J}_9&=\int_0^1\!\frac{\rho\lambda}\theta(1-\theta)\omega_\alpha\,d\theta,&
\mathcal{J}_{10}&=-\!\int_0^1\!\rho\lambda\,\omega_\alpha\ln\theta\,d\theta,\nonumber
\end{align}
and those in the mass jump are
\begin{align}
\I_\kappa&=2\!\int_0^1\!\frac{\lambda\zeta}\theta(1-\rho)d\theta,\quad \I_K=\int_0^1\!\frac\lambda\theta(1-\rho)\chi'd\theta,\nonumber\\
\I_\gamma&=\int_0^1\!\frac\lambda\theta(\zeta-\rho\,\omega_\gamma)d\theta,\quad \I_\alpha=-\!\int_0^1\!\frac{\rho\lambda}\theta\omega_\alpha\,d\theta.\label{Icoef}
\end{align}
The burnt-side coefficients follow from $\HH_i=\mathcal{M}_i-\I_i$, with $\mathcal{M}_K=\mathcal{M}'_t-\ell_1$. All ten $\mathcal{J}_i$ are positive in the cases computed. For $l=0$ the law involves only five of them: $\mathcal{M}'_t=\mathcal{M}_{tt}=\mathcal{J}_5$ and $\mathcal{M}'_c=\mathcal{M}_{cc}=\mathcal{J}_5-\mathcal{J}_3$, besides $\mathcal{J}_1$, $\mathcal{J}_7$ and $\mathcal{J}_9$. The coefficients of curvature and of tangential strain can even have opposite signs (Table~\ref{tab:coef}): for $l=0$, $\mathcal{M}_{cc}=-18.4$ and $\mathcal{M}_{tt}=4.1$. Equal diffusivities of heat and reactant therefore do not imply equal responses to curvature and strain beyond first order. Gravity affects the burning rate only through $\acc$.

\subsubsection{The burning law for one-step chemistry}\label{sec:onestep}
The relation $\mathcal{M}_{ct}=\mathcal{M}_{cc}+\mathcal{M}_{tt}$ in (\ref{coefcs}) is the second-order counterpart of $\Mc=\Mt$. With these two relations, special to adiabatic one-step chemistry in the reaction-sheet gauge, the burning law (\ref{law2}) becomes
\begin{equation}
\boxed{\begin{aligned}
\Md^-={}&1-\varepsilon\Mc\K+\varepsilon^2\big[\mathcal{M}'_c\Dt\Kc+\mathcal{M}'_t\Dt\Kt\\
&+\K\left(\mathcal{M}_{cc}\Kc+\mathcal{M}_{tt}\Kt\right)-\gt\cdot(\mathcal{M}_\gamma\gam+\mathcal{M}_\alpha\acc)\big],
\end{aligned}}\label{onestep}
\end{equation}
and all quadratic terms vanish with the total stretch. The reason is that for a steady flame with $U=0$, uniform along the front and without tangential flow, such as a spherical or cylindrical flame held by a point or line source, the right side of (\ref{excess}) for energy and enthalpy contains the source alone, so that $h_f=0$ and $\md(0)=1$ exactly, at any radius. This too rests on one-step chemistry with the front on the sheet. If heat is released or lost over a finite part of the flame, $\ex\omega$ has moments of its own by (\ref{excess})--(\ref{moments}). Separate first-order coefficients and independent quadratic products are then possible, as is a Gaussian-curvature contribution to the burning rate even in the reaction-sheet gauge; their presence or absence must be determined by the chemistry rather than by symmetry alone. Table~\ref{tab:coef} lists typical values. Some of the coefficients are considerably larger than $\Mc$, which limits the range of $\varepsilon$ in which a truncated expansion is useful.

\subsubsection{Dimensional form for flame modelling} Let all quantities now be dimensional, and let $S_T=\V^-\!\cdot\n-U$ be the local burning speed relative to the unburnt gas, extrapolated to the reaction sheet. Then (\ref{law2}) reads
\begin{equation}
\boxed{\begin{aligned}
S_T={}&S_L-\delta_L\left(\Mc\,\Kc+\Mt\,\Kt\right)+\frac{\delta_L^2}{S_L}\big[\mathcal{M}'_c\,\Dt\Kc+\mathcal{M}'_t\,\Dt\Kt\\
&+\mathcal{M}_{cc}\Kc^2+\mathcal{M}_{ct}\Kc\Kt+\mathcal{M}_{tt}\Kt^2-\gt\cdot(S_L\mathcal{M}_\gamma\gam+\mathcal{M}_\alpha\acc)\big].
\end{aligned}}\label{dimlaw}
\end{equation}
where $\Kc=-S_T\dn$ and $\Kt=(\bm I-\n\otimes\n):\nabla\V^-$ are in s$^{-1}$, $\n$ points to the burnt gas, $\gam$ is a shear rate, $\acc$ an acceleration, and $\delta_L=D_u/S_L$ is the diffusive thickness and not that based on the maximum temperature gradient. The length $L$ drops out. The law is implicit, because $S_T$ also appears in $\Kc$. To the accuracy of the theory it suffices to use $S_T=S_L-\delta_L(\Mc\Kc+\Mt\Kt)$ in the first-order term and $S_T=S_L$ in those of second order. The law then becomes explicit: $\Kc$ is replaced everywhere by $-S_L\dn$, $\mathcal{M}_{cc}$ by $\mathcal{M}_{cc}+\Mc^2$ and $\mathcal{M}_{ct}$ by $\mathcal{M}_{ct}+\Mc\Mt$. Solving (\ref{dimlaw}) as a quadratic equation for $S_T$ is no more accurate, and its second root has no physical meaning. The Markstein lengths are $\Mc\delta_L$ and $\Mt\delta_L$, and the corrections are small if the stretch varies little during the transit time $\delta_L/S_L$ and $\delta_L|\K|/S_L\ll1$.

\begin{table}[!tb]
\caption{\label{tab:coef}Coefficients of the burning law (\ref{law2}) at the reaction sheet. The integrals $\mathcal{J}_1$ to $\mathcal{J}_{10}$ are $4.295$, $0.818$, $22.50$, $7.108$, $4.054$, $2.849$, $12.83$, $2.936$, $3.659$ and $1.504$, and $\I(0)=3.579$.}
\centering\small\setlength{\tabcolsep}{3pt}
\begin{tabular*}{\columnwidth}{@{\extracolsep{\fill}}rcccccccc}
\toprule
$l$&$\Mc=\Mt$&$\mathcal{M}'_c$&$\mathcal{M}'_t$&$\mathcal{M}_{cc}$&$\mathcal{M}_{ct}$&$\mathcal{M}_{tt}$&$\mathcal{M}_\gamma$&$\mathcal{M}_\alpha$\\ \midrule
$-2$&$3.48$&$-11.8$&$3.6$&$-11.1$&$-6.8$&$4.3$&$-9.9$&$-5.2$\\
$0$&$4.29$&$-18.4$&$4.1$&$-18.4$&$-14.4$&$4.1$&$-12.8$&$-3.7$\\
$2$&$5.11$&$-26.4$&$3.2$&$-27.8$&$-26.0$&$1.8$&$-15.8$&$-2.1$\\ \bottomrule
\end{tabular*}
\end{table}

\subsection{Physical meaning of the terms}
We interpret the law in its one-step form (\ref{onestep}), first for $l=0$, when it is a heat balance. Let $\mathcal E$ be the heat stored in the preheat zone per unit area of front, including the share of the gas expelled from it by expansion, and $\bm{\mathcal Q}$ the heat carried along the front by gas that slips relative to it. Since $\mathcal{M}'_c=\mathcal{M}_{cc}$ and $\mathcal{M}'_t=\mathcal{M}_{tt}$ for $l=0$, (\ref{onestep}) is
\begin{equation}
\Md^-=1-(\Dt+\K)\,\mathcal E-\gt\cdot\bm{\mathcal Q},\label{store}
\end{equation}
with $\mathcal E=\varepsilon\Mc-\varepsilon^2(\mathcal{M}_{cc}\Kc+\mathcal{M}_{tt}\Kt)$ and $\bm{\mathcal Q}=\varepsilon^2(\mathcal{M}_\gamma\gam+\mathcal{M}_\alpha\acc)$. This form rests on one-step chemistry; without the relations of \S\ref{sec:onestep} the terms do not combine into a single store. The flame must fill the store on newly created front and replace the heat lost sideways.

\begin{figure}[!tb]
\centering\includegraphics[width=0.82\linewidth]{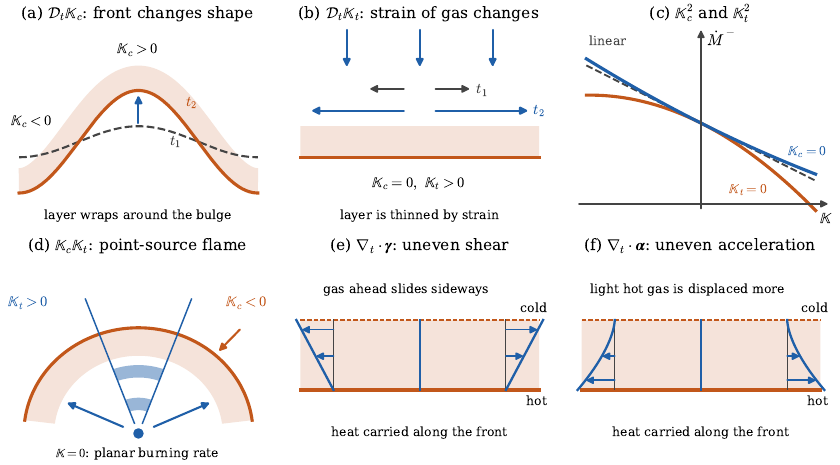}
\caption{Schematic illustration of the second-order terms. The solid curve in (a), (b), (d)--(f) is the reaction sheet and the shaded region the preheat zone. (a) A sharpening wrinkle at two times. (b) Flat flame with tangential strain increasing in time. (c) Burning law for $\Kc$ alone and for $\Kt$ alone, with rates of change omitted, for $l=0$; dashed: first order. (d) Stationary flame around a point source; the dark patches show one gas element at two times. (e) Slip caused by shear of the unburnt flow. (f) Slip caused by tangential acceleration.\label{figterms}}
\end{figure}

At first order the store is that of the planar flame, and it matters only how fast the front area grows, not why. At second order the store itself responds, and the two parts of the stretch change it in opposite directions. Where the front bulges towards the unburnt gas, $\Kc>0$, the preheat zone wraps around the outside of the bulge, its volume per unit area of front is larger, and it holds more heat: positive $\Kc$ increases $\mathcal E$ ($\mathcal{M}_{cc}<0$). Where the gas is strained along the front, $\Kt>0$, the zone is thinned and holds less: positive $\Kt$ reduces $\mathcal E$ ($\mathcal{M}_{tt}>0$). The two mechanisms of stretch thus become distinguishable at second order, even for equidiffusional flames. Figure~\ref{figterms} illustrates the separate effects.

(a) \textit{Unsteady curvature, $\Dt\Kc$.} At the crest of a wrinkle that sharpens, $\Kc$ grows and the store has to be enlarged. The heat for this is taken from the flame, and the burning rate is lower than that of a steady flame of the same shape; in a wrinkle that relaxes the store is released and the rate is higher. Two wrinkles of the same instantaneous curvature therefore burn differently if one is growing and the other decaying. This is an effect of the finite response time of the preheat zone. In the troughs, where $\Kc<0$, the signs are reversed.

(b) \textit{Unsteady strain, $\Dt\Kt$.} The opposite happens in a flat flame under increasing strain. The preheat zone becomes thinner and releases a part of its heat, so that the correction is positive ($\mathcal{M}'_t=4.1$). The burning rate need not exceed the planar value; the correction only offsets a part of the ordinary Markstein reduction $-\varepsilon\Mc\Kt$. Again a developing flame differs from a steady one under the same instantaneous stretch.

(c) \textit{Nonlinear stretch, $\Kc^2$ and $\Kt^2$.} In steady stretch the modified store has to be supplied to the new front area. For curved propagation or tangential strain alone (\ref{onestep}) reduces to
\begin{equation}
\Md^-=1-\varepsilon\Mc\Kc+\varepsilon^2\mathcal{M}_{cc}\Kc^2,\qquad
\Md^-=1-\varepsilon\Mc\Kt+\varepsilon^2\mathcal{M}_{tt}\Kt^2 .
\end{equation}
The two curves have a common tangent and depart from it in opposite directions (Figure~\ref{figterms}c). This has a consequence for experiments. A counterflow flame has $\Kc=0$ and measures $\mathcal{M}_{tt}$; a spherically expanding flame involves $\Kc$, in general together with $\Kt$ and the rates of change. A nonlinear relation between burning rate and stretch inferred from one cannot be transferred to the other.

(d) \textit{Interaction, $\Kc\Kt$.} The stationary spherical flame around a point source gives the clearest interpretation. The gas elements widen as they approach the front, $\Kt>0$, although the gas has no velocity along it, and the front propagates inwards relative to the gas, $\Kc=-\Kt<0$. The store differs from that of the planar flame, but it is constant in time and the front area does not grow, so that no heat is needed to replenish it. The quadratic terms must therefore cancel, $\K(\mathcal{M}_{cc}\Kc+\mathcal{M}_{tt}\Kt)=0$. This is the physical content of the identity $\mathcal{M}_{ct}=\mathcal{M}_{cc}+\mathcal{M}_{tt}$.

(e) \textit{Nonuniform shear, $\gt\cdot\gam$.} If the unburnt flow is sheared relative to the front, the gas in the cooler part of the preheat zone slides along it and carries heat. A uniform slip brings in as much heat as it removes; only its divergence affects the local balance. Shear can thus change the burning rate where the stretch, and with it every law based on stretch alone, does not change.

(f) \textit{Nonuniform acceleration, $\gt\cdot\acc$.} Hot light gas and cold dense gas respond differently to a tangential pressure gradient. The hot part of the zone slips and redistributes the stored heat, and again only the divergence matters. By (\ref{gamb}) gravity enters only through the acceleration of the front relative to it. This correction is of fluid-mechanical origin and has no counterpart in the Markstein law.

For $l\ne0$ there is a second store, that of excess enthalpy. It is filled and transported in the same manner as the heat, but it acts in addition on the reaction rate through the flame temperature; this gives the terms in $l$ in (\ref{coefcs}). The signs in Table~\ref{tab:coef} are unchanged for $|l|\le2$, but $\mathcal{M}_{tt}$ becomes negative at larger $l$. For $|l|\gg1$ the terms quadratic in $l$ combine into
\begin{equation}
-\varepsilon^2\left(\tfrac12l\NN\right)^2\left(\Dt\K+\tfrac32\K^2\right),\label{lsq}
\end{equation}
in which only the total stretch appears. This is the result (4.58) of Class et al.~\cite{class2003}, an independent check of the terms in $l^2$ in (\ref{coefcs}). It holds in the regime common to the two theories; when $\varepsilon|l|$ is not small the memory law of \S\ref{sec:svf} is needed.

\textit{Summary.} The successive approximations have a simple physical picture. In the theory of Darrieus and Landau the front has no internal store. In the Markstein approximation it carries a fixed store, that of the planar flame, and only the growth of area matters. At second order the store is deformed by the flow and the geometry, and heat is carried along the front. This explains why a single coefficient suffices at first order for one-step chemistry, and which mechanisms the Markstein approximation necessarily misses.

\subsection{Momentum jumps}\label{sec:mom}
The burning law by itself is not a complete second-order flame model. The flow responds to mass, momentum and stress stored within the preheat layer, and their jump conditions must be retained to the same order as the burning law. Relation (\ref{excess}) with $\psi=\rho\vv$ gives
\begin{equation}
\boxed{\jmp{\Md\V+P\n-\varepsilon\Pran\,\bm\tau\cdot\n}=-(\partial_t^{\n}+U\dn)\ex{\rho\vv} -\gt\cdot\ex{\bm f_\parallel}+\ex{\rho}\g,}\label{mom2}
\end{equation}
where, to second order,
\begin{align}
\ex{\rho}&=-\varepsilon\I-\varepsilon^2\left(\I_\kappa\dn-\I_K\K\right),\nonumber\\
\ex{\rho\vv}&=\ex{\rho}\W-\varepsilon^2\big[\I_\gamma\gam+\I_\alpha\acc-\tfrac12\I_\kappa(\gt U-\bm B\cdot\V_t-\K\,\n)\big],\label{momex}\\
\ex{\bm f_\parallel}&=\V_t\otimes\ex{\rho\vv}-\varepsilon^2(\I_\gamma\gam+\I_\alpha\acc)\otimes\W-\tfrac12\varepsilon^2\I_\kappa\,\acc\otimes\n+\ex{\bm\Sigma}.\nonumber
\end{align}
The first expression is the density excess (\ref{massstore}). The second decomposes the momentum stored in the flame into convection of that mass at the front velocity $\W$, relative tangential slip, and a contribution from the deformation of the moving normal coordinates. Its normal excess-flux contribution is $-\tfrac12\varepsilon^2\I_\kappa\K\n$, as was obtained directly from the first moment of mass conservation in \S\ref{sec:excess}. The third expression describes transport of momentum along the front; in its dyads the first vector gives the direction of transport, with which the surface divergence is contracted. The first two terms are convective: the stored momentum is carried with the tangential velocity $\V_t$ of the gas, and the slip carries the momentum of the front. The third is the flux of normal momentum along the front, in which convection by the slip is combined with the accompanying viscous shear stress. The last term is the excess mechanical stress within the thickness of the flame, and it contains the new fluid mechanics. With the tangential projection tensor $\bm P=\bm I-\n\otimes\n$, it is
\begin{equation}
\ex{\bm\Sigma}=\varepsilon\Pi\bm P+\varepsilon^2\left(\Sigma\,\bm P-\Lambda\bm B-2\Pran\,\bm\Xi\right),\label{sigten}
\end{equation}
with $\sg=1-1/\rho_0+2\Pran\mu_0(1/\rho_0)'$, $\Pi=\int\sg$, $\Lambda=\int\zeta\sg$ and
\begin{align}
\Sigma&=-\tfrac12\I_\kappa \alpha_n-\!\int\!\Big[2\Big(\frac{\md_1}{\rho_0}-\Md_1\Big)+\Big(\frac1{\rho_0}\Big)'\xi\Big]\label{sigma1}\\
&\quad+2\Pran\!\int\!\Big[\mu_0v_1'+\mu_0'\xi\Big(\frac1{\rho_0}\Big)'+\dn+\K\Big],\nonumber\\
\bm\Xi&=\int\left[(\mu_0-1)\,\bm E+\Big(\frac{\mu_0}{\rho_0}-1\Big)\bm B\right].\nonumber
\end{align}
Here $\alpha_n=\n\cdot(\Dt\W-\g)$, $\bm E=\mathrm{sym}(\bm P\cdot\gt\V_t\cdot\bm P)+U\bm B$ is the surface rate-of-strain tensor of the front, $v_1=\md_1/\rho_0+(1/\rho_0)'\xi$, and $\Md_1=\md_1+\K\int_{-\infty}^\zeta(\rho_0-1)d\zeta$ is the outer unburnt flux. These expressions hold for finite slopes in three dimensions. 

At first order the flame behaves as an interface with the isotropic surface stress $\varepsilon\Pi\bm P$. At second order this picture becomes richer. The three second-order stress terms in (\ref{sigten}) have different origins: $\Sigma$ is the correction to the isotropic surface stress; $-\Lambda\bm B$ reflects the geometry of transport across a finite layer; and $-2\Pran\bm\Xi$ is the excess of tangential viscous stress. The last involves the whole tensor $\bm E$, whose trace is precisely the total stretch,
\begin{equation}
\mathrm{tr}\,\bm E=\gt\cdot\V_t+U\dn=\K .
\end{equation}
At first order only this scalar rate of change of area is needed. At second order the tensor matters, because deformations of the same area rate but in different tangential directions produce different viscous stresses. This is a further reason why no scalar Markstein number can describe the complete fluid dynamics of a flame of finite thickness.

To see why the curvature tensor survives rather than just its trace, introduce the relative normal momentum flux $Q=p+\md^2/\rho-\varepsilon\Pran\tau_{nn}$. The first-order normal momentum equation gives
\begin{equation}
\partial_\zeta(Q_1-Q_1^-)= (1-\rho_0)\alpha_n+\dn\,\sg .
\label{normalQ}
\end{equation}
Here $Q_1^-$ is the extrapolated upstream value. Matching to zero difference upstream and integrating over the preheat zone yields $-\tfrac12\I_\kappa \alpha_n-\Lambda\dn$. The curvature part $-\Lambda\dn\bm P$ cancels the isotropic part of the metric correction $\Lambda(\dn\bm P-\bm B)$, leaving $-\Lambda\bm B$. Through $-\gt\cdot(-\Lambda\bm B)$ the normal momentum jump contains $-\Lambda\bm B\!:\!\bm B$, with $\bm B\!:\!\bm B=(\dn)^2-2K_G$. Unlike the burning law in the reaction-sheet gauge, it distinguishes surfaces of equal mean and different Gaussian curvature.

\subsubsection{Closed second-order front model}
Equations (\ref{law2}), (\ref{mass2}) and (\ref{mom2}), with the incompressible Navier--Stokes equations on each side, form a closed model with residual $O(\varepsilon^3)$ under the adopted asymptotic ordering. In practical use, compute the planar response integrals once for the selected mixture and transport law, evolve the sheet using its upstream-relative burning rate, and impose both the mass and vector momentum conditions to determine the outer flow. All surface quantities in the equations are defined on that same sheet.

\subsubsection{Gauge transformations at second order}\label{sec:gauge2}
The second-order law was derived in the reaction-sheet gauge. For a front at a constant distance $\varepsilon a$ ahead of the sheet it follows by Taylor expansion of the outer fields, without a new calculation of the flame structure. The geometry changes as well, $\dn\to\dn+\varepsilon a\,\bm B\!:\!\bm B$ (with the additional term $\varepsilon\nabla_t^2a$ if $a$ varies), so that the first-order coefficients contribute to those of second order. In the incompressible unburnt gas $\partial_nV_n^-=-\Kt$, and the expansion of the mass flux to second order requires the normal derivative of $\Kt$. For $\Md^-=1$ this is
\begin{equation}
\partial_n\Kt=\gt\cdot\gam-\Dt\Kc+\Kc\Kt-\bm B\!:\!\bm B,\qquad \bm B\!:\!\bm B=\Kc^2-2K_G ,\label{dnKt}
\end{equation}
which contains only terms already present in the burning law, and the Gaussian curvature. The law therefore keeps its form, with the addition of one term,
\begin{equation}
\boxed{\begin{aligned}
\Md^-={}&1-\varepsilon(\Mc\Kc+\Mt\Kt)+\varepsilon^2\big[\mathcal{M}'_c\Dt\Kc+\mathcal{M}'_t\Dt\Kt+\mathcal{M}_{cc}\Kc^2\\
&+\mathcal{M}_{ct}\Kc\Kt+\mathcal{M}_{tt}\Kt^2+a^2K_G-\gt\cdot(\mathcal{M}_\gamma\gam+\mathcal{M}_\alpha\acc)\big],
\end{aligned}}\label{KG}
\end{equation}
in which all quantities refer to the displaced front and the coefficients are obtained from those of the reaction-sheet gauge by
\begin{equation}
\begin{aligned}
&\Mt\to\Mc-a,\\
&\mathcal{M}'_c\to\mathcal{M}'_c+a\left(\Mc-\tfrac12a\right),\quad&&\mathcal{M}_\gamma\to\mathcal{M}_\gamma+a\left(\Mc-\tfrac12a\right),\\
&\mathcal{M}_{cc}\to\mathcal{M}_{cc}-\tfrac12a^2,&&\mathcal{M}_{ct}\to\mathcal{M}_{ct}+\tfrac12a^2,
\end{aligned}\label{gauge2}
\end{equation}
where the right-hand sides contain the values for $a=0$. The coefficients $\Mc$, $\mathcal{M}'_t$, $\mathcal{M}_{tt}$ and $\mathcal{M}_\alpha$ are gauge invariant, and so are the combinations $\mathcal{M}'_c-\mathcal{M}_\gamma$ and $\mathcal{M}_{cc}+\mathcal{M}_{ct}$.

Three conclusions follow. The effects of unsteady strain, of quadratic strain and of nonuniform acceleration on the burning rate do not depend on the front chosen, whereas unsteady curvature and nonuniform shear are partly interchangeable, since a displacement of the front converts one into the other. The identity $\mathcal{M}_{ct}=\mathcal{M}_{cc}+\mathcal{M}_{tt}$, like $\Mc=\Mt$, holds in the reaction-sheet gauge only. And the absence of the Gaussian curvature from the burning law is a property of that gauge as well: in any other gauge it appears, with the coefficient $a^2$. In the Gibbs gauge, for $q=5$ and $l=0$, $\mathcal{M}'_c=-9.2$, $\mathcal{M}_\gamma=-3.6$, $\mathcal{M}_{cc}=-27.7$, $\mathcal{M}_{ct}=-5.2$, and the coefficient of $K_G$ is $18.4$. For the stationary flame around a point source the transformed law gives $\Md^-=1+2\varepsilon a/R+3\varepsilon^2a^2/R^2$, which is the expansion of the exact result $[R/(R-\varepsilon a)]^2$. The jump conditions transform in the same way, by expansion of the outer fields on either side.

\subsection{Vorticity and interfacial stresses}\label{sec:vort}
The jump conditions also determine the vorticity that the flame generates. This provides a complementary physical interpretation of the interfacial stress: variations along the flame change the tangential force acting on the burnt gas. Let $\bm\omega=\nabla\times\V$, and let $\acc^\pm$ be the acceleration in (\ref{gamb}) formed with $\V_t^\pm$. The tangential momentum equation of the outer flow on either side can be written exactly as
{\medmuskip=2mu
\begin{equation}
\Md\bm\omega\times\n=-\gt(P+\Md^2\!/2\rho)-\rho\acc-\varepsilon\Pran\mu(\nabla\times\bm\omega)_t.\label{vort}
\end{equation}}%
Its jump, with (\ref{law2}), (\ref{mass2}) and (\ref{mom2}), gives the vorticity behind the flame to the order of the theory. To first order, for an ideal gas and irrotational unburnt flow,
{\medmuskip=2mu
\begin{align}
&\Md^+\bm\omega^+\times\n+\varepsilon\Pran\mu_f(\nabla\times\bm\omega^+)_t=(1-\rho_f)\,\acc\nonumber\\
&-\varepsilon\gt\big[\tfrac12lq\NN\K+\Pi\dn+\I \alpha_n\big]-\varepsilon\rho_f(\Dt\bm s+\bm s\cdot\gt\W)_t\nonumber\\
&+2\varepsilon\Pran\gt\big[\mu_f(\K+r\dn)-\K-\dn\big],\label{vort1}
\end{align}}%
where $\varepsilon\bm s=\jmp{\V_t}=\varepsilon(\I\acc+\Pran\jmp{\bm\tau\cdot\n}_t)$ is the slip. The leading term is classical~\cite{hayes1957,matalonmatkowsky1982}: light and dense gas respond differently to the same acceleration of the front. Corrections of first order were evaluated in~\cite{matalon2003} for particular flames. The normal component follows from kinematics alone,
\begin{equation}
\jmp{\bm\omega\cdot\n}=\n\cdot\nabla\times\jmp{\V_t}=\varepsilon\,\n\cdot\nabla\times\bm s+O(\varepsilon^2),\label{vortn}
\end{equation}
and is discontinuous only because of the slip. The other terms in (\ref{vort1}) are due to the flame structure, and show in which respects the flame acts on the flow as an interface with properties of its own. The term in $\I \alpha_n$ is the inertia of the excess mass, which is negative. $\Pi$ is an isotropic surface stress, a compression when positive~\cite{class2003}, and variations of curvature along the front turn it into vorticity. The slip has its own acceleration, and the normal viscous stresses differ on the two sides. Variations of the burning rate contribute only through $l$. For $\Le=1$ the changes of $\Md^2/\rho$ on the two sides are equal, since $\I=q\HH$, and stretch generates no vorticity in this way.

At second order the stress depends on the shape of the front beyond its mean curvature. By (\ref{sigten}) the terms in $\bm B$ contribute, for $U=0$,
\begin{equation}
\varepsilon^2\Big[\Lambda+2\Pran\!\int\!\Big(\frac{\mu_0}{\rho_0}-1\Big)\Big]\gt[(\dn)^2-2K_G]
\end{equation}
to the right side of (\ref{vort1}). Two fronts with the same mean curvature and stretch, but different distributions of Gaussian curvature, thus generate different vorticity. Like the jumps themselves, the separate terms refer to the front chosen, here the reaction sheet.

\begin{figure}[!tb]
\centering\includegraphics[width=0.67\linewidth]{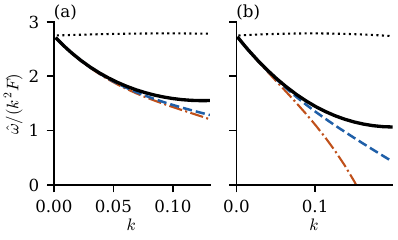}
\caption{Amplitude of vorticity just behind a front $x=Fe^{\sigma t+iky}$, divided by $k^2F$, up to the cut-off: full linear problem (solid) and theories of order 0 (dotted), 1 (dash-dotted) and 2 (dashed). (a) $l=0$, (b) $l=-2$.\label{figvort}}
\end{figure}

Figure~\ref{figvort} compares the vorticity behind a wrinkled flame of the linear theory with the full problem. The relative error decreases as $k$, $k^2$ and $k^3$ for theories of order 0, 1 and 2 (measured slopes for $l=0$: 1.00, 1.93 and 2.97). The theory of order 0 overestimates the vorticity per unit amplitude at the cut-off by factors of 1.8 and 2.6 at $l=0$ and $-2$. Without gravity $\sigma=0$ there, so that $\acc=\bm0$ in (\ref{vort1}): the vorticity of a wrinkle that neither grows nor decays is entirely an effect of the flame structure.

\textit{Vorticity and the Darrieus--Landau instability.} The vorticity generated by the flame should not be mistaken for the cause of the Darrieus--Landau instability. The leading term of (\ref{vort1}) allows its effect to be calculated. In Appendix~\ref{app:DL} the classical growth rate is separated exactly into the part due to the volume released by thermal expansion and the part due to the vorticity of the burnt gas. Without gravity
\begin{equation}
\sigma=\tfrac12(r-1)k-\frac{(r-1)\,\sigma(\sigma+k)}{2(rk+\sigma)} .
\end{equation}
The first part drives the instability. The second is negative for the growing mode and reduces its growth rate, by 45\% for $r=6$.

\section{Linear theory to arbitrary order}\label{sec:lin}
\subsection{Recursion}
The full nonlinear closure stops at second order, but an infinitesimal perturbation has a simpler structure. With a planar flame disturbed as $\exp(\sigma t+iky)$, $\sigma$ and $k$ are measured in $S_L/\delta_L$ and $\delta_L^{-1}$. Time and tangential derivatives in the excess balance become multiplication by $\sigma$ and $ik$. On the long-wave hydrodynamic branch $\sigma=O(k)$, so every such derivative raises the order by at least one. This makes it possible to compute the linear dispersion relation recursively without deriving the nonlinear law to the same order. Let the front be the reaction sheet $x=F$, write transverse components as $i$ times real amplitudes, and let $m$ be the perturbed mass flux and $w$ the tangential velocity relative to coordinates attached to the front. Without approximation,
\begin{align}
&m'+k^2F=-\sigma(\rho_0'\xi+\zeta k^2F\rho_0)+k\rho_0w,\nonumber\\
&\xi'=m+E/\theta_0,\qquad\xi(0)=0,\label{rec}\\
&E=\!\int_{-\infty}^{\zeta}\!\!\big\{\sigma[(\rho_0\theta_0)'\xi+\zeta k^2F\rho_0\theta_0]-k\rho_0\theta_0w+k^2\lambda_0\theta_0'\xi\big\}d\zeta,\nonumber
\end{align}
with similar quadratures for the enthalpy, with excess flux $E_h$, and for the two momentum fluxes, given in Appendix~\ref{app:linear}.

\begin{figure}[!tb]
\centering\includegraphics[width=0.80\linewidth]{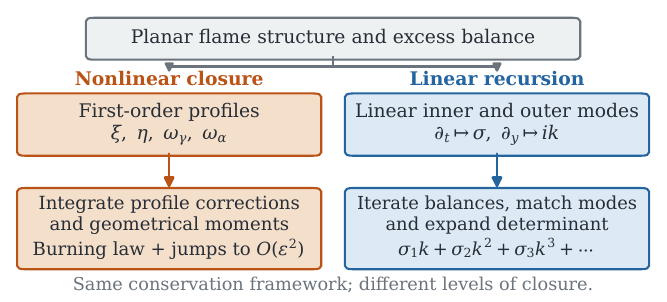}
\caption{Organisation of the higher-order theory. The nonlinear calculation retains the first perturbed inner structure and its moments to construct a second-order burning law and jump conditions. The linear calculation exploits the factors $\sigma$ and $k$ from differentiation and iterates the inner balances and outer matching to obtain successive exact long-wave coefficients. It does not provide an arbitrary-order nonlinear burning law.}\label{figlinearflow}
\end{figure}

As in \S\ref{sec:second}, $\xi$ is the displacement of the temperature levels inside the flame, $\theta_1=\theta_0'\xi$; it is positive where a level has moved towards the unburnt gas. The motion of the flame as a whole is carried by $F$. What $\xi$ measures is the deformation of the temperature profile relative to the sheet, and $\xi(0)=0$ because the front is the reaction sheet. The flux $E$ is the integral of the energy equation from the unburnt gas to $\zeta$: it is the amount by which the heat flux $\md\theta-\lambda\theta'$ through the level $\zeta$ is reduced, and it accumulates the heat stored on the way ($\sigma$) and the heat removed along the front by the gas ($w$) and by conduction. The equation for $\xi$ then states that a level is displaced when the mass flux through it is altered or when heat has been lost or gained ahead of it. At the sheet
\begin{equation}
m(0)+E(0)=\tfrac12h_f,\quad h_f(1-\lambda_fr_h)=-E_h(0),\label{recsheet}
\end{equation}
where $r_h$ is the decay exponent of enthalpy in the burnt gas. The right sides of (\ref{rec}) are one order higher than the unknowns they contain. Each evaluation, starting from the planar flame, thus raises the order of the theory by one. In practice, the calculation alternates between integrating the linear inner conservation equations using known lower-order fields and matching to the unburnt and burnt outer modes. Expanding the matching determinant then extracts the next growth-rate coefficient without fitting a numerical cut-off. Figure~\ref{figlinearflow} summarises this distinction between the nonlinear closure and the linear recursion.

Each evaluation supplies the next moment of the leading structure together with the corrections to all lower moments. The last term of $E$, $k^2\lambda_0\theta_0'\xi$, is of a new kind. At Markstein order curvature and stretch deform the preheat zone. At the next orders the deformed zone in turn stores heat and is swept along by the gas. At third order heat is also conducted along the front between neighbouring parts that are deformed differently. The enthalpy balance contains the corresponding term, $k^2\lambda_0(h_1+l\theta_1)$, where $\theta_1$ and $h_1$ are the perturbations of temperature and excess enthalpy. The two act together. At constant density they contribute, the burnt gas included, $\tfrac12l(2-l)$ to the coefficient of $k^4$, which is $\tfrac18l^2(l-6)$ in all. At the threshold $l=-2$ they supply the whole of the familiar stabilising term $-4k^4$: conduction of the excess enthalpy gives $-5$ and that of heat in $E$ gives $+1$. A burning law without these terms has no such contribution, which is the reason for the behaviour of the unified model discussed in \S\ref{sec:class}.

Joining the fields at the sheet to the exact burnt-gas modes gives a determinant, whose expansion is
\begin{equation}
\sigma=\sigma_1k+\sigma_2k^2+\sigma_3k^3+\sigma_4k^4+\dots,\label{disp}
\end{equation}
where $\sigma_1=[-r+(r^3+r^2-r)^{1/2}]/(r+1)$ without gravity and $\sigma_2$ is the coefficient of Clavin and Garcia~\cite{clavingarcia1983}. Gravity is included on the hydrodynamic scale, that is, as $O(k)$ in units $S_L^2/\delta_L$; if it is held fixed in these units, $\sigma=O(k^{1/2})$ and (\ref{disp}) does not apply. Theory of order $N$ gives $\sigma_{N+1}$ exactly, and there is no restriction on $N$, on $\Pran$ or on the functions $\lambda(\theta)$ and $\mu(\theta)$.

\subsection{Where each contribution comes from}
The symbols introduced in \S\ref{sec:first} show how burning law and jump conditions contribute to the coefficient of Clavin and Garcia~\cite{clavingarcia1983}. With $\Delta=1+(r+2)\sigma_1$,
\begin{align}
\sigma_2&=-\frac{r-\sigma_1}{2\Delta}\Big\{2(r+\sigma_1)\Mc-(2r+\sigma_1)(1+\sigma_1)\Jm\nonumber\\
&+\frac{r-1}{r}(2r\sigma_1+r+\sigma_1^2)\Mt-\sigma_1^2\Jn\nonumber\\
&+\sigma_1(1+\sigma_1)\Jt-\Pi+2(r-1)\Pran\mu_f\Big\}.\label{origin}
\end{align}
This is their relation, arranged according to the origin of the terms: the burning law ($\Mc$, $\Mt$), the jumps of mass, normal and tangential momentum ($\Jm$, $\Jn$, $\Jt$, $\Pi$), and viscous stress in the outer flow (the last term). In the reaction-sheet gauge, with $\Mc=\Mt=\mathcal J_1+\tfrac12l\mathcal J_2$, $\I=(1-\rho_f)\mathcal J_1$ and, for $\mu=\lambda$, $\Pi=(r-1)(2\Pran-1)\int_0^1\lambda\,d\theta$, it is algebraically identical with the coefficient of $k^2$ in their dispersion relation without gravity, in the form given in~\cite{clavinsearby2016}.

Burning law and jump conditions are both needed. For $l=0$, omission of the jump corrections changes $\sigma_2$ from $-11.8$ to $-33.6$. The separation is not unique, since a displacement of the front transfers contributions from one group to the other; the sum (\ref{origin}) is independent of $a$, as may be verified directly. Neglecting the jump corrections in comparison with the burning-law correction is justified asymptotically for small heat release, because $\Jm$, $\Jn$, $\Jt$ and $\Pi$ are then all $O(q)$ while $\Mc\to1+\tfrac12l$.

\begin{table}[!tb]
\caption{\label{tab:sig}Coefficients of (\ref{disp}); $\sigma_1=1.3835$. Maximum growth rate and cut-off wavenumber of the full problem and of (\ref{disp}) truncated at $k^4$.}
\centering\small\setlength{\tabcolsep}{4pt}
\begin{tabular*}{\columnwidth}{@{\extracolsep{\fill}}rrrrrrcccc}
\toprule
&&&&&&\multicolumn{2}{c}{$\sigma_{\max}$}&\multicolumn{2}{c}{$k_c$}\\
$l$&$\sigma_2$&$\sigma_3$&$\sigma_4$&$\sigma_5$&$\sigma_6$&full&$k^4$&full&$k^4$\\ \midrule
2&$-17.32$&35.76&$-245.0$&1913&$-11735$&0.030&0.030&0.091&0.086\\
0&$-11.81$&31.21&$-337.2$&2706&$-22900$&0.045&0.043&0.131&0.111\\
$-2$&$-6.30$&25.30&$-357.1$&2192&$-14306$&0.080&0.069&0.198&0.141\\
$-4$&$-0.80$&18.05&$-470.3$&1833&6460&0.143&0.102&0.270&0.153\\
$-6$&4.71&9.46&$-842.9$&3418&64854&0.218&0.114&0.330&0.138\\ \bottomrule
\end{tabular*}
\end{table}

\subsection{Dispersion curves}
\begin{figure}[!tb]
\centering\includegraphics[width=0.82\linewidth]{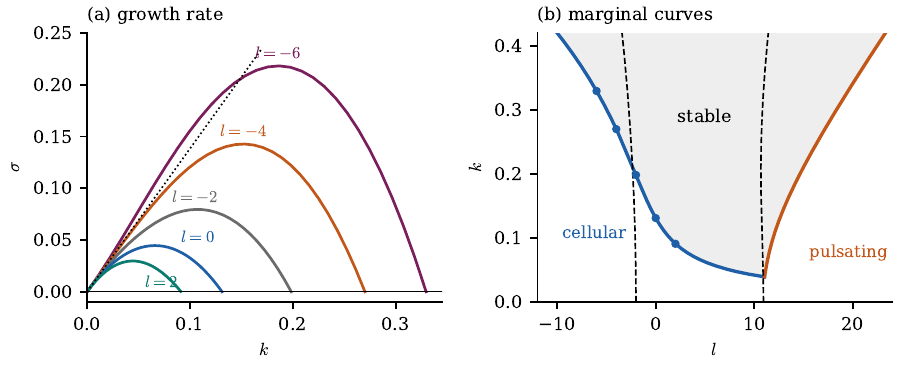}
\caption{Full linear problem. (a) Growth rate; dotted: Darrieus--Landau. (b) Marginal curves in the plane of $l$ and $k$: $\sigma=0$ (blue; symbols mark the cut-offs in (a)) and $\sigma=\pm i\omega$ (orange). The flame is stable in the shaded region. Dashed: constant density, $l=-2-8k^2$ and (\ref{puls}).\label{figband}}
\end{figure}

\begin{figure}[!tb]
\centering\includegraphics[width=0.82\linewidth]{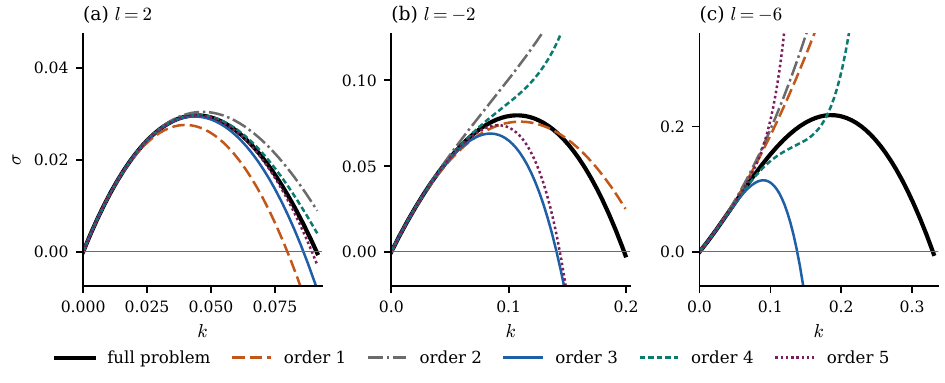}
\caption{Growth rate according to the expansion (\ref{disp}) truncated after $k^{N+1}$ (order $N$, from 1 to 5), compared with the full linear problem. All coefficients come from the same recursion.\label{figord}}
\end{figure}

Figure~\ref{figband}a shows the growth rate from the full linear problem over the whole unstable band, and Fig.~\ref{figord} compares it with successive truncations of (\ref{disp}); coefficients are listed in Table~\ref{tab:sig}. The coefficient $\sigma_4$ is negative in all cases computed, so that the third-order theory supplies a cut-off also when $\sigma_2>0$, where the lower orders supply none. For $l=2$ and 0 it describes the whole band well. As $l$ decreases the agreement deteriorates: at $l=-6$ the peak growth rate is underestimated by a factor of about 2 and the cut-off by 2.4. The third-order theory is the lowest that is qualitatively complete, but is quantitative only for $k\lesssim0.06$ here.

The recursion gives the following orders with no further analysis, and Fig.~\ref{figord} includes orders 4 and 5. For small $k$ each order improves on the one before: at $l=-2$ and $k=0.04$ the error of order 1 is 1.9\% of the growth rate, and those of orders 3, 4 and 5 are 0.4\%, 0.09\% and 0.03\%. Near the cut-off this need not be so. For $l=2$ the fifth order gives $k_c=0.089$, against 0.091 for the full problem. For $l=-2$ it gives 0.144, hardly better than 0.141 at third order, and for $l=-6$, where $\sigma_6>0$, orders 4 and 5 have no cut-off at all. The reason is the limited range of convergence of the series, discussed in \S\ref{sec:limits}.

Figure~\ref{figband}b gives the marginal curves. Such curves were computed without the assumption of constant density by Jackson and Kapila~\cite{jacksonkapila1984}, for constant transport properties. Bechtold and Matalon~\cite{bechtoldmatalon2027} extended the computation to temperature-dependent transport. Jackson and Kapila found that thermal expansion removes the band of Lewis numbers in which the flame is stable to all disturbances, and that is seen here too. On the left the instability is cellular, with $\sigma=0$. On the right it is pulsating, with $\sigma=\pm i\omega$; at constant density this boundary is~\cite{sivashinsky1977b}
\begin{equation}
l=\frac{4(1+8k^2)}{1+12k^2}\left\{1+\left[3(1+8k^2)\right]^{1/2}\right\}.\label{puls}
\end{equation}
The two meet at $l=11.04$, $k=0.039$. For smaller $k$ the flame is unstable at every Lewis number, and for larger $k$ it is stable within a band of $l$ that widens with $k$. Thermal expansion displaces the cellular boundary strongly, but the pulsating one hardly at all for long waves: at $k=0.02$ it lies at $l=10.8$, against 10.9 at constant density. The expansion in powers of $k$ describes only the branch that starts from $\sigma=0$ at $k=0$, and hence only the cellular boundary; the continuation of the pulsating branch limits its convergence at low Lewis number (\S\ref{sec:limits}). For the parameters of~\cite{jacksonkapila1984} the present computation reproduces their cellular boundary for $k\gtrsim0.2$, and their expansion for weak heat release; for smaller $k$ it follows the long-wave theory.

The mechanism of the pulsation is well known (see, for example, \cite{law2006}) and has a simple interpretation in terms of the excess enthalpy. For $\Le>1$ the layer ahead of the sheet that is heated by conduction is thicker than the layer depleted of reactant by diffusion. The gas between the two is hot but still rich in reactant, and the preheat zone stores an excess of enthalpy, $-l\theta_0\ln\theta_0>0$. A sheet that momentarily advances faster than these layers can adjust runs into this gas; its temperature rises and it accelerates further. The store is soon consumed. The sheet then faces colder gas, its temperature falls below the adiabatic value and it slows down, while conduction rebuilds the heated layer ahead of it, and the cycle begins again. For $\Le<1$ the store is negative: a sheet that advances enters gas depleted of reactant by more than it is heated, and is slowed. The same exchange of enthalpy between sheet and preheat zone then leads to relaxation instead of oscillation.


\subsection{Limits of the long-wave expansion}\label{sec:limits}
A cut-off predicted by a polynomial and an accurate long-wave expansion are not equivalent requirements. A Taylor polynomial may have the exact coefficient at each retained order and still be a poor approximation at the cut-off if that wavenumber lies outside its range of convergence. Figure~\ref{figord} raises two questions: whether the deterioration at low Lewis number signals a singular change of structure near the crossover between the two instabilities, and what limits the expansion in general.

\textit{No evidence of non-uniformity at the crossover.} The error of (\ref{disp}) truncated at $k^4$, divided by $k^5$, is 1401, 1814, 1638, 2022 and 4931 at $k=0.06$ for $l=2$, 0, $-2$, $-4$ and $-6$, and similar at $k=0.04$ and 0.08. It varies little from $l=2$ to $-4$. The agreement in terms of $k_c$ deteriorates because the unstable band reaches larger $k$.

\textit{Finite radius of convergence.} The recursion was continued to $\sigma_{11}$. The series converges only for $|k|$ below about 0.08--0.1 at $l=0$ and $-2$, so that beyond it adding terms makes matters worse. The singularity responsible does not lie on the positive real axis and has no direct physical meaning there, but it fixes the length and time scales on which the expansion fails. For $l\ge-2$ the results are consistent with the branch point of the decay exponent upstream of the sheet,
\begin{equation}
1+4(\sigma+k^2)=0,\label{bp}
\end{equation}
reached on the continuation to negative $k$. At $l=0$ it predicts $k=-0.080$, and the coefficients give $-0.083$. These estimates rest on Pad\'e continuation and are not a proof. The decay exponents of the burnt gas have branch points at $|k|\approx1/(2\lambda_f)$, but these lie farther out, at about 0.14. The failure of the series is thus associated with a time scale, $|\sigma|\approx S_L/(4\delta_L)$ on the continued branch, that of the unsteady response of the preheat zone.

\textit{Low Lewis numbers.} For $l\le-4$ a complex pair of singularities is closer. Its origin can be seen at constant density, where with $\kappa=[1+4(\sigma+k^2)]^{1/2}$ the dispersion relation is~\cite{sivashinsky1977b,buckmaster1983}
\begin{equation}
2\kappa^2(1-\kappa)+\tfrac l2\left[(1-\kappa)^2-4k^2\right]=0.\label{sivrel}
\end{equation}
The root with $\kappa=1$ at $k=0$ meets another at
\begin{equation}
k_s\approx\pm\,\frac{i}{[|l|(|l|+8)]^{1/2}},\qquad l<0,\label{ks}
\end{equation}
which gives 0.109 at $l=-6$ against the exact 0.112. The other root is the pulsating mode. At $k=0$, apart from $\kappa=1$, the roots of (\ref{sivrel}) satisfy
\begin{equation}
4\kappa^2-l\kappa+l=0 ,\label{planarroots}
\end{equation}
for either sign of $l$. For $8<l<16$ they are the complex pair of the planar pulsating mode, which decays for $l<4(1+\sqrt3)$ and grows above. Continued to $l<0$ they become real, and the one with $0<\kappa<1$ gives a monotonic decay, $\sigma=(\kappa^2-1)/4<0$, whose rate tends to $2/|l|$ for $-l\gg1$. This is the relaxation of the stored enthalpy described in \S\ref{sec:svf}. The expansion at low Lewis number thus fails where the Darrieus--Landau branch meets the continuation of the pulsating one. The same is true with heat release. For $q=5$ the pulsating root was followed numerically from $l=12$, passing round $l=0$ in the complex plane, to the real value $\sigma=-0.158$ at $l=-6$, and from there it meets the Darrieus--Landau branch at $|k|=0.064$; the coefficients give 0.065. A qualification is needed: where $\mathrm{Re}\,\kappa<1$, that is for $l<8$ at constant density, the mode does not decay in the burnt gas~\cite{buckmaster1983} and is not an eigenfunction in the strict sense. For $-l\gg1$, however, $\kappa$ is close to unity and the root describes the memory of the flame.

\subsubsection{Rational resummation}
The coefficients nevertheless contain information beyond the circle of convergence, and \emph{Pad\'e approximants} of $\sigma/k$ can extract it without further input from the full dispersion relation. The series is replaced by a ratio of two polynomials, for example
\begin{equation}
\frac{\sigma}{k}\simeq\frac{a_0+a_1k+\cdots+a_5k^5}{1+b_1k+\cdots+b_4k^4}.\label{pade}
\end{equation}
This is the $[5/4]$ Pad\'e approximant, the two numbers being the degrees of numerator and denominator. Its ten constants are determined entirely by the first ten long-wave coefficients, by the condition that the expansion of (\ref{pade}) in powers of $k$ reproduce $\sigma_1+\sigma_2k+\cdots+\sigma_{10}k^9$. Nothing is fitted to the full problem. A polynomial cannot represent a singularity, but a ratio can do so approximately through the zeros of its denominator, and may therefore remain accurate beyond the circle of convergence. We computed approximants with numerator and denominator degrees $[4/3]$, $[4/4]$, $[5/4]$, $[4/5]$ and $[5/5]$, which use 8 to 11 coefficients. For $l=2$ and 0 the peak and cut-off are recovered to within about 0.3\%, even though the cut-off lies outside the circle of convergence for $l=0$. For $l=-2$ the regular approximants are accurate to within about 0.2\% at the peak and 2.3\% at the cut-off, whereas the $k^4$ truncation errs by 13\% and 29\%, respectively. The $[5/4]$ approximant has a nearly coincident pole and zero at $k\simeq 0.054784$ in this case (separation $3\times10^{-7}$); they constitute a spurious pole--zero pair, rather than a physical mode or cut-off. Away from this pair it predicts the peak and the non-cancelling cut-off accurately.

\begin{figure}[!tb]
\centering\includegraphics[width=0.82\linewidth]{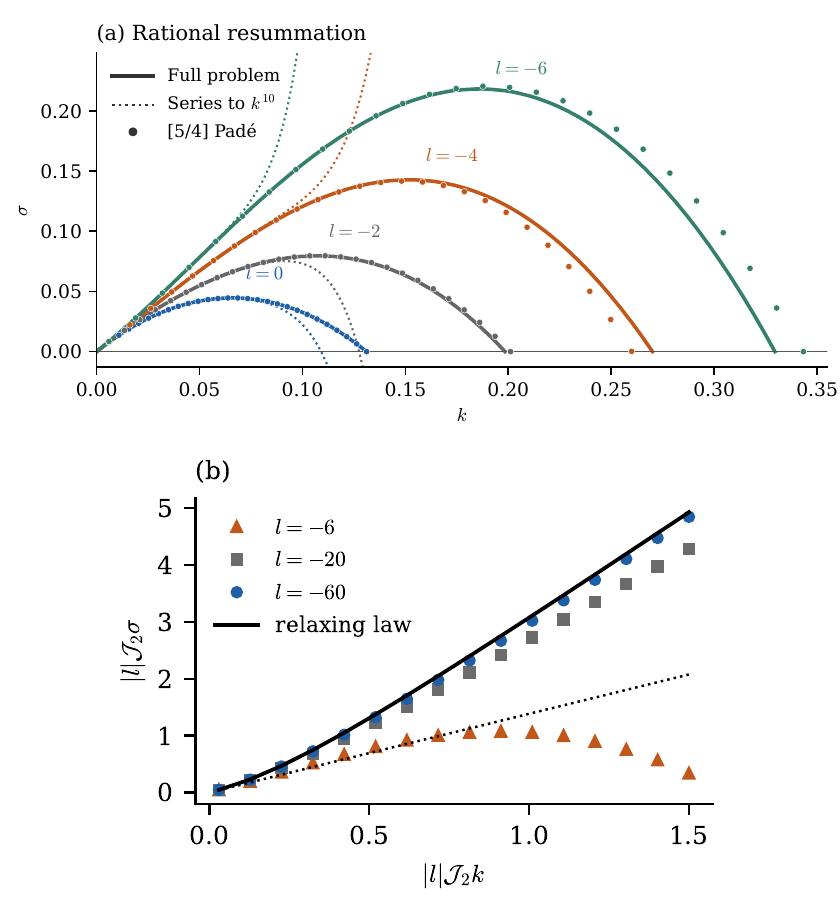}
\caption{(a) Growth rate: full linear problem (solid), series to $k^{10}$ (dotted), and the $[5/4]$ Pad\'e approximant of $\sigma/k$ (points), including $l=-6$. The plotted points avoid the narrow neighbourhood of the nearly cancelling pole--zero pair at $l=-2$. (b) Intermediate theory (\ref{svf}) for $|l|\gg1$ (solid) compared with the full problem (symbols). Dotted: Darrieus--Landau.\label{figresum}}
\end{figure}

Figure~\ref{figresum}(a) shows the $[5/4]$ approximant (\ref{pade}). A noteworthy result is that it remains accurate at substantially lower Lewis numbers: at $l=-4$ and $-6$ its peak growth rates are $0.1417$ and $0.2205$ (full problem: $0.1427$ and $0.2183$), while the cut-offs are $0.2600$ and $0.3433$ (full problem: $0.2700$ and $0.3295$). The peak is therefore within about 1.1\% and the cut-off within about 4.2\% in both cases. Agreement deteriorates along the descending branch, especially close to the cut-off. The choice of degrees is important: at $l=-6$ the $[4/4]$ approximant has a spurious pole at $k\simeq0.117$, and the $[5/5]$ approximant predicts a cut-off near $0.50$. Thus the good $[5/4]$ result establishes the potential of the higher-order coefficients, not convergence of the sequence of Pad\'e approximants or an a priori rule for their selection.

\subsection{Comparison with earlier results}
The linear problem solved here is, without gravity, that of Bechtold and Matalon~\cite{bechtoldmatalon2026,bechtoldmatalon2027} in other variables (\S\ref{sec:fullver}). Any difference between the two dispersion relations therefore lies in the expansion and not in the model of the flame. The coefficients of $k^2$ and $k^3$ are exact in both. That of $k^4$ is exact here, and in~\cite{bechtoldmatalon2027} it is an approximation inferred from a separately constructed marginal-stability curve. The present recursion continues to any order. The details are as follows.

The two-term expansion $\sigma_1k+\sigma_2k^2$ with temperature-dependent transport is the result of Clavin and Garcia~\cite{clavingarcia1983}. Their $\sigma_2$, for $\mu=\lambda$ and in the form given in~\cite{clavinsearby2016}, is identical with (\ref{origin}), as stated above, and the recursion reproduces it to all digits computed in seven cases. Bechtold and Matalon~\cite{bechtoldmatalon2026} gave $\sigma_3$ in closed form for $\lambda=\mu=T/T_u$. The present $\sigma_3$ agrees with it to four digits in the six cases computed by fitting, and to seven or more in the four computed by the recursion, provided that their coefficient $K_4$ is corrected as stated in~\cite{bechtoldmatalon2027}; the present derivation confirms the correction independently. In~\cite{bechtoldmatalon2027} an exact evaluation of the coefficient of $k^4$ was judged prohibitively complex, and the coefficient was chosen so as to reproduce an approximate cut-off wavenumber. The recursion of this section supplies the exact value, and the two differ. At constant density the fitted coefficient is $-4$ for all $l<-2$, whereas the exact one, also given there, is $l^2(l-6)/8$; they agree only at the threshold $l\to-2$. For $r=5$, $\lambda=\mu=T/T_u$ and $l=-6$ the fitted expression gives $-262$ at $\Pran=0.7$, and the exact value at the same Prandtl number is $-1348$; at $\Pran=0.05$ the two are 35 and $-943$. Viscosity thus has a considerable effect on the individual coefficients, although its effect on the growth rate as a whole is small~\cite{bechtoldmatalon2027}. The approximation is described in~\cite{bechtoldmatalon2027} as valid to $O(k^4)$. This is to be understood as a good representation over the unstable band, supported there by numerical results, and not as asymptotic accuracy to that order for small $k$. The resummation of \S\ref{sec:limits} uses no information about the cut-off, but predicts it, for $l\ge-2$.

\section{Verification}\label{sec:ver}
Different checks serve different purposes. Comparison with the full linear flame problem checks the dispersion relation and linearised jump conditions. Changing the dividing surface tests gauge covariance. Steady similarity solutions and unsteady spherical flames isolate particular nonlinear terms. Finally a constructed non-uniform three-dimensional field tests the tensor algebra of the momentum excesses, including their surface divergence. No single test establishes validity for arbitrary finite-amplitude flames; the checks and their scope are summarised below.
\subsection{Linearised flame-resolved problem}\label{sec:fullver}
 The linearised form of (\ref{mass})--(\ref{sheet}) was integrated numerically through the flame with exact asymptotic modes on either side. The errors in $\sigma$ of the theories of order 0 to 3 at $l=0$ decrease as powers of $k$ with least-squares exponents 1.98, 2.93, 3.95 and 4.95, against the expected 2, 3, 4 and 5. The second-order model was tested separately, in the form given in Appendix~\ref{app:linear}, for $l$ between $-3$ and 2 and gravity of either sign, with errors proportional to $k^4$. The full problem, the second-order model and the recursion were programmed separately.

The full problem was also compared with that of Bechtold and Matalon~\cite{bechtoldmatalon2027}. They use the temperature $T/T_u=1+q\theta$ and the conductivity-weighted coordinate $\int d\zeta/\lambda$, whose own perturbation appears in their equations as an additional integral; their growth rate $\omega$ and density ratio $\sigma$ are $\sigma$ and $r$ here. They consider two reactants, for which $l$ is replaced by $le_{\rm eff}$, formed with the effective Lewis number of the mixture, i.e.\ the Joulin--Mitani formula~\cite{joulinmitani1981}. Their equations (10)--(12) were programmed as printed, by a different numerical method. In the twelve cases computed on the cellular branch, with $r$ between 2 and 7, $l$ between $-8$ and 2 and $\lambda=\mu=(T/T_u)^b$ for $b=0$, 0.7 and 1, the two growth rates differ by less than $10^{-10}$. The cut-off wavenumbers agree with those of their figures to within the accuracy of reading. The two problems are therefore the same. The poor accuracy of the quartic truncation at low Lewis numbers is a property of the expansion, not of the flame model.

\subsection{Invariance under three choices of surface}
 The conditions of the truncated theory were imposed in the reaction-sheet gauge, in the Gibbs gauge and midway between them. Table~\ref{tab:gauge} shows that the Markstein and jump coefficients differ greatly, that $\sigma_1$ to $\sigma_4$ are identical, and that at finite $k$ the predictions differ by amounts beyond the order retained, which decrease rapidly with the order of the theory.

\begin{table}[!tb]
\caption{\label{tab:gauge}Theory formulated on three surfaces; $l=0$. The growth rate is $10^2\sigma$ at $k=0.02$ from the determinant of the truncated model; the full problem gives 2.31470. The coefficients $\sigma_1$--$\sigma_4$ agree to all digits computed.}
\centering\small\setlength{\tabcolsep}{4pt}
\begin{tabular*}{\columnwidth}{@{\extracolsep{\fill}}crrrccc}
\toprule
$a$&$\Mt$&$\I$&$\Pi$&order 1&order 2&order 3\\ \midrule
0&4.295&3.579&4.71&2.27825&2.31873&2.31432\\
2.147&2.147&1.789&15.45&2.28021&2.31872&2.31432\\
4.295&0&0&26.19&2.28608&2.31866&2.31432\\ \bottomrule
\end{tabular*}
\end{table}

\subsection{Nonlinear strain and curvature}
 A steady planar flame with $\V_t=\mathcal{K}(G)y$ has $\dn=0$ and $\K=\mathcal K(0)$. The similarity equations were solved for several strain rates, with the pressure curvature $P_2$ varied independently in order to separate $\gt\cdot\gam$ from $\K^2$. For $l=0$, 3 and $-3$ and $P_2/\K^2=1$ and 3 the numerical second-order coefficients converge linearly in $\K$ to the predicted ones. At $\K=0.0025$ the difference is at most 0.24 in the burning law, whose coefficient ranges from $-11$ to 7.7, and 0.84 in the mass jump, where it ranges from $-37$ to $-5$.

\textit{Curvature and time dependence.} For a spherical flame of radius $\mathcal R$ expanding from quiescent burnt gas, $\dn=-2/\mathcal R$, $U=-\dot{\mathcal R}$, $\K=2\dot{\mathcal R}/\mathcal R$ and $\gam=\acc=\bm0$. For $l=0$, (\ref{law2p}) gives, with $\Md^+=\rho_f\dot{\mathcal R}$ and $\mathcal R$ in units of $\delta_L$,
\begin{equation}
\Md^+=1-\frac{2r\HH}{\mathcal R}+\frac{4r^2\HH^2+2r\HH_\kappa+2r^2\HH_K}{\mathcal R^{2}}.\label{sph}
\end{equation}
The coefficient of $\mathcal R^{-2}$ is 77.4. Time-dependent integration gave 69.9, 73.3, 74.9 and 75.8 at $\mathcal R=103$, 188, 304 and 421, approaching the prediction as $\mathcal R^{-1}$.

\subsection{Nonlinear momentum and surface stresses}
 For steady flames held by a point or a line source the radial momentum equation can be integrated exactly, which isolates $\Sigma$, $\bm\Xi$ and $\Lambda\bm B\!:\!\bm B$. The part of the normal momentum jump of order $\mathcal R^{-2}$ is predicted by (\ref{sigten})--(\ref{sigma1}) to have the coefficient $-85.9$ for the cylinder and $-257.6$ for the sphere. At $\mathcal R=800$ the exact equations give $-86.2$ and $-258.6$, and the differences decrease as $\mathcal R^{-1}$. Without the term in $\bm B\!:\!\bm B$ the predictions would be $-94.5$ and $-274.9$.

\textit{Momentum excesses in three dimensions.} The expressions (\ref{momex})--(\ref{sigma1}) were tested on a front of variable curvature in a non-uniform, rotational and unsteady flow, for $l=-2$. At the point considered the principal curvatures are $-0.72$ and $0.51$, and stretch, shear and acceleration are all of comparable size. The velocity, density and pressure in the preheat zone were constructed in space from the first-order structure, all gradients were evaluated by automatic differentiation, and the excesses were integrated with the exact metric. The differences from the formulae are proportional to $\varepsilon^3$ for $\ex\rho$, $\ex{\rho\vv}$ and $\ex{\bm f_\parallel}$ as well as for the surface divergence $\gt\cdot\ex{\bm f_\parallel}$, which varies through the curvature, the strain and the shear together: between $\varepsilon=2.5\times10^{-3}$ and $1.6\times10^{-4}$ each falls by a factor of 8.0 when $\varepsilon$ is halved. Omission of the term in $\Lambda$, $\bm\Xi$ or $\I_\kappa\acc\otimes\n$ leaves a difference that tends to $O(\varepsilon^2)$.

\subsection{Scope of verification}
 The last test takes the first-order structure (\ref{inner1})--(\ref{w1}) as given and is not a simulation of a three-dimensional flame. The decrease of the residual by a factor of eight on halving $\varepsilon$ verifies the order of the tensor expressions in this constructed example, not the validity of the thin-layer assumption at arbitrary stretch. The sizable coefficients in Table~\ref{tab:coef} likewise limit the usefulness of the truncated law when local curvature or unsteadiness is large. In the burning law, terms containing both $l$ and curvature at finite amplitude rest on the derivation alone.

\section{Small heat release and large departures from equidiffusion}\label{sec:weak}
\subsection{Coefficients}
\begin{figure}[!tb]
\centering\includegraphics[width=0.67\linewidth]{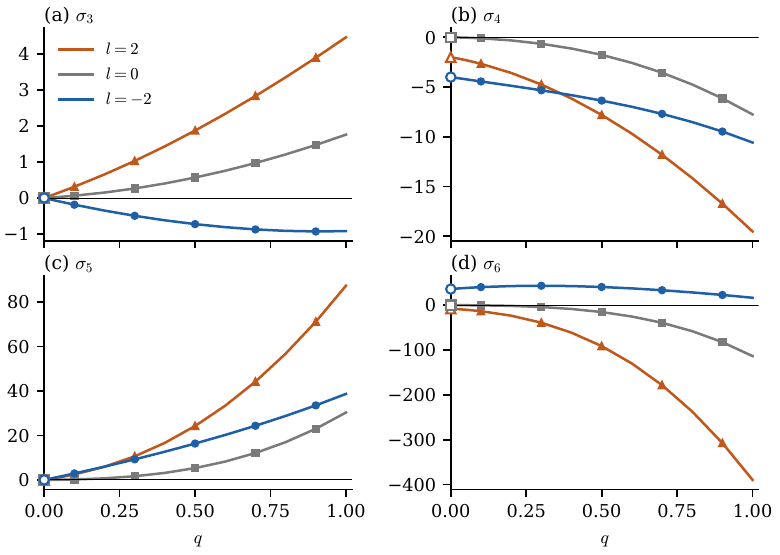}
\caption{Coefficients $\sigma_3$ to $\sigma_6$ against heat release, from the recursion of \S\ref{sec:lin}. Open symbols: constant density, from (\ref{sivrel}).\label{figq}}
\end{figure}

In the constant-density limit the dispersion relation is analytic in $k^2$~\cite{sivashinsky1977b}, so that $\sigma_1=\sigma_3=0$ and
\begin{equation}
\sigma=-\tfrac12(l+2)k^2+\tfrac18l^2(l-6)k^4+\dots,\quad q=0.\label{siv}
\end{equation}
Figure~\ref{figq} shows how this limit is approached. As $q\to0$, $\sigma_3$ vanishes in proportion to $q$, in agreement with $\sigma_3\sim\tfrac12(\tfrac52l+1)q$~\cite{bechtoldmatalon2027}, and so does $\sigma_5$, while $\sigma_4$ and $\sigma_6$ tend to their values at constant density, $-4$ and 36 at $l=-2$. The threshold $\sigma_2=0$ moves to $l\approx-2-0.85q$. The coefficients grow rapidly with $q$, the more so the higher their order, which reflects the small radius of convergence found in \S\ref{sec:limits}.

The phenomenological model of~\cite{rajamanickam2026cubic} took the coefficient of $|k|^3$ to be of order unity as the heat release tends to zero. The present results do not support that scaling for unconfined flames, the cubic coefficient being itself proportional to the heat release. The cubic term is significant when the heat release is of order unity. At $q=1$ and $l=-2$, for example, $\sigma_3=-0.92$ and $\sigma_4=-10.6$.

\subsection{An evolution equation}
When thermal expansion is small, the hydrodynamic driving is weak. Near the diffusive--thermal threshold the quadratic term is also weak, whereas transverse diffusion still supplies a quartic term. To retain all three mechanisms, rather than simply inserting a cut-off into an amplitude equation, balance $qk$, $(l+2)k^2$ and $k^4$. This selects the \emph{distinguished limit}
\begin{equation}
k=q^{1/3}\hat k,\quad l+2=q^{2/3}\hat l,\quad \sigma=q^{4/3}\hat\sigma .\label{scal}
\end{equation}
Let the front be $x=f(y,z,t)$ in units $\delta_L$, $S_L$, with the burnt gas at $x>f$, in the frame of the planar flame. Kinematics gives $\partial_tf=u^--(1+|\nabla f|^2)^{1/2}\Md^-$ to leading order in the slope, where $u^-$ includes the incident unit velocity. The nonlinear term $\tfrac12|\nabla f|^2$ is comparable with $\partial_tf$ when $f=O(q^{2/3})$. With these magnitudes:
(a) the jump coefficients are $O(q)$, and the velocity induced at the front is the linear response $u^--1=\tfrac12q\,H(\partial f/\partial y)$, where $H$ is the Hilbert transform, so that $H(\partial/\partial y)$ has the symbol $|k|$. For a front that varies in both transverse directions it is replaced by $(-\nabla^2)^{1/2}$;
(b) the first-order burning law contributes $\tfrac12(l+2)\nabla^2f$;
(c) the second-order burning law, the cubic term and the products of stretch with curvature are smaller by $q^{2/3}$, and the shift of threshold by $q^{1/3}$;
(d) the third-order law contributes through transverse conduction and the associated enthalpy changes the linear term $-4\nabla^4f$. With $f=q^{2/3}\hat f$, $y=q^{-1/3}\hat y$ and $t=q^{-4/3}\hat t$,
\begin{equation}
\boxed{\;\hat f_{\hat t}+\tfrac12\hat f_{\hat y}^2=\tfrac12H(\hat f_{\hat y})+\tfrac12\hat l\,\hat f_{\hat y\hat y}-4\hat f_{\hat y\hat y\hat y\hat y}\;}\label{msks}
\end{equation}
with relative error $O(q^{1/3})$, which becomes $O(q^{2/3})$ if $\hat l$ is measured from the threshold corrected for heat release. For $\hat l\gg1$ the quartic term is negligible and the equation reduces to that of Michelson and Sivashinsky; for $-\hat l\gg1$ the Darrieus--Landau term is negligible and the equation of Kuramoto and Sivashinsky results. A linear relation of this form was quoted in~\cite{rajamanickam2026cubic} as a superposition of the two mechanisms. It is here shown to be the distinguished limit, the cubic term being absent at leading order.

\subsection{Memory for large \texorpdfstring{$|l|$}{|l|}}\label{sec:svf}
The burning law of \S\ref{sec:second} is an expansion in $\varepsilon$ with $l$ fixed. If $l$ is large and negative, (\ref{law1}) gives $\Md\simeq1+\tfrac12\varepsilon|l|\NN\K$, and the higher orders contribute terms in $\varepsilon^2|l|^2$, $\varepsilon^3|l|^3$ and so on. The expansion therefore fails when
\begin{equation}
\varepsilon|l|=O(1),\label{fail}
\end{equation}
although $\varepsilon\ll1$ and the flame is still thin. All these terms are then equally important and have to be summed. This can be done in closed form, because they have a single origin, the excess enthalpy stored in the preheat zone.

\begin{figure}[!tb]
\centering\includegraphics[width=0.80\linewidth]{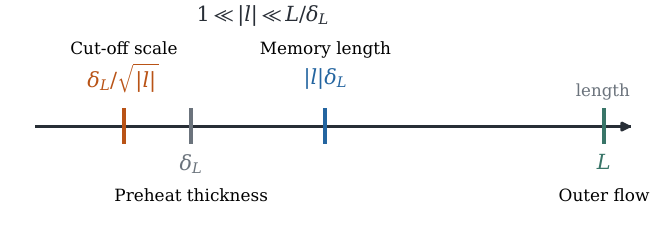}
\caption{Distinct longitudinal scales in the large-$|l|$ regime. The preheat thickness is $\delta_L$, the memory length grows as $|l|\delta_L$, and the cut-off wavelength is of order $\delta_L/\sqrt{|l|}$ (schematic logarithmic spacing; constant factors omitted). When $1\ll |l|\ll L/\delta_L$, the memory length is intermediate between the flame and the outer-flow scales. This does not imply a separate layer normal to the front.}\label{figscales}
\end{figure}

A disturbance of length $\ell$ has $\varepsilon=\delta_L/\ell$, so the failure occurs at $\ell\sim|l|\delta_L$, which we call the \emph{memory length}. Equation~(\ref{ks}) shows the same failure in the dispersion relation, at $k\sim1/|l|$. If $L$ is the scale of the outer flow, the memory length is intermediate when
\begin{equation}
1\ll|l|\ll L/\delta_L \label{range}
\end{equation}
(Figure~\ref{figscales}). The Lewis number is still close to unity if also $|l|\ll\beta$. In the particular case $|l|\sim(L/\delta_L)^{1/2}$ the memory length is the geometric mean $(L\delta_L)^{1/2}$, which is also the distance over which heat diffuses along the front in the time $L/S_L$; this is the limit of moderate flame-speed variations in~\cite{class2003}. In all cases it is a length along the front and not the thickness of an additional layer.

\textit{Choice of $L$.} The length $L$ in $\varepsilon=\delta_L/L$ is at our disposal. Up to this point it has been the scale of the outer flow. In the rest of this subsection it is chosen to be of the order of the memory length, so that $\varepsilon|l|=O(1)$; if $L=|l|\delta_L$ exactly, $\varepsilon=1/|l|$. The definition of $\varepsilon$ and the equations are otherwise unchanged, and the unit of time $L/S_L$ is now of the order of the memory time.

\textit{The stored enthalpy.} On this scale the flame is locally planar, but its burning rate may differ from unity by an amount of order one. Then $\lambda_0\,d\theta_0/d\zeta=\Md\theta_0$, so that a flame burning twice as fast is half as thick. With $h=-l\theta_0\ln\theta_0$ in the preheat zone, the stored enthalpy per unit area is
\begin{equation}
\ex{\rho h}=\varepsilon\int_{-\infty}^0\rho_0h\,d\zeta=-\frac{\varepsilon l}{\Md}\int_0^1\rho\lambda\ln\theta\,d\theta=\frac{\varepsilon l\NN}{\Md}.\label{stored}
\end{equation}
For $l<0$ it is a deficit, and the faster the flame burns the smaller the deficit.

\textit{Its balance.} Consider an element of the front of area $A$. Its stretch is $\K=A^{-1}dA/dt$, and hence the enthalpy $A\ex{\rho h}$ that it carries changes, per unit area, at the rate $(\Dt+\K)\ex{\rho h}$. The fresh gas brings no excess enthalpy and the burnt gas removes $\Md h_f$. By (\ref{sheet}) $\Md=e^{h_f/2}$, that is, $h_f=2\ln\Md$. The balance (\ref{excess}) is therefore
\begin{equation}
\varepsilon l\NN\,(\Dt+\K)\frac1{\Md}=-2\Md\ln\Md .\label{storebal}
\end{equation}
Since $\Dt(1/\Md)=-\Dt\Md/\Md^2$, this gives for $l<0$
\begin{equation}
\boxed{\Dt\Md=\K\Md-\frac1\tau\,\Md^3\ln\Md,\qquad\tau=\tfrac12\varepsilon|l|\NN,}\label{svf}
\end{equation}
where $\tau$ is in units of $L/S_L$ and is of order one. In dimensional terms it is $\tfrac12|l|\NN\delta_L/S_L$, whatever the choice of $L$. Equation~(\ref{svf}) is to be solved with the Euler equations and the Rankine--Hugoniot conditions. This is the nonstationary relation of Sivashinsky, Eq.~(134) of~\cite{sivashinsky1976}, with the same coefficient as $\Le\to1$; it is also (4.56) of~\cite{class2003}, and at constant density the equation of slowly varying flames~\cite{buckmaster1983,buckmaster1982}. No relaxation time has been assumed; it follows from the balance.

The two terms on the right compete. Stretch spreads the deficit over a larger area. The deficit per unit area falls, and by (\ref{stored}) the flame burns faster. The second term restores the planar burning rate: it is negative for $\Md>1$ and positive for $\Md<1$. For $l>0$ its sign is reversed and it drives $\Md$ away from unity (\S\ref{sec:class}).

\textit{Memory.} Let $\Md=1+m'$ with $|m'|\ll1$, and let the stretch $\K'$ be small. Then (\ref{svf}) becomes
\begin{equation}
\tau\Dt m'+m'=\tau\K' .\label{relax}
\end{equation}
If a constant stretch $\K_0$ is suddenly imposed on an unstretched flame, the Markstein law predicts that $m'=\tau\K_0$ at once, whereas (\ref{relax}) gives
\begin{equation}
m'=\tau\K_0\left(1-e^{-t/\tau}\right).\label{sudden}
\end{equation}
For an arbitrary history, following the front,
\begin{equation}
m'(t)=\int_{-\infty}^{t}e^{-(t-s)/\tau}\,\K'(s)\,ds .\label{history}
\end{equation}
The flame thus remembers its past stretch for a time of order $\tau$. If the stretch is removed, the burning rate remains altered for that time. If it oscillates with frequency $\omega$, the response is reduced by the factor $(1+\omega^2\tau^2)^{-1/2}$ and lags by the angle $\arctan\omega\tau$.

\textit{Relation to the higher-order burning law.} For stretch that varies slowly during the time $\tau$ the inverse operator may be expanded,
\begin{equation}
m'=\frac{\tau}{1+\tau\Dt}\,\K'=\tau\K'-\tau^2\Dt\K'+\tau^3\Dt^2\K'-\dots,\label{invop}
\end{equation}
and the nonlinear relation (\ref{svf}) gives in the same way
\begin{equation}
\Md=1+\tau\K-\tau^2\left(\Dt\K+\tfrac32\K^2\right)+\tau^3\left(\Dt^2\K+7\K\Dt\K+\tfrac{25}{6}\K^3\right)-\dots\label{memser}
\end{equation}
The first term is the Markstein law for large $|l|$. The terms in $\tau^2$ are exactly those of highest degree in $l$ in the second-order law, (\ref{lsq}), and those in $\tau^3$ are the corresponding part of a nonlinear third-order law, which has not been derived here. The relation of Sivashinsky is thus the sum of the terms of highest degree in $l$ at every order of the hierarchy. Any finite order replaces the memory by a few time derivatives. For disturbances proportional to $e^{\sigma t}$ the series (\ref{invop}) converges only for $|\sigma|\tau<1$. The singularity, $\sigma=-1/\tau$, is the rate at which the flame relaxes, and the same mode limits the long-wave expansion at low Lewis number in \S\ref{sec:limits}.

\textit{What the memory law cannot describe.} Figure~\ref{figresum}b compares the growth rate from (\ref{svf}) with the full problem at $q=5$. The two converge as $|l|$ increases, with differences of up to 17\% at $l=-20$ and 4\% at $l=-60$ over the range shown. But (\ref{svf}) has no short-wave cut-off. At constant density (\ref{sivrel}) is neutral at
\begin{equation}
k_c=\left[(|l|-2)/8\right]^{1/2},\label{kcd}
\end{equation}
and with heat release the full problem approaches $k_c\sim(|l|/8)^{1/2}/\lambda_f$, the ratio of computed to predicted values being 1.27, 1.18 and 1.10 at $l=-20$, $-60$ and $-200$ for $q=5$. The cut-off length is thus of order $|l|^{-1/2}\delta_L$, whereas the memory length is $|l|\delta_L$. As $|l|$ increases the two move apart, their ratio growing as $|l|^{3/2}$, and the cut-off lies outside any theory in which the flame is thin compared with the wavelength. Sivashinsky recognised this difficulty fifty years ago~\cite{sivashinsky1976}. He noted that his relation misses the onset of instability of real flames, that for $\Le<1$ the stability boundary lies at wavelengths of order $N^{-1/2}$ flame thicknesses, $N$ being the activation energy, and that a combined limit in which $N$ and other parameters tend to infinity together seemed promising. The range (\ref{range}) is a limit of this kind.

\subsection{The unified model of Class, Matkowsky and Klimenko}\label{sec:class}
Class et al.~\cite{class2003} supplemented the memory law with diffusion along the front and with the first-order terms of near-equidiffusional flames. Their aim was a single model for all Lewis numbers with a short-wave cut-off; its stability was examined in a companion paper~\cite{class2003b}. We first write the model in the present notation, then test it at constant density, where it is simplest, and finally with thermal expansion.

\textit{The model.} The front of Class et al.\ is the surface of zero excess mass, that is, the Gibbs gauge $a=a_g$ of \S\ref{sec:first}, in which $\I=0$. Their Zeldovich number contains a factor $\tfrac12$, so that their parameter $C$ is $\tfrac12\varepsilon l$ in the near-equidiffusional limit. In that limit their integrals are $I_H=\NN$, $I_Y=\mathcal{J}_1$, $I_X=a_g$, $I_\sigma=\Pi(a_g)$ and $I_\Delta=\int_0^1(\lambda\ln\theta)^2\,d\theta$. Their flame speed relation, (4.53) of~\cite{class2003}, linearised about the planar flame and written in units $\delta_L$, $S_L$, is then for $l<0$
\begin{equation}
(1+\tau\sigma+d\,k^2)\,m'=-\Mc\Kc'-\Mt\Kt',\qquad\tau=\tfrac12|l|\NN,\quad d=\tfrac12|l|I_\Delta,\label{uni}
\end{equation}
where $\Mc=\mathcal{J}_1+\tfrac12l\NN$ and $\Mt=\Mc-a_g$. The right-hand side is the Markstein law (\ref{law1}). On the left, $\tau\sigma$ is the memory of (\ref{relax}), and $d\,k^2$ represents diffusion along the front, $-d\,\nabla_t^2m'$. The momentum jumps are (\ref{J2})--(\ref{J3}) with $\I=0$ and the surface compression $\Pi$. Rapid and short-wave disturbances both weaken the response of the burning rate, and one might expect a cut-off to follow.

\textit{Constant density.} Here the flow is undisturbed, $\Pi=0$, $\NN=\mathcal{J}_1=a_g=1$ and $I_\Delta=2$. The front $F$ moves only by burning, $m'=-\sigma F$, and $\K'=\Kc'=-k^2F$. Equation~(\ref{uni}) becomes
\begin{equation}
\sigma\left(1+\tfrac12|l|\sigma+|l|k^2\right)=\left(\tfrac12|l|-1\right)k^2,\qquad l<0 .\label{unicd}
\end{equation}
A neutral disturbance, $\sigma=0$, would require $k=0$ or $l=-2$. For $l<-2$ there is therefore no cut-off: one root is positive at every wavenumber and tends to $\tfrac12-1/|l|$ as $k\to\infty$. The diffusion term limits the growth rate but cannot change its sign. The exact relation, in contrast, is neutral at (\ref{kcd}).

The reason is that there are two kinds of diffusion along the front. Where neighbouring parts of the flame burn at different rates, their thicknesses differ and heat and enthalpy are exchanged between them. This is the term in $\nabla_t^2m'$, which the model contains. But curvature also deforms the preheat zone, by the term $-\tfrac12\zeta^2\dn$ of $\xi$ in (\ref{inner1}), and this deformation drives diffusion as well: a term in $\nabla_t^2\Kc'$, which the model does not contain. A neutral wrinkled flame has $m'=0$ and $\Kc'\ne0$, so that only the second acts. \emph{A flame may burn at a uniform rate and yet have a non-uniform internal structure.}

The coefficients of $k^4$ show the same thing. Expansion of (\ref{unicd}) and the exact result (\ref{siv}) give
\begin{equation}
\sigma_4=-\tfrac18|l|\,(l^2-4)\ \ \text{(unified model)},\qquad\sigma_4=-\tfrac18\,l^2(|l|+6)\ \ \text{(exact)}.\label{quart}
\end{equation}
Both tend to $-\tfrac18|l|^3$ as $|l|\to\infty$, since the model contains the memory law. At the threshold $l=-2$, however, the model gives zero instead of $-4$: it misses the whole of the stabilising term. In the present hierarchy this term enters at third order, and in (\ref{msks}) it supplies the fourth derivative. A model may thus have the correct long-wave coefficients for large $|l|$ and still lack a cut-off.

\textit{With thermal expansion.} We combine (\ref{uni}) with the jump conditions of the model and the exact outer modes. The coefficients $\sigma_1$ and $\sigma_2$ are then exact for every $l$, since the first-order content of the model is complete; $\sigma_3$ is not, since only the second-order terms of highest degree in $l$ are retained. The dispersion relation obtained in this way does not agree with that given in~\cite{class2003b}, which has a short-wave cut-off for every Lewis number; the two already differ in $\sigma_2$. We use the former.

\begin{figure}[!tb]
\centering\includegraphics[width=0.82\linewidth]{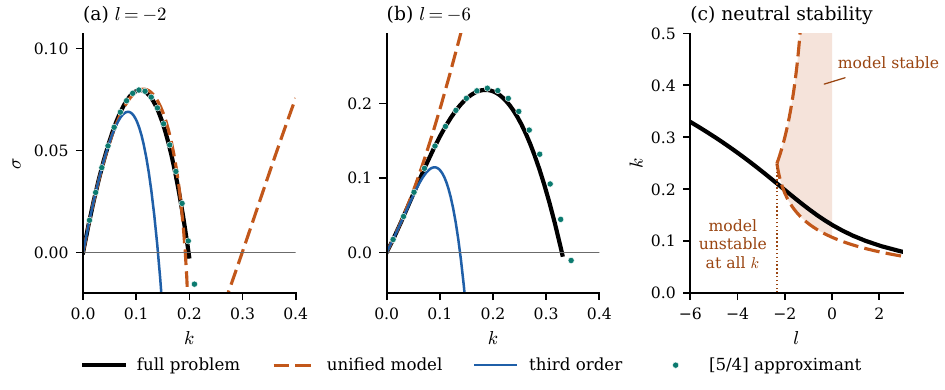}
\caption{Unified model of Class et al.~\cite{class2003}, linearised as described in the text, compared with the full linear problem. (a),~(b) Growth rate, with the third-order expansion (\ref{disp}) and the $[5/4]$ approximant (\ref{pade}). In (a) the branch of the model at the larger wavenumbers is oscillatory and its real part is shown. (c) Neutral wavenumbers. In the shaded window the model is stable. For $l>0$ only the Darrieus--Landau branch is shown.\label{figuni}}
\end{figure}

Figure~\ref{figuni} compares it with the full problem. For $l=2$, 0 and $-2$ the Darrieus--Landau branch becomes neutral at $k=0.079$, 0.107 and 0.192, in fair agreement with 0.091, 0.131 and 0.198 for the full problem. At $l=-2$ the model is accurate over the whole unstable band, and better than the third-order expansion. For $l<0$, however, the neutral point is not a true cut-off but the beginning of a window of stability. The instability returns, in oscillatory form, at a larger wavenumber: at $k=0.300$ for $l=-2$, and at $k\approx2.4/|l|$ for small $|l|$. The window closes at $l=-2.33$, $k=0.249$, and for lower $l$ some mode grows at every wavenumber.

With thermal expansion there is also a second cause of short-wave instability, the surface compression. For $l<0$ and large $k$ (\ref{uni}) suppresses $m'$, and there remains an interface with the normal stress $\Pi\,\dn$ of (\ref{J2}). Since $\Pi>0$ it acts as a negative surface tension, which is resisted only by viscosity:
\begin{equation}
\sigma\sim\frac{\Pi\,k}{2\Pran(\mu_u+\mu_b)},\qquad k\to\infty,\quad l<0 ,\label{negst}
\end{equation}
where $\mu_u=1$ and $\mu_b$ are the scaled viscosities of the fresh and burnt gas. This holds for arbitrarily small negative $l$, whereas at $l=0$ there is a cut-off. The surface compression is correct for long waves, where it is needed for $\sigma_2$. The short-wave instability is not that of a real flame; it arises from use of the model at wavelengths comparable with the flame thickness.

\textit{Lewis numbers above unity.} For $l>0$ the signs of $\tau$ and $d$ in (\ref{uni}) are reversed, and a planar disturbance grows at the rate $\sigma=2/(l\NN)$ for every $l$. At constant density planar flames are in fact stable below $l=4(1+\sqrt3)$, where an oscillation sets in. A single time derivative has only one real rate and cannot represent an oscillation. Only for $l\gg1$ is the root that of a real flame: the pair (\ref{planarroots}) is real for $l>16$, and the slower of its two growth rates tends to $2/l$. Sivashinsky did not recommend his relation for unsteady flames because of the instabilities it predicts.

\textit{Summary.} The flame speed relation and jump conditions of~\cite{class2003} are confirmed within their range: the first-order terms for all $l$, and for $|l|\gg1$ those of (\ref{lsq}). A reduced model of the flame has to represent three things: the storage and release of enthalpy, which gives the memory; diffusion caused by variations of the burning rate, $\nabla_t^2m'$; and diffusion caused by the deformation of the preheat zone, $\nabla_t^2\Kc'$. The unified model contains the first two. The hierarchy contains the third, from third order on, but replaces the memory by a finite number of time derivatives. A reduced model that contains all three would be desirable.

\section{Discussion}\label{sec:disc}
\subsection{Relation to activation-energy asymptotics} The theory rests on the freedom to place the front anywhere within the flame. A change of position alters the burning law and the jump conditions, but not the predictions. Activation-energy asymptotics has a similar freedom one level below, in the position of the reaction sheet within the thin reaction layer. In the premixed-flame regime of Li\~n\'an~\cite{linan1974} the outer temperature on the frozen side carries an $O(\beta^{-1})$ displacement $\delta^-$ that the analysis leaves undetermined. Kim and Lee~\cite{kimlee1998} showed that changing $\delta^-$ together with the sheet position $x_p$ leaves the composite structure and the Damk\"ohler number unchanged. In their variables, with $\alpha$ the oxidiser parameter, the extrapolated deficient reactant vanishes at $x_p(1+\delta^-/\alpha\beta)$, which is the invariant of that transformation, in the way that $\Mt+a$ is here. Li\~n\'an's choice $\delta^-=0$ locates the sheet at this point. That of Joulin and Clavin~\cite{joulinclavin1979}, $\delta^-=\delta^+$, differs from it only if reactant leaks through.

\subsection{Use of the burning law in front-tracking models} Measured or computed displacement speeds at an isotherm inside the flame~\cite{giannakopoulos2015} are local values of $\md$ and not the extrapolated fluxes $\Md^\pm$. Equation~(\ref{law2}) shows that beyond first order the burning rate is not a function of stretch alone. Extrapolation formulae calibrated for one configuration cannot therefore be transferred to another. For a numerical front model, the reaction-sheet choice is convenient: precompute the integrals for a planar flame, obtain the normal, curvature tensor and upstream velocity derivatives from the resolved outer field, and evaluate the dimensional law (\ref{dimlaw}) together with its mass and momentum jumps. Finite-thickness coefficients cannot be transferred to a different isotherm while retaining the reaction-sheet jump conditions. If a different marker is preferred, transform the entire truncated model consistently, or use (\ref{iso}) when comparing with a local resolved displacement speed.

\subsection{Limitations and separation of asymptotic regimes} The thin-layer expansion is controlled by ratios of the flame thickness to all relevant geometric and hydrodynamic lengths; for example, small total stretch alone does not guarantee small separate curvature and strain contributions. The nonlinear theory is complete to second order only. At third order the balance introduces, besides products of the existing terms, the surface diffusion $\gt\cdot(\lambda_0\gt\theta_1)$ of the temperature perturbation, that is, surface Laplacians of curvature and stretch; its linear part is included in \S\ref{sec:lin}. The coefficients are those of the near-equidiffusional, one-step model with the limit $\beta\to\infty$ taken first; the excess balance (\ref{excess}) does not depend on that model.

\section{Conclusions}
The location of the front within the flame is a matter of description, not of physics. The dependence of the Markstein number on that location has usually been regarded as an ambiguity to be removed by a suitable choice of surface. Here it has been used as a principle: a hydrodynamic theory must allow the front to be placed anywhere within the flame without change in its predictions.

\textit{What follows from conservation and geometry.} The balance of excess quantities satisfies this principle to all algebraic orders. It requires no knowledge of the kinetics and is the first member of a hierarchy of moments valid for curved, moving fronts. The classical conditions at a discontinuity fail the test beyond leading order. The excesses carried by the flame restore the freedom, and they determine how the coefficients of the burning law and of the jump conditions change together. A Markstein number has no meaning without the surface to which it refers, and no effect on predictions that is separate from the corresponding jump conditions. At first order the outer flow can reveal only three combinations of the four coefficients. The zeroth moment of a profile can be removed by the choice of front, but its variance, the square of the flame thickness, cannot.

\textit{What depends on the flame.} Under stated conditions the first-order burning law has the same form for any kinetics, with separate Markstein numbers for curvature and strain. Their coincidence, and the corresponding relation between the second-order products, are special to adiabatic one-step chemistry in the reaction-sheet gauge. For near-equidiffusional flames of this kind the nonlinear theory has been completed to second order. The burning law depends separately on the stretch due to propagation and to strain, on their rates of change and products, and on the divergences of shear and acceleration. For large $|l|$ it agrees with the result of Class et al. In that limit the nonstationary relation of Sivashinsky sums the terms of highest degree in $l$ at every order of the hierarchy: the burning rate then depends on the history of the stretch, which the Markstein law and each finite order replace by the stretch and a finite number of its derivatives. The jump conditions determine the vorticity generated. Excess mass, surface stress, slip and viscous stress add to the classical contribution of acceleration, and at second order the Gaussian curvature enters.

\textit{Linear theory and its limits.} Burning law and jump conditions contribute to the growth rate at the same order; only for small heat release does the burning law dominate. A recursion gives every coefficient of the dispersion relation, including the exact quartic one. The third-order expansion supplied a cut-off in all cases examined, but is not quantitative over the unstable band at low Lewis numbers. The long-wave series has a small radius of convergence. At low Lewis number this is set by the continuation of the pulsating mode of large Lewis number, which there describes the relaxation of the enthalpy stored in the flame. The $[5/4]$ Pad\'e approximant constructed from ten coefficients predicts the peaks and cut-offs even at $l=-4$ and $-6$ to within about 1.1\% and 4.2\%, respectively, although adjacent approximants at low Lewis numbers can give substantially different predictions. Near the diffusive-thermal threshold at small heat release the cubic term is negligible, and an equation combining those of Michelson--Sivashinsky and Kuramoto--Sivashinsky is the distinguished limit.

\textit{The unified model.} The flame speed relation and jump conditions of Class et al.\ agree with the present theory to first order and, for $|l|\gg1$, in the terms of relaxation and squared stretch. For $\Le<1$, however, the model has no true short-wave cut-off. Diffusion along the front acts in it on variations of the burning rate and not on the deformation of the preheat zone by curvature, and at short waves the surface compression acts as a negative surface tension.

\textit{Outlook.} Two directions appear promising. Resummed theories, of which (\ref{svf}) is an example, and the combined limits advocated by Sivashinsky~\cite{sivashinsky1976} are more likely than further orders to extend the range of validity. And since the balances and the form of the first-order law do not rest on one-step chemistry, the three observable combinations could be computed from detailed flame structures, which would make the theory quantitative for real fuels.

\appendix
\titleformat{\section}{\centering\normalsize\bfseries}{\MakeUppercase{\appendixname}\ \thesection.}{0.5em}{\MakeUppercase}
\renewcommand{\thesubsection}{\thesection.\arabic{subsection}}
\section{Linear balances}\label{app:linear}
\textit{Second-order momentum jumps.} Let $x=Fe^{\sigma t+iky}$ be the front in units $\delta_L=S_L=1$, $g$ the component of gravity along $\n$, and $w^-$ the unburnt outer transverse amplitude at the front. Then $\K=-kV$ with $V=w^-+kF$, $\dn=k^2F$, $\gamma=kw^-+k\sigma F$ and $\alpha=\sigma V-gkF$. With $r_1=-\tfrac12\I_\kappa$ and $\I=\I(0)$, the linear parts of (\ref{mom2}) are
\begin{align*}
&\jmp{m/\rho+u+p-2\Pran\mu u_x}+\jmp{\rho}gF=\I\sigma^2F+\Pi k^2F\\
&\ -r_1\sigma\K+r_1k\alpha-gr_1k^2F+g(2r_1\dn+\I_K\K),\\
&\jmp{w}-kF\jmp{\bar P}-\Pran\jmp{\mu(w_x+ku)}=\I\sigma V+\sigma(\I_\gamma\gamma+\I_\alpha\alpha+k\sigma r_1F)-k\Sigma_1,
\end{align*}
where $\jmp{\bar P}=-(r-1)-\I g$, $m=\rho(u-\sigma F)$ is the perturbed mass flux, $(u,w,p)$ are outer perturbations at $x=0$, and $\Sigma_1=\Sigma-k^2F\Lambda-2\Pran\int[(\mu_0-1)\K+(\mu_0/\rho_0-1)k^2F]$ is the single component of (\ref{sigten}), in which $\alpha_n$ stands for $\sigma^2F$ because its hydrostatic part has been written separately. The unburnt perturbation is $(u,w,p)=(1,1,-(\sigma+k)/k)e^{kx}$. The burnt one combines $(1,-1,\rho_f\sigma/k-1)e^{-kx}$ and $(1,\varpi/k,0)e^{\varpi x}$, where $\varpi$ is the negative root of $\Pran\mu_f(\varpi^2-k^2)=\rho_f\sigma+\varpi$.

\textit{Recursion.} The quadratures that complete (\ref{rec}) are as follows. For the enthalpy, with $h_1=h_0'\xi+\theta_0y$,
\begin{align*}
&E_h=\!\int_{-\infty}^\zeta\!\big\{\sigma[(\rho_0h_0)'\xi+\rho_0\theta_0y+\zeta k^2F\rho_0h_0]-k\rho_0h_0w+k^2\lambda_0(h_1+l\theta_1)\big\}d\zeta,\\
&\lambda_0y'=E_h/\theta_0-h_0E/\theta_0^2,\quad y(0)=h_f .
\end{align*}
With $\nu=m/\rho_0+(1/\rho_0)'\xi$, $w_v=w-\zeta k\sigma F$ and $T=-\Pran\mu_0(w'+k\nu)$, the tangential and normal balances are
\begin{align*}
(w_v+T)'&=kF\rho_0g-\sigma(\rho_0w_v-kF)-k\Sigma_t,\\
N'&=-k^2FC_0-\sigma(\rho_0\sigma F+m+\zeta k^2F)+k(w+T+kF\sg_g)+g\rho_0'\xi,\\
\Sigma_n&=N-(m/\rho_0+\sigma F+\nu),\\
\Sigma_t&=\Sigma_n+2\Pran\big[\mu_0(\nu'+kw_v-k^2F/\rho_0)+\mu_0'\xi(1/\rho_0)'\big],
\end{align*}
where $C_0=1+g\zeta+g\int_{-\infty}^\zeta(\rho_0-1)d\zeta$ and $\sg_g=\sg+C_0-1$. At the sheet $m$, $w_v$, $\Sigma_n$ and $T$ are continuous with the burnt modes, for which $w_v=w+krF$ and the normal stress includes $\rho_fgF$. In practice each field is divided into the outer mode and an excess that decays upstream; only the excess is integrated.

\section{Mechanism of the Darrieus--Landau instability}\label{app:DL}
Two explanations of the Darrieus--Landau instability are in use. One is based on mass conservation and the deflection of the streamlines at the front (Williams~\cite{williams1985}, pp.~354--355; Clavin and Searby~\cite{clavinsearby2016}, pp.~58--59), the other on the velocity induced by a vortex sheet (Matalon~\cite{matalon2018}). Williams also remarks (p.~356) that the rotationality of the burnt gas as such does not appear to be significant for stability. This appendix shows how the explanations are related, and what the vorticity of the burnt gas does. The starting point is that a flame is a source of volume.

\textit{The flame as a source of volume.} Let the front burn at the constant rate $S_L=1$, and let the gas on either side be incompressible. Mass conservation through the moving front, $\jmp{\rho(\V\cdot\n-U)}=0$, gives $\jmp{\V\cdot\n}=r-1$, whatever the motion of the front. The velocity field as a whole thus has the divergence
\begin{equation}
\nabla\cdot\V=(r-1)\,\delta_\Gamma ,\label{source}
\end{equation}
where $\delta_\Gamma$ is the delta function on the front: thermal expansion makes the flame a sheet of volume sources of uniform strength $r-1$. If the flow is irrotational, $\V=\nabla\phi$ and $\nabla^2\phi=(r-1)\delta_\Gamma$, which is the model of Frankel~\cite{frankel1990}. For a front $x=f(y,t)=Fe^{\sigma t+iky}$ with the burnt gas in $x>f$ one has $\delta(x-f)=\delta(x)-f\delta'(x)+\dots$, and the perturbation of the potential is
\begin{equation}
\hat\phi=\mp\tfrac12(r-1)F\,e^{-k|x|}\quad(x\gtrless0).
\end{equation}
The normal velocity that it induces at the front is $\tfrac12(r-1)kF$, and since the front propagates at a constant speed relative to the unburnt gas, the perturbation $\sigma F$ of its normal velocity equals that of the gas:
\begin{equation}
\sigma=\tfrac12(r-1)k .\label{sourcesig}
\end{equation}
Where the front bulges towards the unburnt gas the volume that it releases spreads sideways as well as forwards, the oncoming gas is retarded, and the bulge advances. Only expansion and mass conservation enter. No steady flow is assumed, because (\ref{source}) holds at every instant.

\begin{figure}[!tb]
\centering\includegraphics[width=0.8\linewidth]{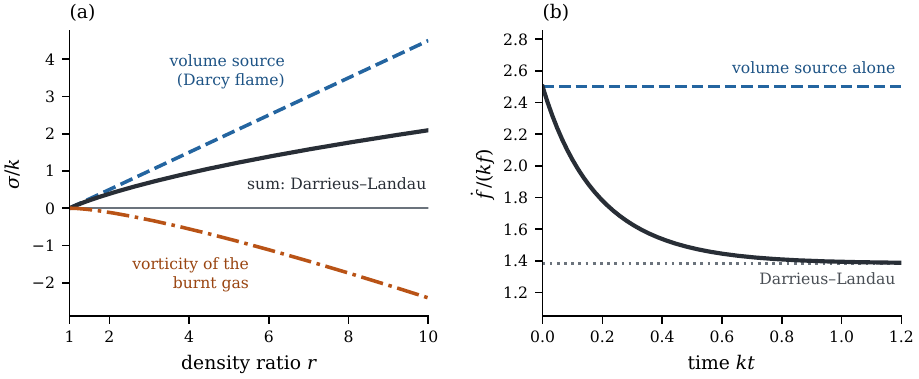}
\caption{(a) The two contributions to the Darrieus--Landau growth rate in (\ref{DLsplit}), without gravity: volume source (dashed), vorticity of the burnt gas (dash-dotted) and their sum (solid). The dashed line is also the growth rate of a flame under Darcy's law with equal mobilities. (b) Growth rate of a front perturbed at $t=0$ with no vorticity in the burnt gas, for $r=6$, from (\ref{ivp}).}\label{figdl}
\end{figure}

\textit{The effect of vorticity.} In a flame governed by the Euler equations the burnt gas is rotational. By the leading term of (\ref{vort1}) the front generates the vorticity $\bm\omega^+\times\n=(1-\rho_f)\acc$, where $\acc$ has the amplitude $[\sigma(\sigma+k)-gk]F$, $g$ being the component of gravity along $\n$. This vorticity is carried with the burnt gas at the velocity $r$, so that for $x>0$
\begin{equation}
\hat\omega_z=i\left(1-\frac1r\right)\left[\sigma(\sigma+k)-gk\right]F\,e^{-\sigma x/r} .
\end{equation}
A velocity field that decays at infinity is the sum of a part due to its sources and a part due to its vorticity. The normal velocity $u_\omega$ of the second part satisfies
\begin{equation}
(\partial_x^2-k^2)\,\hat u_\omega=-ik\,\hat\omega_z,\qquad\text{hence}\qquad \hat u_\omega(0)=\frac i2\int_0^\infty e^{-kx}\,\hat\omega_z\,dx ,\label{uomega}
\end{equation}
and the velocity induced at the front is
\begin{equation}
\frac{\hat u_\omega(0)}F=-\frac{(r-1)\left[\sigma(\sigma+k)-gk\right]}{2(rk+\sigma)} .
\end{equation}
Added to (\ref{sourcesig}) it gives
\begin{equation}
\sigma=\underbrace{\tfrac12(r-1)k}_{\text{volume source}}\ \underbrace{-\,\frac{(r-1)\left[\sigma(\sigma+k)-gk\right]}{2(rk+\sigma)}}_{\text{vorticity of the burnt gas}} ,\label{DLsplit}
\end{equation}
which is exactly the relation of Darrieus and Landau, $(r+1)\sigma^2+2rk\sigma=(r-1)k(rk+g)$. Without gravity the second term is negative for the growing mode. The instability is therefore driven by the volume source, and the vorticity opposes it (Figure~\ref{figdl}a). For $r=6$, for example, $\sigma/k=2.50-1.12=1.38$, a reduction by 45\%. For large $r$ the two parts nearly cancel, leaving $\sigma\sim r^{1/2}k$. This is a statement about the linear instability of the planar flame, not a general property of vorticity. For weak expansion, $r-1=\eta\ll1$, the source contributes $\tfrac12\eta k$ to $\sigma$ and the vorticity only $-\tfrac14\eta^2k$: the instability is present at first order, at which the flow is still irrotational~\cite{sivashinsky1977a}. In this decomposition gravity enters through the vorticity alone. When the denser gas lies above ($g>0$) the vorticity that gravity generates is destabilising, which is the Rayleigh--Taylor mechanism.

\textit{Growth from an irrotational state.} The effect of the vorticity can be seen directly if the front is perturbed at $t=0$ with no vorticity behind it. The front then moves at first with the velocity of the sources alone, and the vorticity that it generates acts only as it fills the burnt gas. Exponential growth need not be assumed. Let $f=f(t)e^{iky}$, without gravity. The vorticity found at a distance $x$ behind the front left it at the earlier time $s=t-x/r$, when its amplitude was $i(1-1/r)(\ddot f+k\dot f)$. With this vorticity the integral in (\ref{uomega}) becomes an integral over the past motion of the front, and
\begin{equation}
\dot f(t)=\underbrace{\tfrac12(r-1)k\,f(t)}_{\text{volume source}}\ \underbrace{-\,\tfrac12(r-1)\int_0^t e^{-rk(t-s)}\left[\ddot f(s)+k\dot f(s)\right]ds}_{\text{vorticity of the burnt gas}} .\label{delay}
\end{equation}
The source acts at once. The vorticity acts with a delay: the front feels the vorticity that it has shed during a time of order $(rk)^{-1}$, in which the burnt gas is carried over a distance of order $k^{-1}$. For $f\propto e^{\sigma t}$, with the integral taken from $-\infty$, (\ref{delay}) reduces to (\ref{DLsplit}). Differentiation removes the integral and gives
\begin{equation}
(r+1)\ddot f+2rk\dot f-r(r-1)k^2f=0,\qquad \dot f(0)=\tfrac12(r-1)k\,f(0) .\label{ivp}
\end{equation}
The growth rate $\dot f/f$ falls monotonically from that of the volume source, (\ref{sourcesig}), to that of Darrieus and Landau (Figure~\ref{figdl}b). For $r=6$ it falls from $2.50k$ to $1.38k$, half of the change taking place by $kt=0.13$. In terms of $h=\dot f/(kf)$, (\ref{ivp}) reads
\begin{equation}
\frac{dh}{d(kt)}=-h^2-\frac{2r}{r+1}\,h+\frac{r(r-1)}{r+1},\qquad h(0)=\tfrac12(r-1),\label{riccati}
\end{equation}
whose positive fixed point is the growth rate of Darrieus and Landau. At $t=0$ the right-hand side is $-\tfrac14(r-1)^2$. The vorticity thus reduces the growth rate from the outset, by an amount of second order in the density change. With the source alone $\dot f/f$ would remain constant and the front would accelerate, $\ddot f=\tfrac14(r-1)^2k^2f$; by (\ref{ivp}) the vorticity cancels this acceleration exactly at $t=0$.

Zeldovich et al.~(\cite{zeldovich1985}, pp.~511--517) solved the initial-value problem by Laplace transform. Their solution contains a vortex sheet that is present on the front at $t=0$ for general initial data. When that sheet is absent, it gives the initial growth rate in (\ref{ivp}).

Potential-flow models of flames are known to overestimate the growth of disturbances, for a reason that has been described as unclear~\cite{steinbacher2022}. For the linear instability (\ref{DLsplit}) supplies it: the omitted vorticity of the burnt gas. The flow behind the front has long been known to consist of a potential and a rotational part (Zeldovich et al.~\cite{zeldovich1985}, pp.~496--497), and it has been noted that the two are opposed~\cite{lipatnikov2010,lipatnikov2024}. There the velocity of the burnt gas is divided into its two modes, $e^{-kx}$ and $e^{-\sigma x/r}$. This is a different decomposition, because the vorticity induces a part of the first mode also, and the flow ahead of the front, which moves it, is not divided. Equation (\ref{DLsplit}) divides the growth rate itself.

\textit{Streamlines.} The explanation of Williams and of Clavin and Searby describes the same flow geometrically. Since the tangential velocity is continuous and the normal velocity increases, the streamlines are deflected towards the normal of an inclined front. The perturbations vanish far from the front on both sides. A stream tube is therefore wider at a part that bulges towards the unburnt gas than it is far upstream and far downstream, and the gas arriving there is slower than the front propagates, so that the bulge grows. Where the front bulges towards the burnt gas the reverse holds. The drawing is made for a stationary front; at a moving front the velocity must be taken relative to the front. The argument gives the direction of the effect correctly. Continuity alone does not determine the flow, however. Equation (\ref{source}), together with irrotationality and the conditions far from the front, determines the velocity induced by the sources, without the assumption of a steady flow.

\textit{Vortex sheet.} When the conditions are transferred to the mean plane $x=0$ the tangential velocity has the jump $\jmp{v}=-(r-1)f_y$ there. Outside the plane the flow of the displaced sources, a layer of dipoles $-(r-1)f\delta'(x)$, is identical to that of a vortex sheet of this strength, and the Biot--Savart law applied to it gives (\ref{sourcesig}) again. This is the interpretation of Matalon, who considers weak expansion, notes that the vorticity outside the sheet then vanishes at leading order, and regards the explanation of Williams as equivalent. Steinbacher and Polifke~\cite{steinbacher2022} likewise distribute vortices of this strength along the mean flame, neglect their convection into the burnt gas, and name flame-generated vorticity as the driving mechanism. There is no contradiction with (\ref{DLsplit}). The equivalent sheet on the mean plane is another representation of the flow of the volume sources, and is destabilising; the vorticity actually convected into the burnt gas opposes the growth. The sheet belongs to the linearised representation on the mean plane, however. On the front itself the tangential velocity is continuous at leading order, by (\ref{J3}), and there is no vortex sheet. As with the location of the front, a property of the description must be distinguished from a property of the flow.

\textit{Flames under Darcy's law.} The distinction is not only one of interpretation. For a flame in a porous medium or a Hele-Shaw cell with the same mobility on both sides, and without gravity, Darcy's law makes the velocity proportional to the pressure gradient. The flow is irrotational for any $r$ and the tangential velocity is continuous at the front, so that vorticity is absent altogether~\cite{daou2025}. The flame is nevertheless unstable, with the growth rate (\ref{sourcesig})~\cite{daou2025,rajamanickam2024}. This is larger than that of the Euler flame of the same $r$, in which vorticity acts against the source. Vorticity is thus not necessary for the instability. Nor is it sufficient: by \S\ref{sec:vort} it is generated at the neutral cut-off, where the growth rate vanishes. The volume source is the mechanism common to all these cases. Streamline deflection is its geometrical expression, the vortex sheet on the mean plane an equivalent representation of its flow, and the vorticity of the burnt gas an additional response of the fluid, which without gravity weakens the instability.

\FloatBarrier
\small
\bibliographystyle{unsrt}
\bibliography{refs}

@misc{darrieus1938,author={Darrieus, G.},title={Propagation d'un front de flamme},howpublished={Presented at La Technique Moderne, Paris},year={1938}}

@article{landau1944,author={Landau, L.},title={On the theory of slow combustion},journal={Acta Physicochim. URSS},volume={19},pages={77--85},year={1944}}

@article{sivashinsky1977a,author={Sivashinsky, G.I.},title={Nonlinear analysis of hydrodynamic instability in laminar flames--{I}. {D}erivation of basic equations},journal={Acta Astronaut.},volume={4},pages={1177--1206},year={1977}}

@article{sivashinsky1977b,author={Sivashinsky, G.I.},title={Diffusional-thermal theory of cellular flames},journal={Combust. Sci. Technol.},volume={15},pages={137--145},year={1977}}

@article{clavinwilliams1982,author={Clavin, P. and Williams, F.A.},title={Effects of molecular diffusion and of thermal expansion on the structure and dynamics of premixed flames in turbulent flows of large scale and low intensity},journal={J. Fluid Mech.},volume={116},pages={251--282},year={1982}}

@article{pelceclavin1982,author={Pelce, P. and Clavin, P.},title={Influence of hydrodynamics and diffusion upon the stability limits of laminar premixed flames},journal={J. Fluid Mech.},volume={124},pages={219--237},year={1982}}

@article{matalonmatkowsky1982,author={Matalon, M. and Matkowsky, B.J.},title={Flames as gasdynamic discontinuities},journal={J. Fluid Mech.},volume={124},pages={239--259},year={1982}}

@article{clavinjoulin1983,author={Clavin, P. and Joulin, G.},title={Premixed flames in large scale and high intensity turbulent flow},journal={J. Phys. Lett.},volume={44},pages={1--12},year={1983}}

@article{matalon2003,author={Matalon, M. and Cui, C. and Bechtold, J.K.},title={Hydrodynamic theory of premixed flames: effects of stoichiometry, variable transport coefficients and arbitrary reaction orders},journal={J. Fluid Mech.},volume={487},pages={179--210},year={2003}}

@article{bechtoldmatalon2001,author={Bechtold, J.K. and Matalon, M.},title={The dependence of the {M}arkstein length on stoichiometry},journal={Combust. Flame},volume={127},pages={1906--1913},year={2001}}

@article{clavingrana2011,author={Clavin, P. and Gra{\~n}a-Otero, J.C.},title={Curved and stretched flames: the two {M}arkstein numbers},journal={J. Fluid Mech.},volume={686},pages={187--217},year={2011}}

@article{giannakopoulos2015,author={Giannakopoulos, G.K. and Gatzoulis, A. and Frouzakis, C.E. and Matalon, M. and Tomboulides, A.G.},title={Consistent definitions of ``{F}lame {D}isplacement {S}peed'' and ``{M}arkstein {L}ength'' for premixed flame propagation},journal={Combust. Flame},volume={162},pages={1249--1264},year={2015}}

@article{class2003,author={Class, A.G. and Matkowsky, B.J. and Klimenko, A.Y.},title={A unified model of flames as gasdynamic discontinuities},journal={J. Fluid Mech.},volume={491},pages={11--49},year={2003}}

@book{clavinsearby2016,author={Clavin, P. and Searby, G.},title={Combustion Waves and Fronts in Flows},publisher={Cambridge University Press},year={2016}}

@article{bechtoldmatalon2026,author={Bechtold, J.K. and Matalon, M.},title={A long-wave approximation of the dispersion relation encompassing hydrodynamic and diffusional-thermal instabilities for premixed flames},journal={Combust. Flame},volume={288},pages={114951},year={2026}}

@article{bechtoldmatalon2027,author={Bechtold, J.K. and Matalon, M.},title={A comprehensive dispersion relation for hydrodynamic and diffusional-thermal instabilities of premixed flames encompassing both long and short wavelengths},journal={Combust. Flame},volume={296},pages={115498},year={2027}}

@article{rajamanickam2026cubic,author={Rajamanickam, P.},title={A simplified model for coupling {D}arrieus--{L}andau and diffusive-thermal instabilities},journal={arXiv:2604.03281},year={2026}}

@article{rajamanickam2024,author={Rajamanickam, P. and Daou, J.},title={Hydrodynamic theory of premixed flames under {D}arcy's law},journal={Phys. Fluids},volume={36},pages={123620},year={2024}}

@article{rajamanickam2026darcy,author={Rajamanickam, P. and Daou, J.},title={Hydrodynamic theory of premixed flames under {D}arcy's law: interfacial conditions and effects of nonunity {L}ewis number and heat loss},journal={Phys. Rev. Fluids},volume={11},pages={113203},year={2026}}

@article{linan1974,author={Li{\~n}{\'a}n, A.},title={The asymptotic structure of counterflow diffusion flames for large activation energies},journal={Acta Astronaut.},volume={1},pages={1007--1039},year={1974}}

@article{joulinclavin1979,author={Joulin, G. and Clavin, P.},title={Linear stability analysis of nonadiabatic flames: diffusional-thermal model},journal={Combust. Flame},volume={35},pages={139--153},year={1979}}

@article{kimlee1998,author={Kim, J.S. and Lee, S.R.},title={On closure of activation-energy asymptotics in the premixed-flame regime},journal={KSME Int. J.},volume={12},pages={473--478},year={1998}}

@book{buckmaster1983,author={Buckmaster, J.D. and Ludford, G.S.S.},title={Lectures on Mathematical Combustion},publisher={SIAM},year={1983}}

@book{buckmaster1982,author={Buckmaster, J.D. and Ludford, G.S.S.},title={Theory of Laminar Flames},publisher={Cambridge University Press},year={1982}}

@article{sivashinsky1976,author={Sivashinsky, G.I.},title={On a distorted flame front as a hydrodynamic discontinuity},journal={Acta Astronaut.},volume={3},pages={889--918},year={1976}}

@article{class2003b,author={Class, A.G. and Matkowsky, B.J. and Klimenko, A.Y.},title={Stability of planar flames as gasdynamic discontinuities},journal={J. Fluid Mech.},volume={491},pages={51--63},year={2003}}

@article{rajamanickam2026proci,author={Rajamanickam, P. and Daou, J.},title={Flame dynamics and {M}arkstein numbers in {H}ele-{S}haw cells and porous media under {D}arcy's law},journal={Proc. Combust. Inst.},volume={42},pages={106099},year={2026}}

@article{clavingarcia1983,author={Clavin, P. and Garcia, P.},title={The influence of the temperature dependence of diffusivities on the dynamics of flame fronts},journal={J. M{\'e}c. Th{\'e}or. Appl.},volume={2},pages={245--263},year={1983}}

@article{kellerpeters1994,author={Keller, D. and Peters, N.},title={Transient pressure effects in the evolution equation for premixed flame fronts},journal={Theor. Comput. Fluid Dyn.},volume={6},pages={141--159},year={1994}}

@article{clavinnicoli1985,author={Clavin, P. and Nicoli, C.},title={Effect of heat losses on the limits of stability of premixed flames propagating downwards},journal={Combust. Flame},volume={60},pages={1--14},year={1985}}

@article{hayes1957,author={Hayes, W.D.},title={The vorticity jump across a gasdynamic discontinuity},journal={J. Fluid Mech.},volume={2},pages={595--600},year={1957}}

@article{frankelsivashinsky1982,author={Frankel, M.L. and Sivashinsky, G.I.},title={The effect of viscosity on hydrodynamic stability of a plane flame front},journal={Combust. Sci. Technol.},volume={29},pages={207--224},year={1982}}

@article{giannakopoulos2019,author={Giannakopoulos, G.K. and Frouzakis, C.E. and Mohan, S. and Tomboulides, A.G. and Matalon, M.},title={Consumption and displacement speeds of stretched premixed flames -- Theory and simulations},journal={Combust. Flame},volume={208},pages={164--181},year={2019}}

@article{ottinger2009,author={{\"O}ttinger, H.C. and Bedeaux, D. and Venerus, D.C.},title={Nonequilibrium thermodynamics of transport through moving interfaces with application to bubble growth and collapse},journal={Phys. Rev. E},volume={80},pages={021606},year={2009}}

@article{savin2012,author={Savin, T. and Glavatskiy, K.S. and Kjelstrup, S. and {\"O}ttinger, H.C. and Bedeaux, D.},title={Local equilibrium of the {Gibbs} interface in two-phase systems},journal={EPL},volume={97},pages={40002},year={2012}}

@article{jacksonkapila1984,author={Jackson, T.L. and Kapila, A.K.},title={Effect of thermal expansion on the stability of plane, freely propagating flames},journal={Combust. Sci. Technol.},volume={41},pages={191--201},year={1984}}

@book{law2006,author={Law, C.K.},title={Combustion Physics},publisher={Cambridge University Press},address={Cambridge},year={2006}}

@article{chakraborty2022,author={Chakraborty, N. and Herbert, A. and Ahmed, U. and Im, H.G. and Klein, M.},title={Assessment of extrapolation relations of displacement speed for detailed chemistry direct numerical simulation database of statistically planar turbulent premixed flames},journal={Flow Turbul. Combust.},volume={108},pages={489--507},year={2022}}

@article{bae2025,author={Bae, J. and Chaib, O. and Weller, L. and Moitro, A. and Hunt, E.F. and Aspden, A.J. and Hochgreb, S.},title={Simultaneous imaging of {OH} and temperature in lean premixed hydrogen/air flames: {W}hich marker for thermodiffusive instability?},journal={Proc. Combust. Inst.},volume={41},pages={105919},year={2025}}

@book{williams1985,author={Williams, F.A.},title={Combustion Theory},edition={2nd},publisher={Benjamin/Cummings},address={Menlo Park, CA},year={1985}}

@article{matalon2018,author={Matalon, M.},title={The {D}arrieus--{L}andau instability of premixed flames},journal={Fluid Dyn. Res.},volume={50},pages={051412},year={2018}}

@article{daou2025,author={Daou, J. and Rajamanickam, P.},title={Hydrodynamic instabilities of propagating interfaces under {D}arcy's law},journal={Phys. Rev. Fluids},volume={10},pages={013201},year={2025}}

@article{frankel1990,author={Frankel, M.L.},title={An equation of surface dynamics modeling flame fronts as density discontinuities in potential flows},journal={Phys. Fluids A},volume={2},pages={1879--1883},year={1990}}

@article{lipatnikov2024,author={Lipatnikov, A.N. and Sabelnikov, V.A. and Nikitin, N.V.},title={Opposite effects of flame-generated potential and solenoidal velocity fluctuations on flame surface area in moderately intense turbulence},journal={Proc. Combust. Inst.},volume={40},pages={105238},year={2024}}

@article{steinbacher2022,author={Steinbacher, T. and Polifke, W.},title={Convective velocity perturbations and excess gain in flame response as a result of flame-flow feedback},journal={Fluids},volume={7},pages={61},year={2022}}

@article{lipatnikov2010,author={Lipatnikov, A.N. and Chomiak, J.},title={Effects of premixed flames on turbulence and turbulent scalar transport},journal={Prog. Energy Combust. Sci.},volume={36},pages={1--102},year={2010}}

@book{zeldovich1985,author={Zeldovich, Y.B. and Barenblatt, G.I. and Librovich, V.B. and Makhviladze, G.M.},title={The Mathematical Theory of Combustion and Explosions},publisher={Consultants Bureau},address={New York},year={1985}}

@article{joulinmitani1981,author={Joulin, G. and Mitani, T.},title={Linear stability analysis of two-reactant flames},journal={Combust. Flame},volume={40},pages={235--246},year={1981}}
\end{document}